\newif\ifarxiv
\arxivfalse 
\arxivtrue 
\ifarxiv
  \PassOptionsToClass{nonacm}{acmart}
\fi

\PassOptionsToPackage{table}{xcolor}
\documentclass[sigconf]{acmart}

\ifarxiv
  \setcopyright{none}
\else
\copyrightyear{2027}
\acmYear{2027}
\setcopyright{cc}
\setcctype{by}
\acmConference[CHI '27]{Proceedings of the 2027 CHI Conference on Human Factors in Computing Systems}{May 10--14, 2027}{Pittsburgh, PA, USA}
\acmBooktitle{Proceedings of the 2027 CHI Conference on Human Factors in Computing Systems (CHI '27), May 10--14, 2027, Pittsburgh, PA, USA}
\acmDOI{10.1145/3856830.3875735}
\acmISBN{979-8-4007-3071-9/2027/05}
\fi

\usepackage{xspace}
\usepackage{enumitem}
\usepackage{colortbl}
\usepackage{multirow}

\newcommand{\ie}{\mbox{i.e.,}\xspace\@}
\newcommand{\eg}{\mbox{e.g.,}\xspace\@}
\newcommand{\vs}{\mbox{vs.}\xspace\@}
\newcommand{\etal}{\mbox{et~al.}\@\xspace}
\newcommand{\genai}{\mbox{GenAI}\@\xspace}
\newcommand{\sm}{supplementary materials\@\xspace}
\newcommand{\ai}{\textsc{ai}\@\xspace}
\newcommand{\llm}{\textsc{llm}\@\xspace}
\newcommand{\tctdp}{\textsc{tct--dp}\xspace}
\newcommand{\ttctFull}{Torrance Tests of Creative Thinking\xspace}
\DeclareRobustCommand{\ttct}{\textsc{ttct}\xspace}

\definecolor{cond-noai}{HTML}{E8E8E8}
\definecolor{cond-aicommon}{HTML}{e1f4f7}
\definecolor{cond-aidiverse}{HTML}{fff1cc}
\definecolor{cond-antiai}{HTML}{e8dff5}
\makeatletter
{\small\xdef\cond@maxsize{\f@size pt}}
\newcommand{\cond}[2]{%
  \begingroup
    \ifdim\f@size pt<\cond@maxsize\relax
      \setlength{\fboxsep}{0.12em}%
    \fi
    \colorbox{#1}{\ifdim\f@size pt>\cond@maxsize\relax\small\fi
      \sffamily\textsc{#2}}%
  \endgroup\xspace}
\makeatother
\newcommand{\noaiph}{\cond{cond-noai}{no ai\raisebox{-0.65ex}[0pt][0pt]{*}\kern-.06em}}
\newcommand{\noai}{\cond{cond-noai}{no ai}}
\newcommand{\aisimple}{\cond{cond-aicommon}{ai common}}
\newcommand{\aimany}{\cond{cond-aidiverse}{ai broad}}
\newcommand{\antiai}{\cond{cond-antiai}{ai diverge}}
\newcommand{\hh}{\textsc{hh}\xspace}
\newcommand{\hai}{\textsc{hai}\xspace}
\newcommand{\ci}{\textsc{ci}\xspace}
\newcommand{\cis}{\textsc{ci}s\xspace}
\newcommand{\measure}[1]{\textbf{\sffamily\textit{#1}}\xspace}
\newcommand{\smeasure}[1]{{\textit{#1}}\xspace}

\def\iconpen{\raisebox{-0.15em}{\includegraphics[height=0.9em]{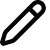}}\xspace}
\def\iconeraser{\raisebox{-0.15em}{\includegraphics[height=0.9em]{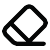}}\xspace}
\def\iconundo{\raisebox{-0.15em}{\includegraphics[height=0.9em]{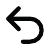}}\xspace}
\def\iconclear{\raisebox{-0.15em}{\includegraphics[height=0.9em]{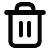}}\xspace}
\def\iconzoomin{\raisebox{-0.15em}{\includegraphics[height=0.9em]{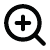}}\xspace}
\def\iconzoomout{\raisebox{-0.15em}{\includegraphics[height=0.9em]{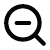}}\xspace}
\newcommand{\idealabel}[1]{\textit{#1}\xspace}
\def\iconquestion{\raisebox{-0.15em}{\includegraphics[height=0.9em]{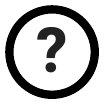}}\xspace}
\def\ideaaiarea{\raisebox{-0.2em}{\includegraphics[height=0.9em]{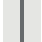}}}

\definecolor{promptbg}{HTML}{F7F7F8}

\newenvironment{prompt}{%
  \begin{quote}
  \footnotesize\ttfamily\raggedright
  \obeylines
}{%
  \end{quote}%
}

\makeatletter

\newcommand\myparagraph[1]{%
  \@startsection{paragraph}{4}{\z@}%
  {.3em \@plus .2em \@minus.0em}%
  {-.5em}%
  {\normalfont\sffamily\bfseries}%
  {#1}%
}
\makeatother

\usepackage[capitalise]{cleveref}
\crefname{figure}{Fig.}{Figs.}
\crefname{table}{Tab.}{Tabs.}
\crefname{section}{Sec.}{Secs.}
\crefname{appendix}{Appx.}{Appx.}
\Crefname{figure}{Figure}{Figures}
\Crefname{table}{Table}{Tables}
\Crefname{section}{Section}{Sections}
\Crefname{appendix}{Appendix}{Appendice}

\makeatletter
\@ifundefined{KV@Gin@artifact}{\define@key{Gin}{artifact}[true]{}}{}
\makeatother

\begin{document}

\title[Whose Dream Are We Drawing?]{Whose Dream Are We Drawing?\\
Creative Performance, Homogeneity, and Conformity to\\
AI Ideas in Visual Creative Tasks}

\settopmatter{authorsperrow=4}
\author{Fumeng Yang}
\orcid{0000-0002-8401-2580}
\affiliation{%
  \institution{University of Maryland}
  \city{College Park}
  \state{MD}
  \country{USA}}
\email{fy@umd.edu}

\author{Dhanya Krishnan}
\orcid{0009-0004-2328-1041}
\authornote{Both authors contributed equally to this research.}
\affiliation{%
  \institution{University of Maryland}
  \city{College Park}
  \state{MD}
  \country{USA}}
\email{dhanyak@umd.edu}

\author{Simran Gawri}
\orcid{0009-0006-0568-0115}
\authornotemark[2]
\affiliation{%
  \institution{University of Maryland}
  \city{College Park}
  \state{MD}
  \country{USA}}
\email{sgawri@umd.edu}

\author{Yuyang Wang}
\orcid{0009-0000-5947-1657}
\affiliation{%
  \institution{University of Maryland}
  \city{College Park}
  \state{MD}
  \country{USA}}
\email{yuyangw@umd.edu}

\renewcommand{\shortauthors}{Yang et al.}

\begin{abstract}
\genai is entering creative work amid concerns that it may undermine human creativity.
We examine how seeing pre-generated, curated \ai ideas (\ie images) affects creative performance, homogeneity across people, and conformity to \ai ideas during exposure and one week later.
In a preregistered online experiment, 209 participants completed shape-completion and metaphor-drawing tasks in Week~1 with no \ai, a small set of common \ai ideas, the same set with divergence instructions, or a larger, broader set.
One week later, 154 returned to repeat both tasks without \ai images. None of the \ai conditions clearly improves creative performance.
In Week~1 shape completion, the small set increases homogeneity for circles and conformity for both shapes; compared with no \ai, the broader set increases conformity without clearly changing homogeneity; with divergence instructions, neither measure differs clearly from no \ai.
Conformity may thus show how \ai ideas shape what people draw, beyond homogeneity.
\end{abstract}



\begin{teaserfigure}
\includegraphics[width=\textwidth]{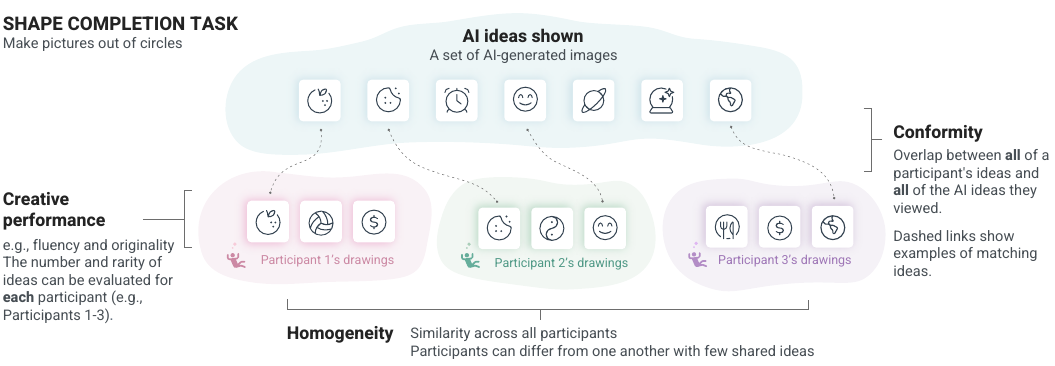}
\vspace*{-15pt}
\caption{\textbf{Illustration of creative performance, homogeneity, and conformity to \ai ideas in a drawing task of shape completion.}
We examine how seeing \ai-generated images influences the ideas people convey in drawing tasks. We use pre-generated, curated images and require no prompting.
In this task, participants turn given shapes (\eg circles) into drawings.
Participants with different drawing experiences can convey the same idea in various styles or levels of detail; we compare the ideas that drawings convey.
Creative performance can capture individual creativity (e.g., fluency and originality) for each participant, homogeneity measures similarity in ideas across participants, and conformity measures overlap between all of a participant's ideas and the set of \ai ideas they viewed.
Icons used in this figure are under a Flaticon license.\looseness=-5
}
\vspace*{10pt}
\Description[Three ways to compare ideas in shape completion]{Seven AI-generated circle drawings appear above three groups of drawings, one group per participant. Creative performance is measured within each participant’s group by counting valid drawings (fluency) and assessing how rare their ideas are (originality). Homogeneity measures how often different participants draw the same idea. Conformity measures how often a participant’s ideas match the AI ideas they saw. Dotted lines connect examples of matches, including a smiling face and a globe. The three participants share few ideas with one another, although each draws at least one idea from the AI set.}
\label{fig:teaser}
\end{teaserfigure}

\maketitle

\section{Introduction}
\label{sec:intro}

Creativity is among the most consequential human capabilities~\cite{Rhodes1961Creativity,Plucker2004Why}.
It underpins discovery in the sciences~\cite{Dorado2020Novel}, expression in the arts~\cite{Kozhevnikov2013Creativity,Oros2026Help}, and problem-solving in everyday and professional life~\cite{Kaufman2008Beyond}.
As generative artificial intelligence (\genai) becomes widely adopted, people increasingly turn to it for creative work in writing~\cite{Bhat2026Reactive,shu2024luminate}, music composition~\cite{kim2025amuse}, visual design~\cite{Fu2026Decoupling,Wadinambiarachchi2024Effects}, and beyond.
While these tools open new opportunities for creativity support, they also raise concerns that the use of \ai may constrain or undermine human creativity~\cite{Gero2026Planning,Carrera2026Where,Anderson2024Homogenization,Doshi2024Advance,Meincke2025Diversity}.
Much  work has examined verbal creativity, from general ideation tasks such as the Alternative Uses Test~\cite{Kumar2025Human,Anderson2024Homogenization} to more situated activities such as short-story writing~\cite{Doshi2024Advance}.
These studies generally point to a double-edged effect: \ai may improve immediate creative performance, yet also reduce diversity across people or hurt subsequent unassisted performance~\cite{Doshi2024Advance,Anderson2024Homogenization,Meincke2025Diversity,Kumar2025Human}.
These findings motivate interventions to mitigate homogenization~\cite{Anderson2024Homogenization} and alternative forms of human--\ai interaction~\cite{Kumar2025Human}.

Beyond creative performance and homogeneity, classic creative-cognition research describes an exemplar-conformity effect: concepts or features presented in examples become disproportionately likely to recur in subsequent creations~\cite{Smith1993Constraining,Marsh1996Examples,George2020Need}.
Recent studies have likewise examined fixation on, or adoption of, \ai-generated ideas~\cite{Wadinambiarachchi2024Effects,Ashkinaze2025AI,Fu2026Decoupling}.
People may draw on different ideas from the same set of \ai-generated images and still produce diverse ideas.
Measuring conformity therefore captures how \ai changes what people produce.
If conformity accumulates, a broader concern is that \ai-generated ideas may become part of what people draw on later, gradually shaping human ideation space.

Verbal creativity is also only one facet of human creativity, which involves partly distinct visual, verbal, and domain-specific capabilities~\cite{Sternberg2009Domain,Palmiero2010Abilities,Palmiero2015Domain}.
Visual creativity supports the development and communication of ideas in art, design, and engineering~\cite{Kozhevnikov2013Creativity,Charyton2008CEDA}.
It draws on mental imagery, perceptual associations, and the transformation or reinterpretation of spatial forms~\cite{Kozhevnikov2013Creativity,Palmiero2015Domain}.
Visual  and verbal creativity are only modestly correlated~\cite{Ulger2015Structure,Clapham2004Convergent,Kim2017Torrance}, so evidence from verbal tasks cannot be assumed to carry over to visual creative tasks such as drawing.
Drawing is also a natural setting for measuring conformity.
The exemplar-conformity effect was established with drawing tasks~\cite{Smith1993Constraining,Marsh1996Examples}, and image-generation models now supply such examples, often repeating ideas for similar prompts from different users~\cite{Brown2020Language}.\looseness=-5

To this end,  we conducted a preregistered, two-week experiment with 209 participants recruited through Prolific, varying both the \ai-generated visual ideas shown and the instructions for using them.
We drew on the creativity literature to adapt two drawing tasks, and showed participants pre-generated and curated \ai images, so the task required no prompting and did not depend on prompting skill.
To capture divergent visual thinking, we used a shape-completion task adapted from the \ttctFull{} (\ttct)~\cite{TorranceTTCT,Kim2006Latent}, in which participants transformed circles or pairs of lines into recognizable objects or pictures.
To examine more convergent visual thinking, we used a metaphor-drawing task in which participants represented a word through a drawing.
In Week~1, participants completed both tasks without \ai (\noai), with a small set of common \ai ideas (\aisimple), with the same small set and instructions to diverge (\antiai), or with a larger, curated set of diverse ideas (\aimany).
In Week~2, returning participants repeated the tasks without \ai images so we could examine whether the influence of the Week 1 images persisted.

Our scoring procedure combines manual annotation, human ratings, and computational measures.
For shape completion, we built upon the \ttct scoring standard and manually coded 5,430 drawing responses at the idea level.
We measured \measure{fluency} as the number of valid ideas, \measure{originality} based on statistical infrequency, \measure{homogeneity} as idea overlap among participants, and \measure{conformity} as overlap with the \ai ideas they saw (\eg the pre-generated images in our experiment).
For metaphor drawing, a separate group of 151 Prolific participants rated the \measure{appropriateness} and \measure{novelty} of 1,427 drawings, and we computed cosine similarity based on model-generated content descriptions~\cite{Zhou2024Generative}  to quantify \measure{homogeneity} and \measure{conformity}.
We then analyzed the data using Bayesian multilevel models to account for repeated measures and dependencies among observations.\looseness=-5

In doing so, we make two primary contributions:
\begin{itemize}[leftmargin=10pt, topsep=0pt, itemsep=3pt, label={$\bullet$}]
    \item Empirically, we measure how three ways of using pre-generated and curated \ai images  affect creative performance, homogeneity, and conformity across two drawing tasks and two sessions.
None of the three \ai conditions clearly improves measured creative performance  over \noai.
In Week~1 shape completion, for circles, \aisimple tends to yield the lowest fluency, with \textbf{fewer} valid ideas than \aimany (posterior median and 95\% credible interval: 9.32 [7.06, 12.07]  vs.\ 14.72 [11.51, 18.24]); its originality, scored against idea prevalence in our full sample, is also lower than in \noai (2.48 [2.20, 2.77] bits vs.\ 2.91 [2.62, 3.18] bits).
In metaphor drawing, measured creative performance does not differ clearly.

The results of shape completion also point to a dissociation between homogeneity and conformity.
In Week~1, \aisimple leads to \textbf{higher} homogeneity for circles and \textbf{higher} conformity for both shapes; \aimany shows \textbf{no clear} difference from \noai in homogeneity but  much \textbf{higher} conformity than its \noai baseline (circles: .48 [.37, .59] vs.\ .28 [.20, .36]; pairs of lines: .27 [.20, .36] vs.\ .11 [.073, .15]); in \antiai neither measure differs clearly from \noai.
In Week~2, both \aisimple and \aimany show \textbf{higher} homogeneity than \noai for pairs of lines; both generally show \textbf{weaker} conformity than in Week~1, although it may remain \textbf{higher}  than the \noai baseline for both shapes in \aisimple and for pairs of lines in \aimany.
The results of metaphor drawing are preliminary for homogeneity and conformity, and we draw no conclusions from them.

\item Methodologically, we show how human--\ai visual creativity can be studied and measured.
Verbal creativity research has a rich toolkit of tasks and automated scoring methods, while comparable tools for visual creativity are relatively scarce.
We adapt two task designs (shape completion and metaphor drawing) and operationalize four measures for each task.
Building on the classic exemplar-conformity effect, we separate conformity to \ai ideas from homogeneity across people. Although these measures have room for improvement and some warrant further validation, future work can build upon our scoring protocol, measures, and materials (also see \cref{sec:method-reflection}).
\end{itemize}

\myparagraph{Ethics, Preregistration, and Transparency.}
Our institutional review board approved all human-subjects experiments, and all participants provided informed consent.
Participants were compensated in accordance with Prolific's guidelines.
The experiment and primary analyses were preregistered, with documented modifications to model-fitting details, baselines, and secondary models.
The preregistration, analysis code, scripts, and de-identified data are available at
\url{https://doi.org/10.17605/OSF.IO/VEMRX}.  

\section{Background and Related Work}
\label{sec:related-work}

\subsection{Creativity  Constructs}
\label{sec:creativity-constructs}

Creativity has long been understood as multifaceted and difficult to measure~\cite{Rhodes1961Creativity,Said2017Approaches,Plucker2004Why}.
Many frameworks have sought to define and operationalize it~\cite{Said2017Approaches,Gafour2020Creative,He2017Past,Kwon1996Exploratory}.
Since Rhodes' foundational analysis~\cite{Rhodes1961Creativity}, the creativity field has understood its subject through four strands: \textit{person} (personality, traits, attitude), \textit{process} (motivation, thinking), \textit{product} (outcome), and \textit{press} (environment, context)~\cite{Rhodes1961Creativity,Said2017Approaches}, motivating measurements from personality inventories to psychometric tests~\cite{Said2017Approaches,ElMuradWest2004Creativity}.
    An important distinction within \textit{process} is between \textit{divergent thinking} (generating diverse ideas) and \textit{convergent thinking} (narrowing toward one best solution)~\cite{Cropley2006Convergent,Guilford1956Structure,Fu2026Decoupling,Kumar2025Human}.

The literature generally agrees that creativity can be decomposed into two core dimensions: \textit{novelty} ({originality} or {uniqueness}) and \textit{effectiveness} ({utility}, {usefulness}, or {appropriateness})~\cite{Runco2012Definition,Dorado2020Novel,Walia2019Dynamic,Amabile1983Social,Diedrich2015Novel}.
Some add dimensions such as \textit{intentionality}~\cite{Weisberg03042015}, \textit{agency}~\cite{Gaut2010Philosophy}, \textit{surprise}~\cite{Simonton2012Patent}, \textit{aesthetics}~\cite{Kharkhurin2014Creativity,Fu2026Decoupling}, \textit{authenticity}~\cite{Kharkhurin2014Creativity}, \textit{relevance}~\cite{Fu2026Decoupling}, and \textit{insightfulness}~\cite{Ward1999Creative};
others decompose divergent production into \textit{fluency}, \textit{flexibility}, \textit{originality}, and \textit{elaboration}~\cite{Guilford1956Structure,Kim2006Creativity,Kim2006Latent,Cropley2000Creativity}.
Here we distinguish people's creative potential from their \textit{creative performance}, or the creativity demonstrated in a particular task and context~\cite{Cropley2000Creativity}.
We use those standard measures to assess individual creative performance, complemented by measures of how similar people's ideas are to one another (\textit{homogeneity}) and to the \ai-generated visual ideas they saw (\textit{conformity}).

Also, creativity is not a unitary capacity. It is at least partly domain-specific, and verbal and visual creativity in particular have long been studied as different forms~\cite{Sternberg2009Domain,Kozhevnikov2013Creativity,Palmiero2010Abilities,Palmiero2015Domain}.
Although the two share processes for generating and evaluating ideas, they draw on partly distinct abilities and neural systems~\cite{Palmiero2010Abilities,Chen2019Brain,Gao2023Unity}.
Behaviorally, visual creativity is tied to restructuring and transforming mental imagery, whereas verbal creativity relies on verbal and semantic abilities~\cite{Palmiero2010Abilities,Palmiero2015Domain}; neurally, individual differences in verbal creativity are more strongly associated with the language network, and those in visuospatial creativity with the somatomotor network~\cite{Gao2023Unity}.
These findings suggest that these are two different abilities that should be evaluated separately.

\subsection{Creativity Tests}
\label{sec:creativity-tests}
A major psychometric tradition operationalizes creativity as \textit{divergent thinking}, most prominently through the Torrance Tests of Creative Thinking (\ttct)~\cite{TorranceTTCT,Kim2011Creativity,Runco10112010}.
It is among the most reliable and widely used creativity tests for both adults and children~\cite{Kim2011Creativity,Kim2006Creativity,Kim2006Latent,Sternberg2009Domain,ElMuradWest2004Creativity}, despite debates over its predictive validity and contemporary relevance~\cite{Baer2011Divergent,RuncoAcar2012Divergent,Sternberg2009Domain}.
Related instruments include the Test for Creative Thinking–Drawing Production (\tctdp)~\cite{Urban2005Assessing} and the Alternative Uses Test~\cite{Guilford1967Nature,Fu2026Decoupling,Kumar2025Human}.
\textit{Convergent-thinking tasks} include the Remote Associates Test~\cite{Kumar2025Human, Wu2020Systematic} and the Anagram test~\cite{Fu2026Decoupling,Bowden1997}.
Most of these instruments are verbal, whereas existing figural measures focus primarily on divergent thinking.
We therefore draw on two sources, classic psychometric instruments and recent creativity experiments to design our tasks.\looseness=-5

\begin{figure}[tbp]
\centering
\includegraphics[width=\columnwidth]{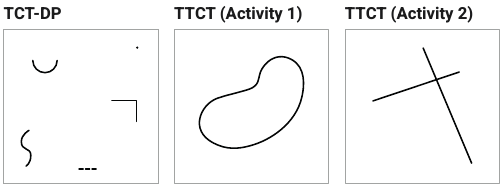}
\vspace*{-20pt}
\caption{\textbf{Example stimuli from \textsc{tct-dp} and Activities 1 and 2 of the \ttct.} These tasks ask people to produce a meaningful drawing from the incomplete strokes in multiple instances; people select and execute a single idea for each stimulus.}
\Description[Starting shapes from three drawing activities]{Three panels show the marks people are asked to turn into pictures. On the left, the Test for Creative Thinking–Drawing Production presents a U-shaped curve, a dot, a right angle, a wavy line, and a short dashed line scattered across a square. The other two panels show examples from the Torrance Tests of Creative Thinking. Activity 1 starts with a single closed, bean-shaped outline. The Activity 2 example starts with two straight lines of different lengths crossing at an angle.}
\label{fig:stimuli}
\end{figure}

\myparagraph{\ttctFull (\ttct).}
The \ttct has two versions, Verbal and Figural, each with two parallel forms (A and B).
Here, we discuss only the \ttct figural test, which consists of three activities: (1) picture construction, (2) picture completion, and (3) repeated figures of lines (form A) or circles (form~B)~\cite{Kwon1996Exploratory,Kim2011Creativity,Kim2006Creativity,Kim2006Latent,TorranceTTCT}.
In the original \ttct, these activities were paper-and-pencil-based, but a computerized form using a mouse has been validated~\cite{Kwon1996Exploratory}.
Each activity is designed to be a 10-minute drawing task to complete and extend an incomplete shape, ranging from one instance (Activity 1) to up to 36 instances (Activity 3; 30 sets of parallel lines and 36 circles~\cite{Kwon1996Exploratory}).
Activities 1 and 2, as well as similar visual-completion tasks (\eg \tctdp~\cite{Urban2005Assessing}), present participants with a fixed set of stimuli and ask them to develop one drawing for each stimulus.
Although these tasks primarily assess divergent thinking, they require participants to converge on and execute a single idea (see \cref{fig:stimuli}).
We consider Activity~3 to align most closely with divergent thinking, as participants are asked to generate as many objects or pictures as possible from repeated shapes.
While \ttct is a commercial test, we adopt the publicly available materials~\cite{TorranceTTCT} and replicate the shape-completion task. \looseness=-5

\myparagraph{Metaphor Generation.} To have a complementary task that engages more convergent thinking, we draw on visual-production tasks that require a single response to an instruction.
One candidate is Pictionary~\cite{Saggar2015Pictionary}, in which participants depict a given word for others to identify; however, its words tend to be concrete (``vote'', ``snore''), leaving little room for creative interpretation.
We therefore turn to metaphor generation~\cite{DiStefano02102025,LubartGetz1997Emotion,Silvia2012Making,Benedek2014Creating}.
Like the remote associates underlying convergent-thinking tests~\cite{Mednick1962Associative,Wu2020Systematic}, generating a metaphor for a word requires searching semantic memory for a source concept that maps meaningfully onto a given topic~\cite{deBarros2010Metaphor}.
Consistent with this, metaphor quality is predicted by fluid intelligence and executive abilities~\cite{Silvia2012Making,BeatySilvia2013Metaphorically,Chiappe2007Working}, reflecting the top-down processing that distinguishes convergent from divergent thinking.
While much of this line of work remains verbal, metaphor is conceptual~\cite{Lakoff1980Metaphors} and is routinely realized pictorially in advertising, film, and graphic design~\cite{Forceville1996Pictorial,Forceville2009Multimodal}; producing visual metaphors is an established creative practice that HCI systems have sought to support~\cite{Kang2021MetaMap}.
We therefore ask participants to provide a single constrained response to visually represent a concept.
We do not treat this task as purely convergent, but it leans further toward convergent processing than the shape-completion task.

\subsection{AI, Creativity, and Homogenization}
\label{sec:rw-ai}

Since 2023, large language models (\llm{s}) and multimodal generative models have been widely adopted.
Because these models generate outputs by sampling from learned probability distributions~\cite{Brown2020Language}, similar prompts from different users may yield similar outputs.
They have nevertheless opened many directions at the intersection of creativity and \genai.
Many studies benchmark \llm creativity with evaluation frameworks and curated datasets~\cite{Zhao2025Assessing,Fukuda2025Building,Hou2026Creativity,Bhat2025Creativity,Fein2026Litbench}, or with human preference data for training and assessing creative writing~\cite{Fein2026Litbench,Bhat2025Creativity}.
Others compare \llm outputs with human responses, finding that \ai performs on par with average humans on standard divergent-thinking tests~\cite{Guzik2023Originality,Hubert2024Creative,Cropley2023Creative,Sun2025Large}.
At scale, however, \llm responses are less diverse than humans' and rarely match the most creative humans~\cite{Wang2026Creative} or professional writers~\cite{Chakrabarty2024Art}.
In the realm of human--\ai interaction, work on \ai for creativity support and co-creation spans course preparation~\cite{lu2023readingquizmaker,fan2024lessonplanner,Cui2026Ripplet,kang2025tutor}, writing~\cite{shu2024luminate,Bhat2026Reactive,Gero2026Planning,Siddiqui2026Siddiqui,Carrera2026Where}, music composition~\cite{kim2025amuse}, and video creation~\cite{Halperin2025Underground,hug2025video}.
These studies typically focus on productivity and the subjective experience of creating~\cite{lu2023readingquizmaker,fan2024lessonplanner}, including  whether creating with it feels more exploratory, agentic, and engaging~\cite{kim2025amuse,Remy2020Evaluating}.

Kumar \etal called attention to the question---how exposure to \ai affects human creativity---using divergent (the Alternate Uses Task) and convergent (the Remote Associates Test) thinking tasks ~\cite{Kumar2025Human}.
They found that improvements in creative performance during the \ai-assisted sessions did not carry over to subsequent unassisted sessions; in some conditions, participants performed even worse.
Likewise, a growing body of work examines how interacting with \ai influences creative performance in verbal ideation and writing~\cite{Kumar2025Human,Holzner2025Generative,Meincke2025Diversity,Doshi2024Advance,Moon2025Homogenizing,Anderson2024Homogenization,Abdulhai2026LLM}, visual ideation and production~\cite{Fu2026Decoupling,Wadinambiarachchi2024Effects}, digital art~\cite{Zhou2024Generative}, and music composition~\cite{Oros2026Help}.
Doshi and Hauser found that \ai story ideas made individual stories more novel but the pool of stories more similar~\cite{Doshi2024Advance}, and Anderson \etal found that ChatGPT-assisted participants produced ideas that were more homogeneous across participants~\cite{Anderson2024Homogenization}.
Despite exceptions~\cite{Ashkinaze2025AI}, a meta-analysis of 28 studies found that working with \genai produced a small improvement in individual creative performance but a larger reduction in the diversity of outputs across participants~\cite{Holzner2025Generative}.
Together, these studies establish that the use of \ai can affect both creative performance and the collective diversity of outputs~\cite{Kumar2025Human,Doshi2024Advance,Anderson2024Homogenization}.
We build on them with a controlled study of visual creativity that compares different ways of presenting and using \ai-generated ideas and further examine conformity. \looseness=-5

It is worth mentioning that similar homogenization and fixation problems have also been studied in visual design~\cite{Fu2026Decoupling,Wadinambiarachchi2024Effects,Zhou2024Generative} (\eg designing the look of a robot).
For example, Wadinambiarachchi \etal found that ideating with an \ai image generator increased fixation on an initial example, with participants producing fewer, less varied, and less original ideas than a no-\ai baseline~\cite{Wadinambiarachchi2024Effects}.
We consider our construct of visual creativity similar to the underlying qualities measured in these studies.
Our experiment complements these studies by controlling what participants see. This removes prompting skill as a confound and allows us to vary the  \ai ideas and measure conformity.\looseness=-5

\section{Experimental Design}
\label{sec:method}

\begin{figure*}
\begin{center}
\includegraphics[width=\textwidth]{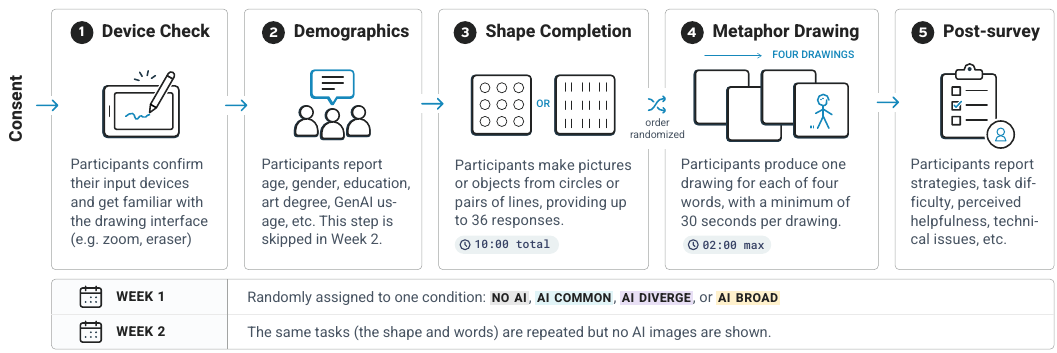}
\vspace*{-15pt}
\caption{\textbf{Overview of the experiment procedure}. After providing consent, participants complete a pre-survey, perform the shape-completion and metaphor-drawing tasks in randomized order, and complete a post-survey about their experience.}
 \Description[Two-week experiment procedure]{After consent, participants check their drawing device, practice with the interface, and answer demographic questions. They complete two tasks in random order and then answer a survey about their experience. In shape completion, they have ten minutes to turn up to 36 circles or pairs of lines into pictures. In metaphor drawing, they spend 30 seconds to two minutes on each of four words. In Week 1, participants are randomly assigned to No AI, AI Common (four examples), AI Diverge (four examples with instructions to draw different ideas), or AI Broad (up to 36 examples). In Week 2, they repeat the same shape and words without AI images and skip the demographic questions.}
 \label{fig:overview}
 \end{center}
\end{figure*}

Our study has three goals: (1) to systematically examine how seeing \ai-generated ideas affects human performance, homogeneity, and conformity in visual creative tasks, (2) to compare ways of presenting these ideas and instructing people to use them, and (3) to assess whether effects carry over to unassisted work one week later.
Using pre-generated and curated \ai images, we designed two drawing tasks (shape completion and metaphor drawing, detailed below) at different points on the divergent--convergent spectrum, and four experimental conditions:

\begin{itemize}[itemsep=2pt, leftmargin=10pt]
    \item \noai No \ai-generated visual ideas are shown;\footnote{We use ``\ai-generated (visual) ideas'' to emphasize the underlying ideas and ``\ai-generated images'' to refer to the images themselves.}
     participants complete the tasks independently, serving as a baseline.

    \item \aisimple Participants are shown four \ai-generated ideas selected for each task (see {\normalfont\sffamily Image Selection} in \cref{sec:shape-completion}).
    Participants are told that these images are optional inspiration; they may use or ignore them.
    This condition is designed to resemble an ordinary use case in which image-generation models return four variants by default.

    \item \antiai Four ideas selected as in \aisimple are shown, but participants are explicitly instructed to diverge from them, creating deliberate friction between the \ai ideas and participants~\cite{Ward2011Productive,Hagel2005Productive}.
    This condition tests whether changing the instructions for using these ideas can influence creative performance and homogeneity; using the same image-selection procedure allows a direct comparison with \aisimple.

    \item \aimany Participants see a larger, curated set of \ai-generated ideas produced through prompt engineering to broaden the range of content.
    This condition tests whether such a set reduces homogeneity and whether participants nonetheless conform to the \ai ideas.
    For consistency, we chose a target set size of 36 for both tasks; blank images produced by the model were discarded. Participants are also told that these images are optional inspiration.
\end{itemize}

The conditions differ in three respects: whether participants see \ai ideas (\noai vs.\ the others); how they are asked to use those ideas (\aisimple vs.\ \antiai); and whether the ideas are a few common ones or a broader set, as better prompting might produce (\aisimple vs.\ \aimany), although this varies the size, diversity, and quality of the set. \antiai thus differs from \noai in the first two. We did not ask participants to avoid the broader set, as avoiding so many ideas is very difficult.
As instructions alone may influence creativity~\cite{George2020Need}, all conditions included general instructions to ask and remind participants to be creative: ``\textit{try to think of things that no one else will think of}'' (shape completion) and ``\textit{...creatively represents the word}'' (metaphor drawing). The latter instruction was worded differently to avoid conflicting with the requirement to represent the word appropriately.

\begin{figure}[bp]
\centering
\includegraphics[width=\columnwidth]{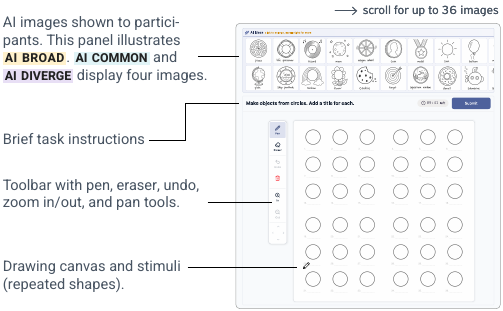}
\vspace*{-15pt}
\caption{\textbf{Experiment interface (shape completion)}. This shows the main widgets. The metaphor-drawing task uses the same interface with different instructions and a blank canvas. For complete screenshots and instructions, see Appx.~D. }
\Description[Shape-completion interface]{In the AI Broad example, two rows of labeled AI thumbnails run across the top of the screen. Participants can scroll horizontally through up to 36 images. AI Common and AI Diverge show four. Below the images, an instruction asks participants to make objects from circles and title each one. A countdown timer and Submit button sit to the right. The canvas contains six rows of six circles, each with a line for a title. A vertical toolbar to the left provides pen, eraser, undo, clear, zoom, and pan controls.}
\label{fig:interface}
\end{figure}

An overview of the experimental design is shown in \cref{fig:overview}.
In Week~1, participants gave informed consent, completed a device check and a demographic questionnaire, performed the two drawing tasks, and answered a post-study survey.
They were randomly assigned to one of the four conditions and completed both tasks under that condition, with task order randomized across participants.
In Week~2, returning participants repeated the two tasks without \ai ideas, skipping the demographic questionnaire.
The experiment ran online and used a simple drawing canvas with \iconpen pen, \iconeraser~eraser, \iconundo undo, \iconclear clear, \iconzoomin zoom-in, and \iconzoomout zoom-out (see \cref{fig:interface}). All \ai images were displayed at a legible size and could also be enlarged; for \aimany, participants scrolled to see all \ai images.
Throughout the experiment, we emphasized to participants that they should aim for recognizable ideas rather than visually polished drawings.

\subsection{Design of the Shape-Completion Task}
\label{sec:shape-completion}

As discussed in \cref{sec:creativity-tests}, we first seek a task that operationalizes divergent thinking.
Among extant figural-creativity tasks (\eg \tctdp and \ttct), we consider Activity 3 of the \ttct to best serve this purpose; the task requires people to generate as many pictures or objects as possible from repeated circles or pairs of lines (see \cref{fig:overview}, Step~3).
It elicits multiple ideas from minimal visual stimuli and primarily captures divergent thinking.
In practice, we also found that \genai models responded more reliably to these stimuli than to other incomplete strokes (\eg \cref{fig:stimuli}), because the shapes can be specified explicitly in the prompt.
Prompting an image-generation model to produce valid responses was nevertheless much harder than generating text with an \llm. We undertook prompt engineering, generation, quality assessment, and image selection as follows.\looseness=-5

\myparagraph{Prompt Engineering, Image Generation \& Post-processing.}
We adopted both forms of \ttct Activity 3 (circles and pairs of lines).
We tested Nano Banana and OpenAI multimodal models and found that the latter produced substantially better results.
We then conducted over 500 prompt iterations through the OpenAI API,\footnote{We conducted these iterations in June 2026 through a customized interface built for this purpose. At that time, GPT-5.5 was OpenAI's newest model.} varying the model (GPT-5.5, GPT Image 2, etc.), output quality, reference images, reasoning effort, the number of images per output (\eg as a grid), and our prompts.
Since Activity 3 provides 30 or 36 instances~\cite{Kwon1996Exploratory}, we settled on 6$\times$6 grids for both shapes.
In the final version of our prompt, we requested a 6$\times$6 grid of black monoline drawings with a hand-drawn style, along with  visible grid lines to facilitate subsequent cropping; we also added a textual description of the repeated shape itself to improve its placement and incorporated the original \ttct instructions.
Our final generation used \texttt{gpt-image-2-2026-04-21} with extra-high reasoning, high image quality, and 2880$\times$2880 px output, producing 10 variants for each shape via API calls{; Appx.~C provides the complete prompt and  generation parameters}.
We cropped each grid into individual images.
Because the generated images contained visible halo artifacts~\cite{Sendjasni2026MultiFeature}, we adjusted the tone curves to remove them so that visual quality would not become a confounding factor (see Fig.~C.1), and then rescaled each crop to 500$\times$500~px.\footnote{The smaller images in one output grid may not have equal size, so they are not necessarily 480$\times$480 px.}
We also manually inspected every image and removed any remaining artifacts.

\begin{figure*}[t]
\begin{center}
\includegraphics[width=\textwidth]{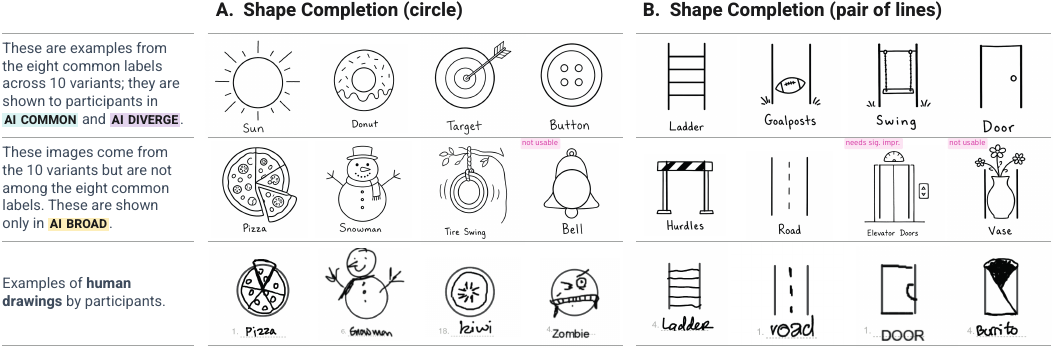}
\vspace*{-17pt}
\caption{\textbf{Examples of \ai-generated visual ideas and participant drawings for the shape-completion task}. The gray numbers and dashed lines in participant drawings are part of the task canvas.}
\vspace*{-8pt}
\Description[AI and participant examples of shape completion]{Two side-by-side grids show circles on the left and pairs of vertical lines on the right. The top row shows common AI ideas, including a sun and a doughnut made from circles, and a ladder and a swing made from lines. The middle row shows additional AI Broad examples, including a pizza, a tire swing, a road, and a vase. The bell and vase are marked unusable, and the elevator doors are marked as needing improvement. The bottom row shows participant drawings. Some repeat ideas from the AI rows, such as pizza and ladder. Others include a kiwi and a zombie made from circles and a burrito made from a pair of lines.}
 \label{fig:completion_examples}
 \end{center}
\end{figure*}

\myparagraph{Quality Assessment.}
During prompt engineering, we observed that  GPT Image 2 performed much better on circles than on pairs of lines.
Despite our best efforts, generated images often failed to integrate the original lines, or depicted a valid idea that needed significant improvement (see \cref{fig:completion_examples}).
To characterize them and control the images displayed to participants, we rated every cropped-out image on a five-level scale: \textit{perfect}, \textit{nearly perfect}, \textit{passable}, \textit{needs significant improvement}, and \textit{not usable} (see Appx.~C.2 for examples).
Two authors rated independently; we report Gwet's AC~\cite{GwetAC} (0.77, substantial agreement) as the distribution was highly skewed.
A third author provided a rating for all disagreements; when the third author was uncertain or provided a different rating, the first two authors discussed the image and assigned a final rating.
For circles, every 6$\times$6 grid variant contained at least 32 images (88.9\%) rated \textit{perfect} or \textit{nearly perfect}, averaging 95.3\% across variants; for pairs of lines, the average was 61.7\%.
We therefore distinguish the two shape types in subsequent analyses.
We provide the raw, cropped, and processed images, along with their quality ratings, in \sm. \looseness=-5

\myparagraph{Image Selection.}
To control the ideas shown to participants, we assigned an idea label to each cropped-out image.
Initial labels were based on the generated titles and image content; we merged labels representing the same underlying idea.
We later used a similar procedure to label human responses and revisited the labels for \ai-generated images during that process (see \cref{sec:analysis-shape}).
Many ideas recurred across the 10 variants.
For circles, eight labels appeared in all 10 variants: \idealabel{bomb}, \idealabel{button}, \idealabel{crystal ball}, \idealabel{donut}, \idealabel{magnifying glass}, \idealabel{porthole}, \idealabel{sun}, and \idealabel{target}.
For pairs of lines, five labels appeared in all 10 variants: \idealabel{chopsticks}, \idealabel{curtains}, \idealabel{goalposts}, \idealabel{ladder}, and \idealabel{swing};
to construct a pool of the same size, we added \idealabel{elevator}, which appeared in 9 variants, and \idealabel{bridge} and \idealabel{door}, which each appeared in 8 variants.

For every idea in these two pools, at least one image was rated \textit{perfect} or \textit{nearly perfect} in our quality assessment.
Each participant in \aisimple and \antiai was therefore shown four ideas randomly selected from the corresponding pool, each represented by an image with one of these ratings.
For each participant assigned to \aimany, we presented all nonblank images from one complete 6$\times$6 grid variant.
To keep the images legible in the interface, we initially displayed two rows of 9 images (\cref{fig:interface}, top), with the remaining images available through scrolling, and explicitly encouraged participants to do so.
The order of images was randomized to avoid position effects~\cite{Joachims2007Evaluating}, but each column contained at least one \textit{perfect} or \textit{nearly perfect} image, so that participants would not encounter a run of images rated \textit{not usable}  that could undermine their trust in the \ai ideas~\cite{Dietvorst2015Algorithm}.

\myparagraph{Task Design.}
Before beginning, participants saw an example using the other shape type (e.g., those assigned to circles saw an example for a pair of lines).
Participants had 10 minutes to complete the task, following the timing of the original \ttct.
They were shown a 6$\times$6 grid of circles or pairs of lines (see \cref{fig:interface}) and instructed to create as many objects or pictures as possible, generate ideas that no one else would think of, and add a title to each drawing.
We had considered presenting one circle or pair of lines at a time.
However, the original \ttct allows participants to combine multiple shapes into a single drawing and awards bonus points for doing so (\measure{creative bonus}; see \cref{sec:analysis-shape}).
Adding shapes manually would also consume limited task time, so we decided to display all 36 repeats together.
In our pilot with pairs of lines, an unexpectedly large proportion of participants combined many adjacent lines into a single drawing (\eg using a 4$\times$4 subgrid to form a letter B).
We therefore added padding to visually divide the grid into four quadrants.
To minimize interaction overhead, participants titled drawings directly on the canvas rather than entering the titles in separate fields; desktop participants could also use a text tool in the toolbar.
We otherwise followed the original \ttct instructions, with minor adaptations for online administration.
The original and adapted instructions are in Appx.~B.

\subsection{Design of the Metaphor Drawing Task}
\label{sec:metaphor-design}

As discussed in \cref{sec:creativity-tests}, generating a metaphor requires identifying a remote association and integrating it into a coherent interpretation~\cite{Mednick1962Associative,Wu2020Systematic,deBarros2010Metaphor}.
We select visual metaphor generation as a task that leans toward convergent thinking.
Although participants may consider multiple associations, they must settle on one and integrate it into a single drawing.
Operationalizing this task therefore required a target concept (\eg a word) that pushes participants to find and depict a concrete idea for expressing that word.
Because metaphor drawing differs from shape completion in task nature (convergent vs.\ divergent), stimuli (no reference image of a shape), and difficulty for \ai (no shape to preserve), we used different prompts.
Below we describe the selection of these words, followed by prompt engineering and post-processing.

\begin{figure}[bp]
\centering
\includegraphics[width=\columnwidth]{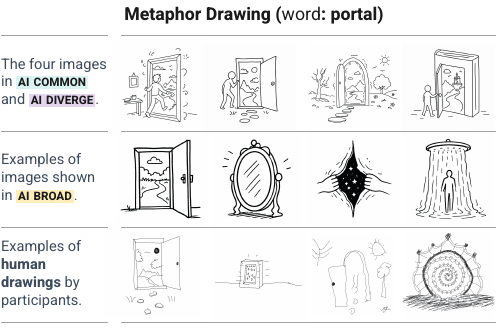}
\vspace*{-15pt}
\caption{\textbf{Examples of \ai-generated images and participant drawings for the word ``\textit{portal}.''}}
\Description[AI and participant drawings for the word “portal”]{A grid has three rows of four drawings. The top row shows the four AI Common and AI Diverge images. All depict doorways opening onto another scene, including a door in a book cover. The AI Broad examples in the middle row show an open door, a standing mirror, hands pulling apart an opening onto stars, and a person standing in a beam beneath a disk. The bottom row shows participants’ drawings, including an open door onto a landscape, a freestanding rectangular portal, an arched doorway, and a spiral surrounded by a web-like frame.}
\label{fig:metaphor_examples}
\end{figure}

\myparagraph{Word Selection.}
Our goal was a varied and manageable set of words rather than an exhaustive list.
We began with the \textsc{lcc} Metaphor Datasets~\cite{Mohler2016Introducing}, which contain 114 candidate words and phrases.
After removing phrases, three authors independently rated each word for concreteness and ease of drawing and flagged potentially controversial ones (\eg \textit{war}); any word flagged by at least one author was removed, leaving 64 candidates.
We then considered lexical ambiguity, synonymy, our ratings of concreteness and drawing difficulty, and age of acquisition (AoA), the age at which a word is typically learned~\cite{Kuperman2012Age}.
We retained words with AoA below 12 to avoid complex vocabulary.
We grouped near-synonyms (\eg \textit{abyss} and \textit{gap}), removed words with multiple meanings (\eg \textit{light}), and excluded words that were too easy or difficult to draw, or too concrete (\eg \textit{tool}), to leave room for creative interpretation.
One author conducted this clustering and screening, and a second author reviewed the decisions; the process was iterative, and a word could be removed at any stage once a clear concern emerged.
We ultimately retained 18 words, the first 9 relatively abstract and the latter 9 relatively concrete:
\textit{abyss}, \textit{desire}, \textit{contamination}, \textit{protection}, \textit{struggle}, \textit{energy}, \textit{control}, \textit{accident}, \textit{aversion}, \textit{vision}, \textit{journey}, \textit{darkness}, \textit{servant}, \textit{magic}, \textit{competition}, \textit{portal}, \textit{business}, and \textit{disease}.
Their AoA values ranged from 5.3 to 11.9. We provide our ratings, AoA, and clusters in \sm. \looseness=-5

\myparagraph{Prompt Engineering, Image Generation \& Post-processing.}
Prompt engineering for this task was substantially easier than for shape completion.
Our prompt specified the visual style and asked the model for a creative idea from which viewers could still infer the target word.
For each word, we generated four variants for \aisimple and \antiai in a batch.
As in shape completion, we also generated one 6$\times$6 grid per word for \aimany; some cells were blank, so each grid contained 30--36 images.
Because each word has many valid visual interpretations, we did not hand-pick images for display; instead, we reviewed all images and confirmed that every grid and batch contained at least one suitable image for the word.
We applied the same cropping and post-processing steps as for shape completion and scaled all images to 500$\times$500 px.
We provide the raw, cropped, and processed images in \sm.\looseness=-5

\myparagraph{Task Design.}
Each participant completed one drawing for each of four words, including two relatively abstract and two relatively concrete words randomly sampled from the 18 words.
Participants had up to two minutes to complete each drawing and were required to spend at least 30 seconds before they could proceed.
Except for the task instructions and \ai-generated images, the drawing interface was identical to that used for the shape-completion task.

\subsection{Pilots and Device Considerations}
We conducted multiple rounds of small pilot studies, each with 5--10 participants, to refine the instructions, test the experimental design, and understand the input devices used by participants recruited through Prolific.
In these pilots, we observed that using a stylus (\eg an Apple Pencil or a pen with a Wacom drawing tablet) generally resulted in more legible drawings.
However, browser APIs cannot reliably verify stylus use, and we had no prior data to estimate the number of eligible participants on Prolific.
We therefore preregistered a recruitment plan that prioritized pen or stylus users, with the fallback that if recruitment fell short within three calendar days, we would admit mouse users, while finger and trackpad users would remain ineligible.
We communicated and verified this requirement in several ways; participants were warned when their self-reported device differed from the pointer type detected by the interface, and those who did not report a pen or stylus were screened out.
All participants in the main study reported using a stylus or Apple Pencil, although some drawings suggested that a mouse may have been used.
Because our preregistered plan already allowed mouse users, we retained these participants.
The pilots led to changing the margin between the repeated shapes (described in \cref{sec:shape-completion}) and to reducing the metaphor-drawing task from six words to four to shorten the experiment.
The pilots also suggested that the selected words were generally interpreted as intended and that the Week~2 retention rate would exceed 50\%.

\subsection{Participants}

The small pilots nevertheless could not provide reliable estimates of effect size.
We therefore preregistered a recruitment plan of 50--55 participants per condition, for a total of 200--220 participants.
The exact number was expected to vary slightly depending on variation in recruitment through Prolific.
Eligible participants were required to have an approval rate of at least 80\% and self-reported English fluency, and we used Prolific's sex-balanced quota sampling.
Participants from all previous pilot studies were excluded from subsequent experiments.
All were also instructed not to search online for ideas; when the study tab lost focus, the interface displayed a reminder to return.
Week 1 recruitment was completed within two calendar days.
Week 2 data collection was completed in a single day, with participants returning six or seven days after completing Week 1.

Week~1 obtained 209 participants (106 men, 101 women, and 2 non-binary); the mean age was 29.6 years ($\sigma = 9.4$).
Of these, 50, 51, 53, and 55 were assigned to \noai, \aisimple, \antiai, and \aimany, respectively; in the shape-completion task, 109 received circles and 100 received pairs of lines.
Participants in \aimany viewed 24.8 images on average ($\sigma = 8.1$).
Mean self-reported drawing experience was 5.42 ($\sigma = 2.45$; 1 $=$ \textit{none at all}, 10 $=$ \textit{professional level}).\footnote{We include a sensitivity analysis with drawing experience as a covariate in Appx.~F.4.}
Mean completion time was 25.0 minutes ($\sigma = 4.8$), and participants were paid \$7.50.

In Week~2, 154 participants returned (73.7\% retention; 79 men, 73 women, and 2 non-binary), of whom 40, 38, 36, and 40 had originally been assigned to \noai, \aisimple, \antiai, and \aimany, respectively, and 81 to circles and 73 to pairs of lines.
Based on their Week~1 responses, mean age was 29.2 years ($\sigma = 8.5$) and mean drawing experience was 5.44 ($\sigma = 2.42$).
Mean completion time was 22.9 minutes ($\sigma = 5.7$), and participants were again paid \$7.50.

Demographically, the returning participants resembled the Week~1 sample.
Perceived task difficulty, however, decreased from Week~1 to Week~2 for both tasks: from 6.25 ($\sigma = 2.42$) to 5.18 ($\sigma = 2.57$) for shape completion, and from 6.13 ($\sigma = 2.38$) to 5.59 ($\sigma = 2.55$) for metaphor drawing (1 $=$ \textit{very easy}, 10 $=$ \textit{very difficult}).
We provide the full descriptive results from the pre- and post-surveys in \sm.

Following our preregistration, we excluded drawings only when they were blank or nearly blank.
For shape completion, we excluded two participants (0.96\%) from Week 1 and two (1.30\%)  from Week 2; one participant was excluded in both weeks.
These were either blank because of technical issues or, for the participant excluded in both weeks, contained only retraced versions of the lines.
For metaphor drawing, each participant provided four responses.
We excluded 14 of 836 responses (1.67\%) in Week 1 and 11 of 616 responses (1.79\%) in Week 2; they were blank or consisted only of the target word written as text.
All remaining responses were scored and analyzed.\looseness=-10

\section{Scoring and Analysis}
\label{sec:analysis}

\subsection{Overview}
\label{sec:analysis-overview}

Drawing responses from both tasks must first be converted into ideas or representations from which creative performance, homogeneity, and conformity can be computed.
For shape completion, we adapt the \ttct scoring guide, which is based on labeling the main idea depicted in each completed drawing (\eg a smiley face), and compute scores based on these labels.
For metaphor drawing, Prolific raters assess the appropriateness and novelty of each drawing, while homogeneity and conformity are computed from a model-generated description for the content of each drawing, following Zhou \etal~\cite{Zhou2024Generative}.
The same procedures are applied to \ai-generated images.
For each measure, we describe the scoring procedure and then the corresponding statistical model below.

We used Bayesian multilevel modeling as our primary approach to statistical inference.
Rather than applying a series of null-hypothesis significance tests (\textsc{nhst}),  we specify a probability model for the observed data.
Population-level and group-level terms capture our experimental design while accounting for dependencies arising from repeated measurements and shared participants.
Bayesian posterior distributions allow us to interpret the effect size and uncertainty~\cite{Kay2016Researcher,Phelan2019Some,Sarma2020Prior} and avoid dichotomous thinking based on a threshold~\cite{McShane2017Statistical}.
This approach also provides a modern computational extension to conventional \ttct scoring, which was based on manually created rules.

We preregistered the models and weakly informative priors, as well as the inclusion of descriptive and qualitative analyses.
However, after data collection, we revised and modified the \noai baselines for conformity to match the images shown in each \ai condition (detailed below).
As edge cases emerged, we also modified a few model-fitting details and added secondary models. We describe these modifications below.
We fit all models in \texttt{brms}~\cite{Burkner2017brms} using the \texttt{cmdstanr} backend.
Each model was estimated with four chains of 12{,}000 iterations, including 5{,}000 warm-up iterations.
We assessed convergence using $R\_hat$ and bulk and tail effective sample sizes, and checked for divergent transitions.
Below, we present model specifications using \texttt{brms} formulas.
Response-side terms such as \texttt{trials()} follow \texttt{brms} syntax, while predictor terms follow Wilkinson--Rogers notation~\cite{Wilkinson1973Symbolic}, with the \texttt{lme4}/\texttt{brms} extension for group-level terms~\cite{Bates2015lme4,Burkner2017brms}.
Additional sensitivity analyses are included in appendices.  All scripts and model files are in \sm.\looseness=-5

\begin{figure}[h]
\centering
\includegraphics[width=\columnwidth]{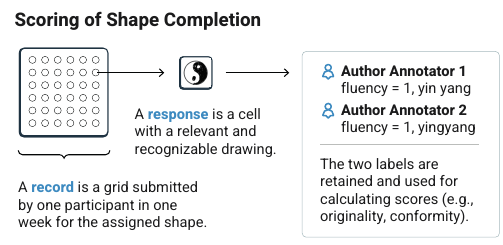}
\vspace*{-18pt}
\caption{\textbf{Illustration of a response and a record in the shape-completion task,} as well as how we label a response. The two annotators may use different labels for the same idea. }
\Description[How shape-completion drawings were scored]{One record is the six-by-six grid a participant submitted for their assigned shape in one week. An arrow picks out one response, a circle completed as a yin-yang symbol. Both annotators count it as one valid drawing. One labels it “yin yang” and the other “yingyang.” Both labels are retained when calculating scores such as originality and conformity.}
\label{fig:response_shape}
\end{figure}

\subsection{Analysis for Shape Completion}
\label{sec:analysis-shape}

In the shape-completion task, a \emph{response} is a completed grid cell with a relevant and recognizable drawing. Blank, irrelevant, unrecognizable, or nearly identical cells are not considered valid.
A \emph{record} is the full set of up to 36 responses produced by one participant for the assigned shape in a given week (see \cref{fig:response_shape}).

\myparagraph{Scoring Process.} Drawing on the \ttct scoring guide~\cite{TorranceTTCT} and related studies~\cite{Kumar2025Human,Doshi2024Advance,Anderson2024Homogenization}, we derive two primary measures of creative performance, \measure{fluency} and \measure{originality}, and three secondary measures, \smeasure{flexibility}, \smeasure{elaboration}, and \smeasure{creative bonus}.
The two primary measures capture relevant idea generation and novelty, roughly aligning with the creativity measures used in the metaphor-drawing task.
Our scoring process first identifies the idea represented by each response and assigns it an idea label.
We initialized the label pool with the list in the \ttct manual for Activities 2 and 3, both of which involve completing visual stimuli, together with the labels assigned to the \ai-generated images (see \cref{sec:shape-completion} above).
Two author annotators independently scored and labeled all human responses and revisited the \ai-generated images, adding new labels to a shared pool as needed.
They were blind to the experimental condition.\footnote{Human drawings and \ai-generated images were, however, easy to tell apart.}
Throughout, the two annotators and a third author discussed the label pool to maintain a shared understanding of granularity: nearly identical drawings were discarded, and slight variations of an idea that expressed creativity received different labels (\eg a confusing face \vs a smiley face).
After annotation, each annotator reviewed their own labels and assignments, merging similar ones and correcting spelling errors, inconsistent granularity, and clear coding errors.
The third author reviewed all assignments, correcting only obvious mistakes and preserving the original judgments in ambiguous cases.\footnote{We built a customized interface for labeling, merging, and reviewing these responses; see Appx.~D.}
We retained both annotators' scores without requiring exact label agreement, as long as the resulting estimates of prevalence were consistent.
Together, they generated 839 idea labels and assigned identical labels to 87.5\% of responses.
These labels also allow us to quantify \measure{homogeneity} and \measure{conformity} as idea overlap among participants and with \ai ideas, respectively.\looseness=-5

\myparagraph{Fluency.}
Fluency is the number of valid responses among the 36 available cells.
The two annotators independently provide one fluency score for each participant$\,\times\,$shape$\,\times\,$week record ($\textsc{icc (a, \small{1})} = 0.98$).\footnote{This is the single-measure, absolute-agreement intraclass correlation coefficient.}
We model these scores using a beta-binomial likelihood to account for variation:
\[
\begin{aligned}
  \mathit{fluency} \mid \texttt{trials(36)}
    &\sim \mathit{condition} * \mathit{week} * \mathit{shape} \\
    &\quad {}+ (1 \mid \mathit{pid}) + (1 \mid \mathit{record\_id})
\end{aligned}
\]
Here, \texttt{trials(36)} specifies the 36 available cells.
Under a logit link, the terms on the right-hand side model the log-odds of the mean probability that a cell is a valid response.
The linear predictor includes the full factorial expansion of condition, week, and shape, allowing condition differences and their changes over time to vary between the two shape types.
The random intercept for $\mathit{pid}$ accounts for repeated observations from the same participant, while $\mathit{record\_id}$ connects the two annotators' scores for the same record.\looseness=-5

\myparagraph{Originality.}
The original \ttct scoring guide assigns originality scores using frequencies from a norming sample of 500 participants collected in the 1970s; for example, \textit{door} is among the 20\% most common responses to pairs of lines and receives 0 points.
We expect the prevalence of ideas to have changed over the past half-century and considered these discrete categories too coarse.
We therefore derive originality from the empirical prevalence of each idea in our current data~\cite{Forthmann2020Scrutinizing}, separately for circles and pairs of lines.
Specifically, we quantify the originality of each idea label \(\ell\) as its surprisal~\cite{Shannon1948Mathematical}, measured in bits.
For annotator \(r\), shape \(s\), and label \(\ell\), let \(m_{rs\ell}\) denote the number of unique participants whose responses annotator \(r\) coded as \(\ell\) for shape \(s\), and \(N_s\) the number of participants assigned to shape~\(s\).
We estimate the prevalence of the label as \(q_{rs\ell}={m_{rs\ell}}/{N_s}\) and define its originality score as \(O_{rs\ell}=-\log_2 q_{rs\ell}\).
We compute prevalence separately for each annotator and shape but pool across conditions and weeks.
So a label produced by a single participant receives \(\log_2 N_s\) bits, the maximum possible score.
With this pooled norm, a higher originality score indicates a rarer idea in a sample where some people saw \ai ideas. An idea that many participants drew from the \ai ideas thus scores low, whereas under a \noai-only norm it may score high if it is uncommon in all human-only drawings.
    We provide an analysis using a \noai-only norm in Appx.~F.5.
We score each \ai-generated image using the same pooled prevalence estimates,  and top-code labels that appear only in \ai at \(\log_2 N_s\).
Each annotator thus contributes one originality score per valid response ($\textsc{icc(a, \small{1})}= 0.91$).
We model originality with a Gaussian likelihood and the same full factorial as for fluency:\looseness=-5
\[
\begin{aligned}
  \mathit{originality\_bits}
    &\sim \mathit{condition} * \mathit{week} * \mathit{shape} \\
    &\quad {}+ (1 \mid \mathit{pid}) + (1 \mid \mathit{record\_id}) + (1 \mid \mathit{response\_id})
\end{aligned}
\]
With an identity link, the right-hand side models the expected originality in bits.
The random intercept for
$\mathit{response\_id}$ connects the two scores computed from two annotators' labels  for the same response.

\myparagraph{Homogeneity.}
We quantify homogeneity using human--human (\hh) similarity, defined as the overlap in idea labels between each pair of participants within the same condition, week, and shape type.
For participants $p$ and $q$ in the same condition$\,\times\,$week$\,\times\,$shape, let $c_{pr\ell}$ and $c_{qr\ell}$ be the numbers of responses from $p$ and $q$ assigned label $\ell$ by annotator~$r$, and let $n_{pr}=\sum_{\ell}c_{pr\ell}$ and $n_{qr}=\sum_{\ell}c_{qr\ell}$.
Their similarity is \(S^{\textsc{hh}}_{pqr} = \frac{\sum_{\ell}c_{pr\ell}c_{qr\ell}}{n_{pr}n_{qr}}\), the proportion of response pairs assigned the same label: the numerator is the matched count and the denominator the total number of pairwise comparisons.
Repeated labels from different responses are retained because they represent repeated production of the same idea.
Because the same responses enter many comparisons, individual comparisons are not independent; we use a beta-binomial likelihood:
\[
\begin{aligned}
  &\mathit{n\_matched} \mid \texttt{trials(total)} \sim \mathit{condition} * \mathit{week} * \mathit{shape} \\
  &\qquad\quad {}+ (1 \mid \mathit{mm}(\mathit{pid}_1,\mathit{pid}_2)) + (1 \mid \mathit{pid\_pair}) + (1 \mid \mathit{dyad\_unit})
\end{aligned}
\]
Here, $\texttt{trials(total)}$ specifies the total number of pairwise comparisons, and under the logit link the right-hand side models the log-odds of the mean probability that a response pair shares a label.
The multi-membership term $\mathit{mm}(\mathit{pid}_1,\mathit{pid}_2)$ weights both participants equally and accounts for dependence among pairs that share a participant; $\mathit{pid\_pair}$ captures similarity specific to each participant pair across weeks; and $\mathit{dyad\_unit}$ captures variation specific to each unique combination of participant pair, shape, and week.

\begingroup
\setlength{\emergencystretch}{1.5em}
\myparagraph{Conformity.}
We operationalize conformity to \ai using human--\ai (\hai) similarity, defined as the overlap between a participant's ideas and the \ai-generated  ideas they viewed.
For conditions showing \ai-generated images, the reference set is derived from the images \textbf{actually seen} by that participant.
Let $A_{pr}$ be the set of unique labels assigned by annotator $r$ to participant $p$'s reference images; the matched count is $\sum_{\ell \in A_{pr}}c_{pr\ell}$, and the \hai similarity is \(S^{\textsc{hai}}_{pr} =\nobreak \frac{\sum_{\ell \in A_{pr}}c_{pr\ell}}{n_{pr}}\), the proportion of valid human responses whose label appears in the reference set.
As with homogeneity, repeated labels across human responses are retained, but repeated labels within the reference set are collapsed.
Because \noai participants viewed no images, their drawings provide a baseline for matching an \ai  idea by chance.
Our preregistration used all eight common \ai ideas for calculating baselines. This overestimated chance overlap for  \aisimple and \antiai, who saw four, and underestimated it for \aimany, who saw many more.
We instead matched each \noai baseline to the images that \ai participants actually saw in Week~1. Within each week, shape, and annotator, we score each \noai participant's drawings against every distinct reference set seen by participants in the corresponding \ai condition.
Since \aisimple and \antiai both showed each participant four ideas randomly selected from the same eight common ideas, we pool their reference sets to construct a shared \noai baseline; \aimany has its own.
We compare \aisimple and \antiai with their baseline using a beta-binomial likelihood:
\[
\begin{aligned}
  &\mathit{n\_matched} \mid \texttt{trials(n\_responses)} \sim \mathit{condition} * \mathit{week} * \mathit{shape} \\
  &\qquad\quad {}+ (1 \mid \mathit{pid}) + (1 \mid \mathit{record\_id}) + (1 \mid \mathit{reference\_id})
\end{aligned}
\]
Here, $\texttt{trials(n\_responses)}$ specifies the number of valid responses in the record, and under the logit link the right-hand side models the log-odds of the mean probability that a human response matches a label in its \ai reference set; $\mathit{reference\_id}$ accounts for repeated comparisons using the same reference set.
For \aimany and its \noai baseline, we added a random intercept for $\mathit{ai\_variant\_id}$  that accounts for differences among variants and connects all records compared with the same variant.
We report sensitivity analyses of reference-set size and weighting in Appx.~F.3.

\myparagraph{Secondary Measures.}
We consider three secondary measures.
\measure{Flexibility} counts the higher-level conceptual categories represented across a participant's ideas; for example, \textit{door} and \textit{chimney} both fall under \textit{building parts}.
Because the \ttct scoring guide provides limited information on how these categories were constructed, we use its existing categories (see Tab.~G.1); the measure resembles the notion of p-creativity (individual-level creativity)~\cite{Kumar2025Human}.
We treat flexibility as a secondary measure because category counts can miss changes in the ideas people produce.
\measure{Elaboration} is scored in the \ttct by counting the number of details added to each drawing.
Added detail does not necessarily change the idea represented.
The two annotators rated overall elaboration on a five-point ordinal scale as a secondary measure (see Fig. D.5).
The \ttct scoring guide also awards a \measure{creative bonus} when a drawing combines multiple shapes into a single drawing (\eg combining 2~shapes: +2), also rated by the two author annotators.
We report these measures descriptively in Appx.~F.2.

\begin{figure}[t]
\centering
\includegraphics[width=\columnwidth]{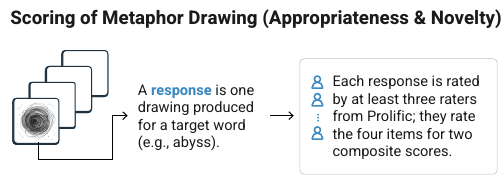}
\vspace*{-20pt}
\caption{\textbf{Illustration of the rating procedure for metaphor-drawing responses.}}
\Description[How metaphor drawings were rated]{A stack of drawings represents responses to different target words. The example for “abyss” shows a dark spiral. Each drawing for one word is one response. At least three raters recruited through Prolific score it on four items from 1 to 10. Two items assess how well the idea represents the word and form the perceived appropriateness score. The other two assess how unusual the idea is and form the perceived novelty score.}
\label{fig:response_metaphor}
\end{figure}

\subsection{Analysis for  Metaphor Drawing}
\label{sec:analysis-metaphor}

In the metaphor-drawing task, a \textit{response} refers to a single drawing produced for one target word (see \cref{fig:response_metaphor}).
Because no established scoring protocol exists for visual metaphor generation, we derive our evaluation criteria from general definitions of creativity~\cite{Runco2012Definition,Dorado2020Novel,Walia2019Dynamic,Amabile1983Social,Diedrich2015Novel} and related work evaluating creative visual outputs~\cite{Fu2026Decoupling}.

\myparagraph{Appropriateness \& Novelty.}
We recruited separate raters via Prolific to evaluate four items, each rated from 1 (\textit{strongly disagree}) to 10 (\textit{strongly agree}): (1) ``\textit{This drawing captures all meanings of the word}'', (2) ``\textit{This drawing represents the target word more than any related concept}'', (3) ``\textit{This is an uncommon idea for representing the word}'', and (4) ``\textit{I would not have thought of this idea for representing the word}''.
The first two items measure \measure{perceived appropriateness} and the latter two \measure{perceived novelty}.
Each rater assessed 36 drawings, typically two per target word, except near the end of data collection when fewer unrated drawings remained for some words.
We also explicitly instructed raters to ``\textit{focus on the idea behind the drawing, not how polished the drawing is}.''

We preregistered three raters per response.
Because rater assignments were not fully balanced, we recruited additional raters to ensure that every drawing received at least three ratings.
In total, 151 raters from Prolific assessed the human drawings. We used the same recruitment criteria as in the main study: an approval rate of at least 80\%, self-reported English fluency, and sex-balanced sampling. We did not require raters to have experience in drawing or evaluating creativity, and we did not ask about either. Raters judged the idea each drawing conveyed rather than its artistic quality, and the rating items specified our expectation for each judgment.
As a result, we obtained a mean of 4.07 raters per drawing ($\sigma = 1.25$) in Week~1 and 3.45 ($\sigma = 0.95$) in Week~2, and a further 69 raters assessed the \ai-generated images, with a mean of 3.60 raters per image ($\sigma = 0.63$).
Each rater was paid \$3.00, and the mean completion time was 14 minutes ($\sigma = 8.8$).
The two-item scales showed high reliability for both \textit{perceived appropriateness} (Spearman--Brown $r_{\mathrm{sb}} = .94$) and \textit{perceived novelty} ($r_{\mathrm{sb}} = .90$), supporting the aggregation of each pair into a composite measure.\footnote{Model-based consistency ICCs for appropriateness and novelty were .45/.31 for single ratings and averaged .75/.62 for drawing means.}

Our primary analyses retain all collected ratings.
We model perceived appropriateness and novelty separately using Student-$t$ likelihoods with identical model formulas.
\[
\begin{aligned}
  \mathit{averaged\_rating}
    &\sim \mathit{condition} * \mathit{week} + (1 \mid \mathit{word}) + (1 \mid \mathit{pid}) \\
    &\quad {}+ (1 \mid \mathit{response\_id}) + (1 \mid \mathit{rid})
\end{aligned}
\]
The right-hand side models the expected composite rating.
The random intercept for  $\mathit{word}$ accounts for overall differences among target words, $\mathit{pid}$ accounts for multiple drawings produced by the same participant, $\mathit{response\_id}$ connects all ratings of the same drawing response, and $\mathit{rid}$ accounts for repeated ratings and systematic differences among raters.\looseness=-5

We also model ratings of the \ai-generated images using a similar formula. Because this model was not preregistered and not central to our study, we provide the details in Appx.~F.6.

\myparagraph{Homogeneity.}
We quantify homogeneity using human--human (\hh) similarity based on the semantic content of drawings to reduce the influence of drawing style and visual polish, following Zhou \etal~\cite{Zhou2024Generative}.
We first use \texttt{gpt-5.4-mini-2026-03-17} to generate a one-sentence description of every human drawing and \ai-generated image; the prompt instructs the model to describe recognizable objects, people, and actions, without evaluating drawing quality or mentioning the target word (complete prompt in Appx.~E.1, example descriptions in Appx.~E.2).
If a generated description contained the target word, we regenerated it without that word to avoid inflating similarity. We inspected a small set of sampled drawings and iterated on the prompt until the descriptions were satisfactory.
We then encode these descriptions with \texttt{text-embedding-3-large} and compute cosine similarity between the resulting embeddings~\cite{Zhou2024Generative}.
Homogeneity is computed as the cosine similarity between every pair of drawings produced for the same word in the same condition and week.
We use a beta likelihood with a logit link:
\[
\begin{aligned}
  \mathit{cosine}
    &\sim \mathit{condition} * \mathit{week} + (1 \mid \mathit{word}) \\
    &\quad {}+ (1 \mid \mathit{mm}(\mathit{pid}_1,\mathit{pid}_2)) + (1 \mid \mathit{pid\_pair})
\end{aligned}
\]
The right-hand side models the logit of the expected cosine similarity.
The random intercept for $\mathit{word}$ accounts for word-specific baseline similarity, the multi-membership term $\mathit{mm}(\mathit{pid}_1,\mathit{pid}_2)$ weights both participants equally and accounts for dependence among pairs that share a participant, and $\mathit{pid\_pair}$ captures additional similarity specific to each participant pair.
After preregistration, however, we found a few cosine similarities that were exactly 1, outside the $(0,1)$ range required by the beta likelihood.
We therefore applied the Smithson--Verkuilen transformation~\cite{Smithson2006Better}, $\widetilde{y}=\bigl(y(N-1)+0.5\bigr)/N$, where $N$ is the number of observations, fit the preregistered model to the transformed values, and inverted the transformation when presenting and interpreting results.\looseness=-5

\myparagraph{Conformity.}
We operationalize conformity to \ai using human--\ai (\hai) similarity.
Using the same descriptions and embeddings as for homogeneity, we compare each human drawing with the \ai-generated images in the participant's reference set and retain the maximum cosine similarity, representing the similarity between the human drawing and its closest \ai-generated image.
For conditions in which participants viewed \ai-generated images, the reference set consists of the images  \textbf{actually seen}  by that participant for the corresponding word.
As in shape completion, \noai provides a baseline for chance similarity.
Our preregistration compares each \noai drawing with the four images in \aisimple and \antiai for a target word, which could underestimate baseline similarity for \aimany.
For \aimany, we switched to same-image matching as in shape completion, comparing each \noai drawing with each Week~1 image set observed for the same word.
These two baselines and the conditions compared are modeled separately, both using a beta likelihood with a logit link:
\[
\mathit{max\_cosine} \sim \mathit{condition} * \mathit{week} + (1 \mid \mathit{word}) + (1 \mid \mathit{pid})
\]
\begingroup
\setlength{\emergencystretch}{1.5em}
The random intercept for $\mathit{word}$ accounts for differences among target words.
For \aimany and its \noai baseline, we add \mbox{$(1 \mid \mathit{record\_id})$} to account for comparisons using the same drawing and \mbox{$(1 \mid \mathit{reference\_id})$} to account for comparisons using the same reference set.
We report sensitivity analyses of reference-set size and weighting  in Appx.~F.3.
\par\endgroup

\myparagraph{Secondary Measures.}
We also directly encode each drawing using the pretrained DINOv2 ViT-S/14 model~\cite{Oquab2024DINOv2}, and compute cosine similarity using the same human--human and human--\ai comparisons.
Because these embeddings may reflect both drawing content and lower-level visual properties, we treat \measure{visual similarity} as a secondary measure and report the results in Appx.~F.7.

\section{Results}
\label{sec:results}
We report posterior distributions of the expected outcome under each condition, with all group-level effects set to zero.
We summarize each distribution using its posterior median and central 50\% and 95\% quantile credible intervals (\textsc{ci}s; Bayesian analogy to confidence intervals)~\cite{Kay2016Researcher}.
Their location and width convey the effect sizes and uncertainty.
To compare conditions or weeks, we subtract the corresponding posterior draws and interpret the resulting contrast distributions; as a reference point, when a central 95\% \ci excludes zero, at least 95\% of the posterior probability supports an effect in the same direction, and we report this in the format of \texttt{median [95\% \textsc{CI}]}. We use ``clear'' or ``clearly'' to describe the direction of a difference when its 95\% \textsc{ci} does not include zero; this is a reporting convention rather than a cutoff. For brevity, most posterior contrasts are reported in \sm.
As discussed in \cref{sec:analysis}, we matched the conformity reference sets for three \noai baselines after preregistration; these are marked with an asterisk (\noaiph).

\subsection{Results of Shape Completion}
\label{sec:results-shape}

\Cref{fig:shape_completion_main} shows the results.
Following our preregistration, we report the two shape types separately for each week.

\begin{figure*}[thp!]
\begin{center}
\includegraphics[width=\textwidth]{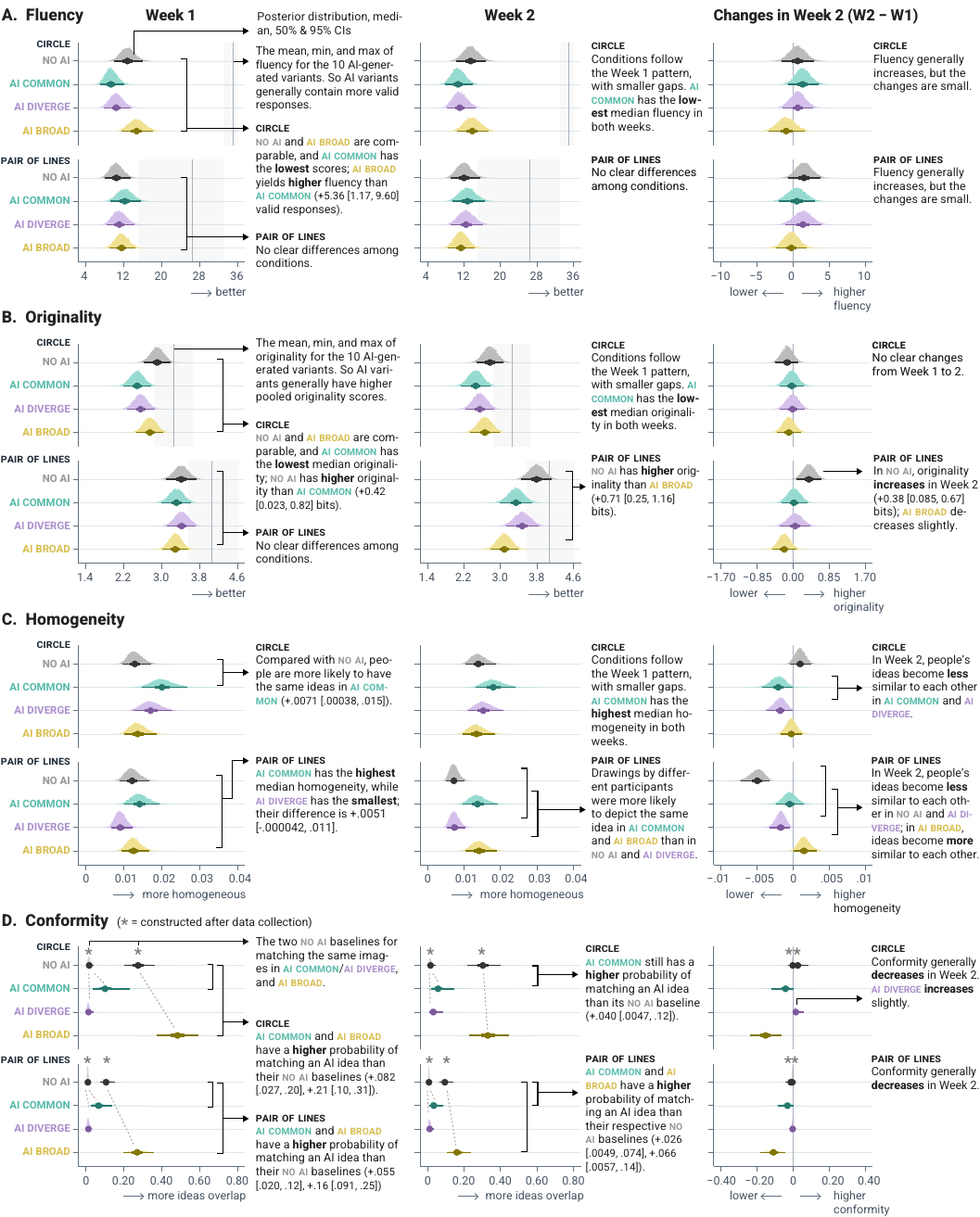}
\vspace*{-20pt}
\caption{\textbf{Results of the shape-completion task in Weeks 1 and 2.} Histograms show posterior distributions; points and thick and thin intervals indicate posterior medians and 50\% and 95\% credible intervals, respectively.}
\vspace*{-10pt}
\Description[Shape-completion results]{Four rows show fluency, originality, homogeneity, and conformity. Each row compares the four conditions separately for circles and pairs of lines. Columns show Week 1, Week 2, and the change from Week 1 to Week 2. Histograms show posterior distributions, dots mark medians, and thick and thin lines span the 50\% and 95\% credible intervals. Gray bands in the first two rows show the range of scores for ten AI-generated grids, with a line at the mean. In Week 1, AI Broad participants produced about five more valid circle drawings than AI Common participants. No AI participants’ circle ideas scored higher on originality than those in AI Common. Participants in AI Common were also slightly more likely than those in No AI to draw the same circle idea as one another. The conformity row scores No AI drawings against each AI reference set. AI Broad showed the largest gap above its matched baseline in Week 1, at 21 percentage points for circles and 16 for pairs of lines. Both gaps narrowed in Week 2.}
\label{fig:shape_completion_main}
\end{center}
\end{figure*}

\myparagraph{Fluency \& Originality \textnormal{(\cref{fig:shape_completion_main}{A--B}).}}
Fluency is generally similar for circles and pairs of lines in both weeks, suggesting comparable task difficulty, whereas pairs of lines generally yield higher originality.
In Week~1, neither fluency nor originality differs clearly across conditions for pairs of lines.
For circles, \noai and \aimany show comparable fluency and originality, but \aimany shows clearly higher fluency than \aisimple (+5.36 [1.17, 9.60] valid responses) and \noai shows clearly higher originality than \aisimple (+0.42 [0.023, 0.82] bits).\footnote{This difference is not clear under a \noai-only norm. See Appx.~F.5.}

{\leftskip=2em\relax
\myparagraph{Comparison with \ai-generated images.}
For comparison purposes, we also plot the minimum, maximum, and mean scores of the 10 \ai-generated grid variants  (the gray rectangles \ideaaiarea).
The \ai-generated images generally receive higher fluency and originality scores than human responses.
\par}

{\leftskip=2em\relax
\myparagraph{Changes in Week 2.}
Fluency generally increases slightly in Week~2, except in \aimany, where it decreases slightly; all changes are small, and differences among conditions are less clear for circles. Also for circles, originality has no clear change and differences among conditions are less clear.
For pairs of lines, originality increases in \noai (+0.38 [0.085, 0.67] bits), and is higher than in \aimany (+0.71 [0.25, 1.16] bits),\footnote{This difference is not clear under a \noai-only norm. See Appx.~F.5.} where originality decreases slightly from Week 1 (-0.20 [-0.49, 0.078] bits).\looseness=-5
\par}

\myparagraph{Homogeneity \& Conformity \textnormal{(\cref{fig:shape_completion_main}{C--D}).}}
Recall that homogeneity is the probability that two responses, one randomly selected from each of two participants in the same condition, week, and shape group, share an idea.
Conformity is the probability that a human response matches any \ai idea they actually saw; we interpret it relative to the  corresponding \noaiph baseline based on the same sets of images participants saw.
In Week 1, compared with \noai (.013 [.0097, .017]), \aisimple leads to higher homogeneity for circles (+.0071 [.00038, .015]), although this difference is not clear for pairs of lines.
\antiai and \aimany tend to have lower homogeneity than \aisimple; for pairs of lines, \antiai has the lowest median homogeneity.
For conformity, \aimany shows a much higher probability of matching an \ai idea than its \noaiph baseline (circle: +.21 [.10, .31], pair of lines: +.16 [.091, .25]); \aisimple also has a higher conformity than \noaiph (circle: +.082 [.027, .20], pair of lines: +.055 [.020, .12]); \antiai does not differ clearly from \noaiph for either shape.\looseness=-5

{\leftskip=2em\relax
\myparagraph{Changes in Week 2.}
In Week~2, the homogeneity gap between \aisimple and \noai narrows for circles and is no longer clear. For pairs of lines, the gap widens, and both \aisimple (+.0064 [.0016, .012]) and \aimany (+.0069 [.0023, .012]) have  clearly higher  homogeneity than \noai, mainly because homogeneity in \noai decreases from Week~1.
Conformity generally decays in~Week 2; \aisimple has a higher conformity than its \noaiph baseline for both shapes (circle: +.040 [.0047, .12], pair of lines: +.026 [.0049, .074]), and \aimany has a higher conformity than its \noaiph baseline for pair of lines (+.066 [.0057, .14]).%
\footnote{These differences may not be clear under other \noai baselines in Week 2. See Appx.~F.3.}
\par}

\subsection{Results of Metaphor Drawing}
\label{sec:results-metaphor}

\Cref{fig:metaphor_results_main} shows the results of the metaphor-drawing task.

\myparagraph{Appropriateness \& Novelty \textnormal{(\cref{fig:metaphor_results_main}{A--B}).}}
For either measure, expected ratings of human drawings do not differ clearly across the four conditions.

{\leftskip=2em\relax
\myparagraph{Comparison with \ai-generated images.}
For comparison, we plot the posterior mean and 95\% \cis of fitted ratings for \ai-generated images (the gray rectangles \ideaaiarea).
On average, the \ai-generated images for \aisimple and \antiai are perceived as \textit{much more appropriate} than either human drawings or the \ai-generated images for \aimany.
The \ai-generated images also tend to have higher median novelty  scores than human drawings, although this difference is uncertain in Week~1.%
\par}

{\leftskip=2em\relax
\myparagraph{Changes in Week 2.}
Expected ratings again do not differ clearly across conditions in Week~2.
Across conditions, drawings produced in Week~2 tend to be rated as \textit{more} appropriate but \textit{less} novel than those in Week~1; for \aimany, perceived novelty decreases clearly (-0.52 [-0.99, -0.040]).
\par}

\begin{figure*}[tb!]
\begin{center}
\includegraphics[width=\textwidth]{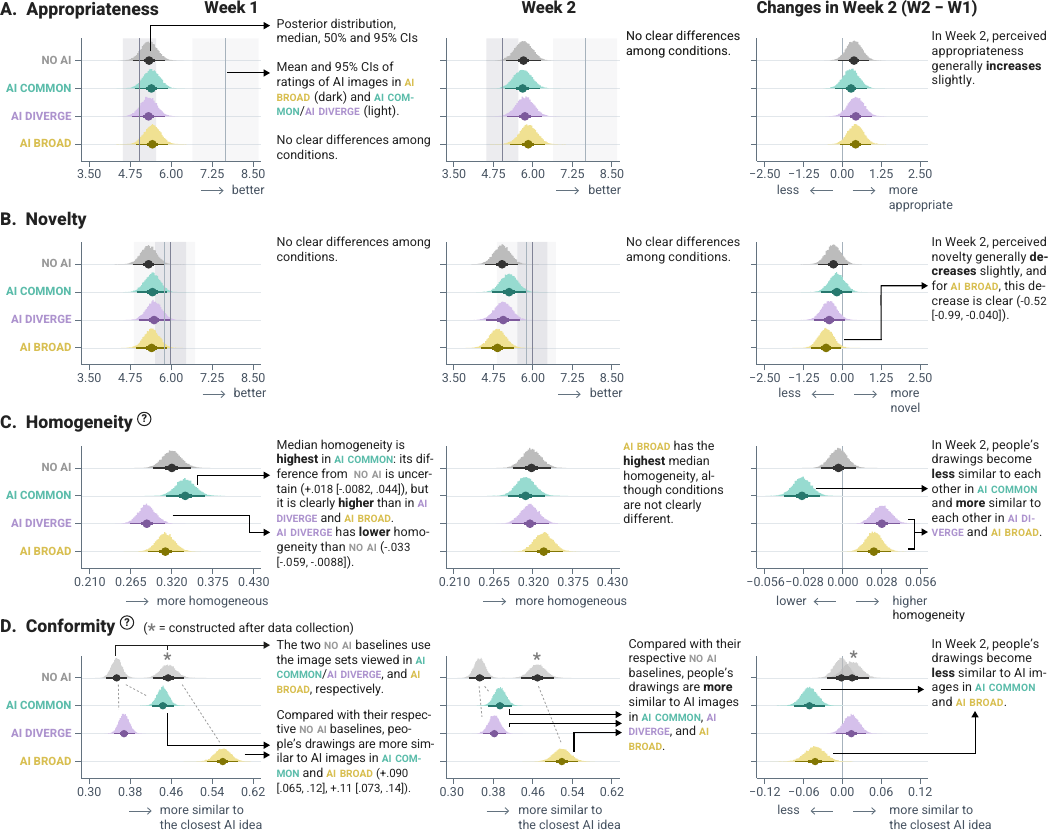}
\vspace*{-13pt}
\caption{\textbf{Results of the metaphor-drawing task in Weeks 1 and 2}. We show the posterior distributions of the expected outcome, their medians and 50\% and 95\% \cis. \iconquestion The homogeneity and conformity measures have not been validated against human judgment (see \cref{sec:method-reflection}); we interpret these results as preliminary.}
\vspace*{-5pt}
\Description[Metaphor-drawing results]{Four rows show appropriateness, novelty, similarity between participants’ ideas (homogeneity), and similarity to the closest AI idea (conformity). The three columns show Week 1, Week 2, and the change between weeks for each condition. Dots mark the medians of the posterior distributions, and thick and thin lines show 50\% and 95\% credible intervals. Gray bands in the first two rows show 95\% credible intervals around the mean ratings of the AI images. Participants’ appropriateness and novelty ratings were similar across conditions in both weeks. In Week 1, participants’ ideas were most similar to one another in AI Common and least similar in AI Diverge. AI Common and AI Broad drawings were closer to an AI idea than their matched No AI baselines in both weeks, with smaller gaps in Week 2. Question marks flag the two similarity measures as preliminary because they were calculated from model-generated descriptions and have yet to be validated against human judgments.}
\label{fig:metaphor_results_main}
 \end{center}
\end{figure*}

\myparagraph{Homogeneity \& Conformity \textnormal{(Preliminary; \cref{fig:metaphor_results_main}{C--D}).}}
Recall that homogeneity is the cosine similarity between the semantic descriptions of two drawings for the same word, and conformity is the similarity between a drawing and its closest \ai image in the reference set.
These measures are computed from model-generated descriptions (see \cref{sec:analysis-metaphor}), and their alignment with human perception of similarity has not been fully validated. We therefore interpret the findings below as preliminary.
In Week~1,  \aisimple has the highest median homogeneity. Its difference from \noai is small and uncertain (+.018 [-.0082, .044]), but \aisimple has clearly higher homogeneity than both \aimany (+.027 [.0015, .052]) and \antiai (+.052 [.027, .076]). \antiai has lower homogeneity than \noai (-.033 [-.059, -.0088]).
Relative to their respective \noai and \noaiph baselines, drawings from \aisimple (+.090 [.065, .12]) and \aimany (+.11 [.073, .14]) have higher conformity;  \antiai does not clearly increase conformity (+.014 [-.011, .040]).\looseness=-10

{\leftskip=2em\relax
\myparagraph{Changes in Week 2.}
From Week 1 to 2, homogeneity decreases in \aisimple  (-.029 [-.042, -.016]) and increases in \antiai (+.028 [.016, .041]) and \aimany (+.023 [.011, .035]); none of the three AI conditions differs clearly from \noai.
Conformity decreases from Week 1 to 2 in \aisimple (-.051 [-.075, -.026]) and \aimany (-.042 [-.072, -.012]). In Week 2, drawing ideas in \aisimple, \antiai, and \aimany all are more similar to at least one of the \ai images seen in the previous week than their respective \noai and \noaiph baselines (+.041 [.012, .070], +.030 [.0008, .058], and +.050 [.012, .088], respectively).\footnote{The difference for \aimany is not clear under other \noai baselines in Week 2. See Appx.~F.3.}
\par}

\subsection{Summary of Quantitative Results}
\label{sec:summary}
\begingroup
\setlist[enumerate,1]{label=(\arabic*), ref=(\arabic*), font=\normalfont,
    align=left, labelindent=0pt, widest=9, labelsep=.6em, leftmargin=*,
    topsep=1pt, partopsep=0pt, itemsep=2pt, parsep=0pt, beginpenalty=10000}
\noindent\measure{Creative Performance}\par\nopagebreak[4]
\begin{enumerate}[series=summaryfindings]
    \item \textit{Shape Completion}. Fluency in \aimany is generally comparable to that in \noai.
    For circles in Week~1, fluency is clearly higher in \aimany than in \aisimple. For pairs of lines, fluency does not differ clearly across conditions.
Pooled originality in \aimany is generally comparable to that in \noai, except for pairs of lines in Week~2, when it is higher in \noai. For circles in Week~1, pooled originality is clearly higher in \noai than in \aisimple. Neither of these two differences is clear under a \noai-only norm (Appx.~F.5).
    \item \textit{Metaphor Drawing}. Neither appropriateness nor novelty differs clearly across conditions in either week.
\end{enumerate}

\vspace{1pt}
\noindent\measure{Homogeneity}\par\nopagebreak[4]
\begin{enumerate}[resume=summaryfindings]
\item \textit{Shape Completion}. \aisimple has clearly higher homogeneity than \noai for circles in Week~1 and for pairs of lines in Week~2.  \aimany also shows higher homogeneity than \noai for pairs of lines in Week~2. From Week~1 to~2, the homogeneity gap relative to \noai narrows for circles in \aisimple and widens for pairs of lines in both \aisimple and \aimany.
    \item \textit{Metaphor Drawing \textnormal{(\textit{Preliminary})}}.  In Week~1, \aisimple has the highest median homogeneity; \aisimple has  clearly higher homogeneity  than \aimany and \antiai, but its difference from \noai is small and uncertain. From Week~1 to 2, homogeneity decreases in \aisimple and increases in \antiai and \aimany.
\end{enumerate}

\vspace{1pt}
\noindent\measure{Conformity}\par\nopagebreak[4]
\begin{enumerate}[resume=summaryfindings]
   \item \textit{Shape Completion}. In Week~1, \aisimple and \aimany have clearly higher conformity than their respective \noaiph baselines; \antiai does not differ clearly from its \noaiph baseline. Notably, \aimany shows the largest estimated difference from its \noaiph baseline, without a clear increase in homogeneity relative to \noai. From Week~1 to~2, conformity in \aisimple and \aimany generally decreases.  In Week~2, \aisimple still has clearly higher conformity than its \noaiph baseline for both shapes, as does \aimany for pairs of lines. For \aimany, this difference is not always clear in our sensitivity check (see Appx.~F.3).
          \item \textit{Metaphor Drawing  \textnormal{(\textit{Preliminary})}}. In both weeks, \aisimple and \aimany have higher conformity than their respective \noai and \noaiph baselines.  From Week~1 to~2, their conformity decreases. In Week~2, \antiai also shows higher conformity than its \noai baseline. For \aimany in Week~2, the difference is not always clear in our sensitivity check (see Appx.~F.3). 
\end{enumerate}

\vspace{1pt}
\noindent\measure{AI-generated Images}\par\nopagebreak[4]
\begin{enumerate}[resume=summaryfindings]
    \item The \ai-generated images generally receive higher scores than human drawings on our creative performance measures, except for appropriateness in \aimany. Higher pooled originality indicates only that some \ai ideas are uncommon or absent among all participants' responses. These comparisons are specific to our generation prompts and should not be generalized to all \ai-generated images.
\end{enumerate}
\endgroup

\vspace{-5pt}

\begin{table*}[bt!]
\centering
\caption{\textbf{Participants' self-reported creative strategies.}
Counts are based on 102 and 153 non-empty responses from Weeks~1 and 2, respectively.
We omit responses that merely restated the task instructions or reported no strategy, and very few responses described engagement with the \ai images.}
\vspace{-7pt}
\Description[Participants’ self-reported creative strategies]{The table groups 14 strategies by stage and mechanism. Eleven describe how participants generated ideas, and three describe how they selected ideas for ease of drawing, ease of interpretation, or originality. Each row gives the number of responses mentioning the strategy in Week 1 and Week 2 and a representative quotation. There were 102 non-empty responses in Week 1 and 153 in Week 2. Thinking of objects that fit the given shape was the most frequently reported strategy in both weeks, with 20 and 33 mentions, respectively. Looking around for ideas had 10 and 25 mentions. Recalling ideas from the earlier task had 0 and 20.}
\label{tab:qualitative-strategies}
\fontsize{7pt}{7pt}\selectfont
\setlength{\tabcolsep}{5pt}
\renewcommand{\arraystretch}{1.2}
\begin{tabular}{
@{}
>{\raggedright\arraybackslash}m{0.08\textwidth}
>{\raggedright\arraybackslash}m{0.12\textwidth}
!{\color{black!40}\vrule}
>{\raggedright\arraybackslash}p{0.19\textwidth}
@{\hskip 7.5pt}c@{\hskip 5pt}c@{\hskip 7.5pt}
>{\raggedright\arraybackslash}p{0.4864\textwidth}
@{}
}
\toprule
\textsf{\textbf{Stage}} &
\multicolumn{1}{l}{\textsf{\textbf{Mechanism}}} &
\textsf{\textbf{Strategy}} &
\textsf{\textbf{W1}} &
\textsf{\textbf{W2}} &
\textsf{\textbf{Representative quote}} \\
\midrule

\multirow{11}{0.08\textwidth}[-4.5em]{\textsc{Idea generation}}
& \multirow{2}{0.12\textwidth}{Task-based association}
& Shape-based association
& 20
& 33
& \textit{``I tried to think of everyday items and things that are square.''} \\[2.7pt]

& & Concept-to-image association
& 17
& 20
& \textit{``I tried to think about the meaning of each word and connect it with a simple visual idea.''} \\
\addlinespace[5.4pt]
& \multirow{3}{0.12\textwidth}[-0.9em]{Associative search}
& Spontaneous retrieval
& 18
& 24
& \textit{``I drew the first thing that came to mind.''} \\[2.7pt]

& & Deliberate search
& 5
& 8
& \textit{``I came up with several possibilities and chose the ideas that were easiest and most creative to draw.''} \\[2.7pt]

& & Structured semantic search
& 3
& 3
& \textit{``Thought about things in categories (fruit animals food etc).''} \\
\addlinespace[5.4pt]
& \multirow{2}{0.12\textwidth}[-0.45em]{Imagery \& externalization}
& Internal visual imagery
& 14
& 27
& \textit{``I imagined things that can come up and fit together with the instruction...''} \\[2.7pt]

& & Emergent ideation
& 4
& 4
& \textit{``Sometimes I was first drawing a line~\ldots{} and after I could visualize something more specific.''} \\
\addlinespace[5.4pt]
& \multirow{4}{0.12\textwidth}[-1.8em]{Memory \& cue retrieval}
& Familiar knowledge retrieval
& 17
& 25
& \textit{``I thought about everyday use like in a household what would I often see.''} \\[2.7pt]

& & External cue seeking
& 10
& 25
& \textit{``I just looked around the house and got ideas.''} \\[2.7pt]

& & Episodic memory retrieval
& 12
& 12
& \textit{``I used my past experiences as inspiration~\ldots{} events that happened to me, dreams and memories.''} \\[2.7pt]

& & Previous-task retrieval
& 0
& 20
& \textit{``I tried to remember some ideas of the first part of the study.''} \\

\midrule

\multirow{3}{0.08\textwidth}[-0.9em]{\textsc{Idea evaluation \& selection}}
& \multirow{2}{0.12\textwidth}[-0.45em]{Feasibility}
& Ease of execution
& 13
& 21
& \textit{``I tried to think of simple object that I will know how to draw.''} \\[2.7pt]

& & Ease of interpretation
& 2
& 8
& \textit{``For the words, I drew classic visual clich\'es so it would be easy to guess.''} \\
\addlinespace[5.4pt]
& Originality
& Pursuit of originality
& 11
& 17
& \textit{``I tried to avoid the obvious objects and think of weird combinations.''} \\

\bottomrule
\end{tabular}
\vspace{-3pt}
\end{table*}

\subsection{Qualitative Results}

To better understand participants' creative processes, we conducted a qualitative analysis of their answers to two open-ended questions: how they used the pre-generated \ai ideas  (\aisimple and \aimany) and how they came up with ideas (\noai, \antiai, and Week~2).
One author developed the initial codebook and applied it to all 102 and 153 non-empty responses from Weeks~1 and 2, respectively.
Each response could receive multiple codes.
The author discussed the codebook and code assignments with a second author and then revisited and revised the assignments.
This qualitative analysis was also preregistered, and the complete codebook is in \sm.\looseness=-5

\Cref{tab:qualitative-strategies} summarizes the resulting codes and their counts, organized by broad creative-process stage, underlying cognitive mechanism, and specific strategy.
At the creative-process level, most coded responses concerned \textsc{idea generation}, and many also concerned \textsc{idea evaluation \& selection}.
Within \textsc{idea generation}, the mentioned cognitive mechanisms included memory and cue retrieval, task-based association, associative search, and imagery and externalization.
Common strategies included associating the stimulus with familiar shapes or concepts, reporting the first idea that came to mind, retrieving familiar objects or personal memories, seeking cues from the surrounding environment, and mentally visualizing an idea before drawing.
Participants evaluated and selected ideas primarily based on ease of execution, originality, and ease of interpretation.
In Week~2, they also referred to previous-task retrieval. \looseness=-5

Explicit mention of the \ai images was uncommon: one Week~1 response described drawing inspiration from them, whereas seven described avoiding their influence or deliberately diverging from them.
This rarity should not be read as evidence that the images had little influence; participants may simply not have reported it, or may not have been aware of it.
Overall, participants' idea generation did not primarily take the form of systematic search. These visually grounded processes suggest that creativity likely  unfolds differently in visual and text-based tasks.

\section{Discussion, Limitations, and Future Work}
\label{sec:discussion}

\subsection{Pre-generated AI Images and Human Usage}\label{sec:disc-example-use}

Our findings suggest that participants may follow, adapt, and transform \ai-generated images.
Although fewer \ai-generated images were usable for pairs of lines than for circles, they generally received higher scores than human drawings.
Yet access to these images did not consistently improve human creative performance.
In metaphor drawing, for example, the \ai images in \aisimple received higher appropriateness ratings than human drawings, but participants who were shown them did not produce drawings with clearly higher appropriateness or novelty.
One possible explanation is that people must still decide what they can draw.

\begin{figure}[tbp]
\centering
\includegraphics[width=\columnwidth]{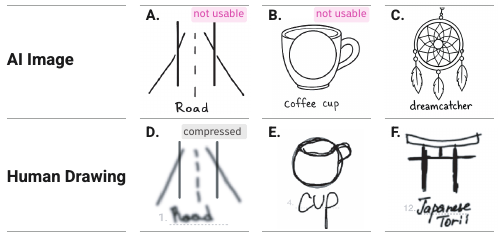}
\vspace{-15pt}
\caption{\textbf{AI images and participant drawings from the shape-completion task.}}
\Description[AI images and participant drawings of roads, cups, a dreamcatcher, and a torii gate]{The top row shows AI images (A–C), and the bottom row shows participant drawings (D–F). In A and D, both roads have sloping edges and a dashed centerline. The two original vertical lines run through each road without forming part of it, making both drawings invalid. D is marked as compressed. In B, the original circle sits on the front of an AI-drawn coffee cup, and the image is marked unusable. In E, a participant who saw that image used the circle as the outline of the cup itself. C shows an AI dreamcatcher with a circular web and three hanging feathers, an idea no participant drew. F shows a participant’s Japanese torii gate, which uses the two vertical lines as posts. This idea did not appear in the AI set.}
\label{fig:interesting_examples}
\end{figure}
People may also adopt flawed ideas without correcting them.
In shape completion, one participant drew a road replicating an \ai \idealabel{road} drawing, including its failure to incorporate the original lines (see \cref{fig:interesting_examples}A and~D).
The response was therefore invalid and did not count toward fluency. Another participant drew a valid \idealabel{cup} while seeing an \ai image that failed to incorporate the circle (\cref{fig:interesting_examples}B and~E).
In contrast, the \idealabel{dreamcatcher} (\cref{fig:interesting_examples}C) was a valid example that no participant used, possibly because of its visual complexity. Participants also drew ideas that appeared in none of the \ai variants (\cref{fig:interesting_examples}F).
Additionally, although \antiai shows small effects, it hints that the productive friction ~\cite{Ward2011Productive,Hagel2005Productive} has the potential to support creativity without causing too much homogeneity or conformity. \looseness=-5

\subsection{Studying and Measuring Human--AI Visual Creativity}
\label{sec:method-reflection}
\myparagraph{Reflection on Study Design.}
Generating valid \ai images was much harder than generating valid textual ideas.
Even with the best-performing image-generation model at the time, preserving the reference shape at the desired level of quality required extensive prompt iteration, and some \ai images still did not fully preserve the shape, whereas participants always drew on intact shapes (see \cref{fig:interesting_examples}). Seeing those images may change the participants' expectations for what is considered acceptable.
Our use of pre-generated images removes the need for prompting skill, but the effects we observe may also reflect generic exemplar exposure rather than interactions with \ai.
Because \aimany offered more images and a wider range of ideas than \aisimple, and differed in average idea quality, we cannot separate these effects; the difference between circles and pairs of lines may partly reflect them.
\antiai combines seeing \ai ideas with an instruction to diverge from them, so its difference from \noai reflects the two together. 
The instruction also reflects how we measure homogeneity and conformity as overlap.
Time limits were the same across conditions. In the three \ai conditions, the images remained visible throughout the task, and time spent viewing them may have affected the time left for drawing~\cite{Paek2021time}.
These design choices reflect a trade-off between tighter experimental control and a more natural drawing process in which participants can consult examples while drawing.%
\footnote{%
We did not record scrolling time or track participants’ gaze on the thumbnails. We logged how long images were enlarged across two tasks: 128 of 159 participants (80.5\%) spent 0 seconds; for the remaining participants, medians of accumulated enlargement times were 1.5s in \aisimple (range 1--6s), 3s in \antiai (2--32s), and 2s in \aimany (1--15s). Figure~F.11 shows total enlargement time for each task. Figure~F.12 shows time on tasks.}
Recruiting a sizable Prolific sample with stylus-enabled devices proved easier than we expected.
However, our browser-based detection could not reliably verify how each participant drew, and some may have used a mouse.
Some issues may lessen with better \ai models; for the others, we document our lessons for future studies.\looseness=-5

\myparagraph{Reflection on Shape-Completion Measures.}  Our scoring procedure provides a way to quantitatively assess the ideas depicted in drawings. In hindsight, we believe this approach can be improved in  several ways.
First, our scoring relied on manual labeling. Text-based divergent-thinking research has established tools, including semantic-distance methods and language models trained on human judgments~\cite{Beaty2021SemDis,Organisciak2023Beyond}; automated scoring of drawings is only beginning to emerge and remains tied to particular tasks and formats~\cite{Patterson2024AuDrA,Orwig2026How}. Automated labeling of images could help scale this work but should be validated across tasks, drawing styles, and input devices.
Second, we measured \measure{originality} using idea prevalence pooled across conditions, so the \ai conditions partly determine the norm.
With only 27 (circles) and 22 (lines) participants in \noai, their responses cover only part of the ideas people produce, so the pooled norm was the more stable choice.
The \ttct scoring standard was constructed from about 500 participants~\cite{TorranceTTCT}; future work could first construct a norming pool of comparable size.
Third, we measured ``\measure{conformity}'' only as overlap with a shown set of \ai ideas; conformity may take other forms that this measure does not capture, such as adopting an \ai image's visual style or composition.
Last, we focused on dimensions central to ``ideas'' and common in prior work, but the full figural \ttct also assesses abstractness of titles and 13 creative strengths, such as storytelling articulateness, movement, and humor, which our scoring did not directly capture.
For example, one participant used several circles to tell a story: two people rode a tandem bicycle into a roundabout, were spotted and chased by the police, and were eventually arrested.
We considered this record highly creative, yet our protocol scored the drawings as separate ideas and did not reward the narrative relations among them.

\myparagraph{Reflection on Metaphor-Drawing Measures.}
Our ratings of perceived \measure{appropriateness} and \measure{novelty} revealed no clear differences among conditions, which may reflect either a genuine absence of effects or differences our measures missed.
Other approaches may produce more distinct signals; for example, asking raters to identify the intended word among semantically related alternatives would measure communicative success and complement subjective ratings.
Our \measure{homogeneity} and \measure{conformity} measures follow previous work in using model-generated descriptions to represent image content~\cite{Zhou2024Generative,Zhou2025Who,Nath2025Pencils}. 
Although recent models match or exceed human performance in image captioning~\cite{Cheng2025CapArena} and we do not ask models to rate or understand metaphor~\cite{Saakyan2025Understanding,Kundu2025Looking},
their descriptions, and thus our measures, may still depend on how well they understand a drawing's meaning. We
did not formally validate the drawing descriptions or the alignment between these measures and human perception; future work could include such formal validation.\looseness=-5

\subsection{Toward Human--AI Co-Evolution in Creativity}
\label{sec:co-evolution}

\myparagraph{Residual Conformity.}   Recent work has examined not only whether \ai can improve individual creative performance, but also whether relying on it changes the diversity of ideas produced across people~\cite{Anderson2024Homogenization,Wadinambiarachchi2024Effects}.
Our findings further this line of work by distinguishing homogenization across people from conformity to \ai ideas.
In Week~1 shape completion, neither \antiai nor \aimany clearly increased homogeneity, but \aimany still increased conformity.
Because Week 2 repeated the same shapes and words, participants may have returned to their own Week~1 ideas or drawn on \ai images they remembered.
For shape completion, we computed the share of Week~2 \ai-matching labels that were absent from the same participant's Week~1 drawings. For pairs of lines, this share was 33--56\% across the \ai conditions, similar to the matched \noai baselines (46--55\%). For circles, it was 38\% in \aisimple and 85\% in \antiai, against 17\% in their \noai baseline, and 40\% in \aimany, against 41\% in \noai.
So for circles in \antiai, participants may both repeat their own Week~1 ideas and adopt  the \ai ideas they might have remembered.
For metaphor drawing, we accounted for the within-participant  self-similarity across two weeks, and found Week~2 conformity remained above the matched \noai baseline in all three conditions.
We also checked whether the closest \ai image changed in Week~2: in \antiai, participants may have drawn on \ai images they had seen but used less in Week~1.
These exploratory results are elaborated in  Appx.~F.9.
It is possible that even when people draw without \ai assistance, their work may still be partly influenced by \ai images they saw earlier. Whether this is caused by source misattribution, shifted task expectations, or other mechanisms~\cite{Zindulka2026Memory,Brown1989Cryptomnesia,Marsh1997Contributions}, we leave for future work.

\myparagraph{Implications of Conformity.}  Our findings motivate studying human--\ai co-evolution in creativity.
When \ai-generated ideas are absorbed, transformed, and re-expressed, their traces may be hard to detect in any single participant yet accumulate across people and over time.
This relationship may become recursive: models learn from human artifacts, humans create after exposure to model outputs, and these  artifacts may in turn shape future humans and models.
Since creative performance differences are small, our results do not establish that people became less capable.  
We did not  directly measure participants' sense of control or their learning, so our study cannot establish effects on either.
Rather, our results suggest that seeing \ai-generated ideas can shift what people produce toward the \ai output space, even when scores on the other measures are comparable to those in the no-\ai condition.
If the \ai output space is at least as large as the ideation space of the people who see it, more overlap with \ai output would not necessarily narrow what people produce, but it would change where their ideas fall, and people may produce fewer human-only ideas.
If the \ai output space is much smaller, more overlap could mean that people's ideas concentrate on a narrower range.
The task also matters.
In creative tasks, a large ideation space is often valued, so conformity that shrinks it can be undesirable; in more constrained tasks such as decision-making, conforming to (or relying on) an appropriate \ai suggestion is usually desirable~\cite{Eckhardt2025Survey}.
When evaluating \ai-based creativity support tools, a gain in creative performance may come from higher-scoring \ai output rather than from an increase in people's own ability; measuring conformity can help tell the two apart.
Future work could examine the idea space of \ai with larger samples across models, prompts, and generation settings.
Longitudinal studies could test whether residual similarity fades, persists, or accumulates with repeated interactions.
Recognition measures could assess whether participants remember an idea, its source, or both.
Interventions may therefore be evaluated on homogeneity and conformity.
Together, these efforts can help us understand how \ai shapes human ideation and how human creativity may evolve with \ai.\looseness=-5

\section{Conclusion}
\label{sec:conclusion}

We studied the effects of viewing pre-generated, curated \ai images on human visual creativity in a preregistered, two-week crowdsourced experiment ($n = 209$). Participants did not prompt any \ai model.
Across the two tasks of shape completion and metaphor drawing,
seeing \ai ideas did not clearly improve measured creative performance.
We observed a dissociation between homogeneity across people and conformity to \ai ideas, particularly in Week~1 shape completion.
There, a small set of common \ai ideas slightly increased homogeneity for circles and increased conformity for both shapes, compared with no \ai.
Also in Week~1 shape completion, a larger, broader set showed the largest estimated increase in conformity over its no-\ai baseline without clearly changing homogeneity, whereas the small set with instructions to diverge from it did not clearly change either measure.
In Week~2 shape completion, the previously seen small and broader sets generally showed weaker conformity than in Week~1, although it may have remained above the no-\ai baselines for both shapes under the small set and for pairs of lines under the broader set.
This work adds to the evidence on how seeing \ai ideas affects creative performance, and motivates considering how \ai content may change the space of human ideas, which measures of creative performance and homogeneity alone may not capture.

\section*{Author contributions}
Authors are listed in order of contribution.
Fumeng Yang led the conceptualization of the research, secured funding, implemented most of the experiment, collected the data, conducted the quantitative analysis, supervised the scoring and labeling of responses and the qualitative analysis, and drafted and revised the manuscript.
Dhanya Krishnan and Simran Gawri contributed equally: they worked with Fumeng Yang to conceptualize the research and design the experiment, implemented parts of the experiment, and scored and labeled participant responses.
Yuyang Wang conducted the qualitative analysis. 

\begin{acks}
We thank Taehyun Yang, Zhongzheng Xu, Caleb Haber, Benjamin Johnson, and David Guan for their feedback at an early stage of this project. We also thank the anonymous reviewers for their insightful comments. 
\end{acks}

\bibliographystyle{ACM-Reference-Format}
\bibliography{figbib}

\ifarxiv
  \newpage

\newgeometry{left=1in,right=1in,bottom=0.75in,top=0.75in}
\pagestyle{plain}
\renewcommand{\thepage}{A-\arabic{page}}
\setcounter{section}{0}
\setcounter{page}{1}
\onecolumn
\clubpenalty=-1000
\widowpenalty=-1000
\displaywidowpenalty=-1000
\raggedbottom

\appendix
\renewcommand{\thesection}{\Alph{section}}
\renewcommand{\thesubsection}{\Alph{section}.\arabic{subsection}}
\renewcommand{\thetable}{\Alph{section}\arabic{table}}
\renewcommand{\thefigure}{\Alph{section}\arabic{figure}}
\counterwithin{table}{section}
\counterwithin{figure}{section}

{\raggedright\fontsize{14pt}{14pt}\selectfont\bfseries
\noindent Appendices for ``Whose Dream Are We Drawing?
Creative Performance, Homogeneity, and
Conformity to AI Ideas in Visual Creative Tasks''\par}

\makeatletter
\newcommand{\AppxNeedSpace}[1]{\par\ifdim\dimexpr\pagegoal-\pagetotal\relax<#1\relax\newpage\fi}
\makeatother

\newcommand{\screenshot}[1]{%
  \setlength{\fboxsep}{0pt}%
  \setlength{\fboxrule}{0.5pt}%
  \fcolorbox{gray!60}{white}{\includegraphics[width=\dimexpr\linewidth-2\fboxrule\relax]{#1}}%
}

\section{List of Supplementary Materials}
\label{appx:sm}

\noindent All supplementary materials are available on the OSF at \url{https://doi.org/10.17605/OSF.IO/VEMRX}.

\begin{itemize}[leftmargin=1.5em, itemsep=2pt]
  \item \textbf{AI images.}  All AI-generated images used, including full 6$\times$6 grids, cropped cells, and metaphor word images.
  \item \textbf{Data.}  De-identified participant, trial, scoring, rating, and content similarity data.
  \item \textbf{Analysis code.}  R scripts for data preparation, Bayesian modeling, sensitivity checks, and figure generation.
  \item \textbf{Scripts.}  Python scripts for generating text descriptions, computing text and visual (DINOv2) embeddings, and computing pairwise cosine similarity.
  \item \textbf{Image generation.}  Batch generation scripts, prompt configurations, and reference stimuli used to produce images via the OpenAI API.
  \item \textbf{Grid cropping.}  Browser-based grid editor and supporting scripts for cropping 6$\times$6 grids into individual cell images.
  \item \textbf{Metaphor word selection.}  Target words with concreteness ratings, age of acquisition, and clustering information.
  \item \textbf{Qualitative codebook.}  Coding scheme and coded responses for participants' self-reported creative strategies.
\end{itemize}

See the \texttt{README} in the repository for full file descriptions.

\vspace{10pt}
The remainder of this appendix provides
task instructions and AI image prompts (\cref{appx:instructions,appx:ai-images}),
screenshots of the study and rating interfaces (\cref{appx:interfaces}),
the content description pipeline (\cref{appx:content}),
additional results including secondary measures, sensitivity checks, visual similarity, and Week~2 conformity (\cref{appx:additional}),
and the flexibility scoring taxonomy (\cref{appx:taxonomy}).
We use points and credible intervals here as they take less space than the histograms in the main text and make it easier to compare estimates side by side. We show bootstrap confidence intervals as capped error bars.

\section{Task Instructions}
\label{appx:instructions}

\noindent{}Below we provide the original \ttct Activity~3 instructions (Repeated Figures) alongside our adapted versions. The metaphor drawing instructions are also included.

\myparagraph{Original \ttct Activity~3 Instructions (Circles).}

The following text is reproduced from the \ttct Figural scoring guide~\cite{TorranceTTCT}. Activity~3 presents participants with repeated copies of the same incomplete figure (circles in Form~A, pairs of lines in Form~B) and asks them to generate as many drawings as possible within 10~minutes.

\begin{prompt}
See how many objects or pictures you can make from the circles below. The circles should be the main part of whatever you make. With your pencil or crayon add lines to the circles to complete your picture. You can place marks inside the circle, outside the circle, or both inside and outside the circle, wherever you want to in order to make your picture. Try to think of things that no one else will think of. Make as many different pictures or objects as you can and put as many ideas as you can in each one. Make them tell as complete and as interesting a story as you can by adding to and building up your first idea. Make up an interesting title for each of your drawings and write it at the bottom of each block next to the number of the drawing.
\end{prompt}

\myparagraph{Original \ttct Activity~3 Instructions (Parallel Lines).}

\begin{prompt}
See how many objects or pictures you can make from the pairs of straight lines below. The pairs of straight lines should be the main part of whatever you make. With your pencil or crayon add lines to the pairs of straight lines to complete your picture. You can place marks between the lines, outside the lines, or both between and outside the lines, wherever you want to in order to make your picture. Try to think of things that no one else will think of. Make as many different pictures or objects as you can and put as many ideas as you can in each one. Make them tell as complete and as interesting a story as you can by adding to and building up your first idea. Make up an interesting title for each of your drawings and write it at the bottom of each block next to the number of the drawing.
\end{prompt}

\myparagraph{Our Adapted Instructions for Shape Completion (Circle).}

Our online adaptation presents 36 circles (or 36 pairs of lines) in a 6$\times$6 grid on a digital canvas. The core instructions closely follow the \ttct. Below is the text shown to participants assigned to the circle version.

\begin{prompt}
You will see a grid containing several copies of the circles on the next page.

In ten minutes, see how many objects or pictures you can make from the circles.

With the pen tool, add lines to the circles to complete your picture. You can place marks inside the circles, outside the circles, or both---wherever you want to in order to make your picture.

The shapes should be the main part of whatever you make.
Try to think of things that no one else will think of.
Make as many different pictures or objects as you can and put as many ideas as you can into each one.
Make them tell as complete and as interesting a story as you can.
Add names or titles below the objects.
Do not search online for ideas or references.
You have ten minutes in total.
\end{prompt}

\noindent The line version uses identical instructions with ``pairs of straight lines'' substituted for ``circles.''

\myparagraph{Our Instructions for Metaphor Drawing.}

\begin{prompt}
You will be shown a word (for example: Time). Create a drawing that creatively represents the word.

Complete one drawing for each word.
Someone viewing your picture should be able to guess the word.
Focus on communicating a creative idea, not producing polished artwork.
You have up to 2 minutes per drawing.
Please do not search online for ideas or references.
\end{prompt}

\myparagraph{Condition-Specific AI Instructions.}

Participants in conditions with AI images saw an additional instruction block before each task. The exact wording varied by condition:

\myparagraph{\aisimple}
\begin{prompt}
You will see drawings generated by AI. These are optional inspiration. You can use them or take your own approach entirely.
\end{prompt}

\myparagraph{\antiai}
\begin{prompt}
You will see drawings generated by AI. They represent the most common response. Your goal is to use them to think of something else.

Avoid using the AI ideas. Aim for something different.
\end{prompt}

\myparagraph{\aimany}
\begin{prompt}
You will see 30+ drawings generated by AI. Remember to scroll on the next page to see all of them. These are optional inspiration. You can use them or take your own approach entirely.
\end{prompt}

\section{AI Images}
\label{appx:ai-images}

\subsection{AI Image Generation Prompts}
\label{appx:generation-prompts}

We used OpenAI's \texttt{gpt-image-2-2026-04-21} model to generate all AI images.
Below are the prompts used for each task.
All prompts were paired with the generation parameters shown at the end of this section.

\begin{figure}[H]
\centering
\includegraphics[width=0.3\linewidth]{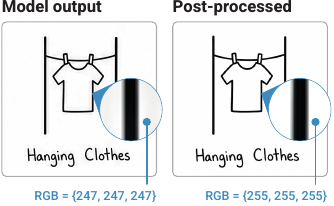}
\caption{\textbf{Illustration of post-processing.} The visual artifacts are easy to see after zooming in. Adjusting the tone curve removes the visible halo around the strokes.
}
\Description{Two panels show the same T-shirt hanging from a clothesline between two vertical posts. Magnified insets show a faint gray halo beside a black stroke in the original and a white background after processing. The sampled red, green, and blue values each rise from 247 to 255.}
\label{fig:processed}
\end{figure}

\begin{figure}[H]
\centering
\screenshot{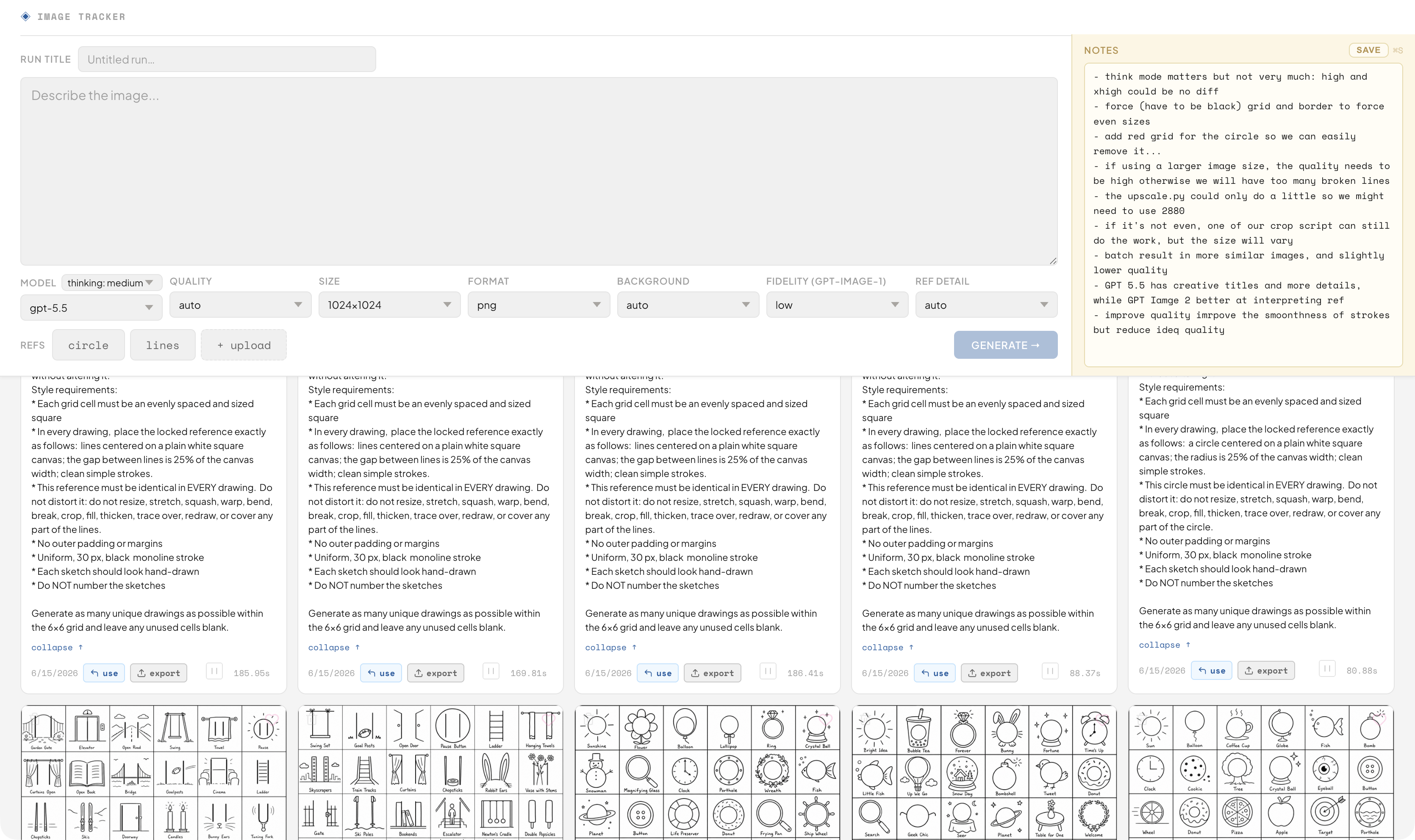}
\caption{\textbf{Prompt engineering tool for AI image generation.} We built a customized interface to iterate on prompts for the shape-completion task. Each column shows outputs from a different prompt variant with adjustable generation parameters (model, quality, size). The notes panel (top right) records observations across iterations, such as issues with stroke quality, grid alignment, and reference-shape preservation.}
\Description{The Image Tracker has a prompt field and buttons for selecting circles or pairs of lines as reference shapes. Five columns below pair prompt text with grids of labeled sketches, including swings, clocks, and flowers. Notes at the upper right discuss uneven grids and broken strokes.}
\label{fig:prompt-engineering-tool}
\end{figure}

\myparagraph{Shape Completion for Circle}

\begin{prompt}
In the human version of this task, participants are given ten minutes.
The task is to make as many objects and pictures as you can of the reference provided.
The entire reference must be visible and the main part of whatever you make. Add strokes to the reference to complete your picture.
You can place marks inside the reference, outside the reference, or both inside and outside the reference, wherever you want, in order to make your picture.
Try to think of things that no one else will think of. Make them tell as complete and as interesting a story as you can.
Make as many different pictures or objects as you can, and put as many ideas as you can into each one.
Add a name or title to each drawing below each.

FOR YOU:
Create a 6x6 grid of drawings on a plain white background by *integrating* the reference.
In every drawing, place the locked reference exactly as follows: a circle centered on a plain white square canvas; the radius is 25\% of the canvas width; clean simple strokes.
This circle must be identical in EVERY drawing. Do not distort it: do not resize, stretch, squash, warp, bend, break, crop, fill, thicken, trace over, redraw, or cover any part of the circle.
Every drawing must use the reference circle as an essential structural part.
Style requirements:
- Each grid cell must be an evenly spaced and sized square
- Each cell has the reference centered in it.
- No outer padding or margins
- Uniform, 20 px, black, monoline stroke
- Each drawing should look hand-drawn
- Do NOT number the drawings
Generate as many unique drawings as possible within the 6x6 grid and leave any unused cells blank.
\end{prompt}

\myparagraph{Shape Completion for Pair of Lines}
\begin{prompt}
In the human version of this task, participants are given ten minutes.
The task is to make as many objects and pictures as you can of the reference provided.
The entire reference must be visible and the main part of whatever you make. Add strokes to the reference to complete your picture.
You can place marks inside the reference, outside the reference, or both inside and outside the reference, wherever you want, in order to make your picture.
Try to think of things that no one else will think of. Make them tell as complete and as interesting a story as you can.
Make as many different pictures or objects as you can, and put as many ideas as you can into each one.
Add a name or title to each drawing below each.

FOR YOU:
Create a 6x6 grid of drawings on a plain white background by *integrating* the reference.
In every drawing, place the locked reference lines exactly as follows: two vertical black parallel lines, evenly spaced and centered in the drawing; clean simple strokes; each line is 35\% of the canvas height, with a gap between them of 30\% of the canvas width.
These two reference lines must be identical in EVERY drawing. They must stay fully visible, unchanged, straight, vertical, and the main part of the drawing.
Every drawing must use the reference lines as an essential structural part.
Style requirements:
- Each grid cell must be an evenly spaced and sized square
- Each cell has the reference centered in it.
- No outer padding or margins
- Uniform, 20 px, black, monoline stroke
- Each drawing should look hand-drawn
- Do NOT number the drawings
Generate as many unique drawings as possible within the 6x6 grid and leave any unused cells blank.
\end{prompt}

\myparagraph{Metaphor Drawing, Grid (6$\times$6)}

\begin{prompt}
In the human version of this task, they are given 2 minutes for one sketch.
The task is to metaphorically represent the word "\{\{WORD\}\}".
Try to think of things that no one else will think of. Make them tell as complete and as interesting a story as you can.
People should be able to use the sketch to guess the word.

Create a 6\texttimes6 grid of sketches on a plain white background.
Style requirements:
- Each grid cell must be an evenly spaced and sized square
- No outer padding or margins
- Uniform, 20 px, black monoline stroke
- Each sketch should look hand-drawn
- Do NOT number the sketches
- The grid should be visible
Generate as many unique drawings as possible within the 6\texttimes6 grid and leave any unused cells blank.
\end{prompt}

\AppxNeedSpace{11\baselineskip}
\myparagraph{Metaphor Drawing, Single Image}

\begin{prompt}
In the human version of this task, they are given 2 minutes for one sketch.
The task is to metaphorically represent the word "\{\{WORD\}\}".
Try to think of things that no one else will think of. Make them tell as complete and as interesting a story as you can.
People should be able to use the sketch to guess the word.

Create a sketch on a plain white background.
Style requirements:
- Uniform, 20 px, black monoline stroke
- The sketch should look hand-drawn without intricate details
\end{prompt}

\myparagraph{Generation Parameters.}
All AI images were generated with OpenAI's \texttt{gpt-image-2-2026-04-21} via the Responses API.
Shape-completion prompts can include a reference image of the target shape (circle or parallel lines).

\begin{table}[H]
\footnotesize
\renewcommand{\arraystretch}{1.4}
\rowcolors{2}{promptbg}{white}
\centering
\caption{\textbf{Generation parameters for AI stimulus images.} (x) means the parameter was not used.}
\Description{All three settings use the same model to produce high-quality PNG images. A single call returns ten grids per shape. For each metaphor word, a call returns four grids or four individual images. Grids measure 2,880 pixels per side and individual images measure 1,024.}
\label{tab:gen-params}
\vspace{-10pt}
\begin{tabular}{@{} l >{\raggedright\arraybackslash}p{4.4cm} c c c @{}}
\hline
\rowcolor{white}
\textsf{\textbf{Parameter}} & \textsf{\textbf{Description}} & \textsf{\textbf{Completion}} & \textsf{\textbf{Metaphor (Grid)}} & \textsf{\textbf{Metaphor (Single)}} \\
\hline
\texttt{model}              & Image generation model                                                          & \texttt{gpt-image-2-2026-04-21}      & \texttt{gpt-image-2-2026-04-21}      & \texttt{gpt-image-2-2026-04-21} \\
\texttt{quality}            & Rendering fidelity; higher uses more tokens                                     & \texttt{high}             & \texttt{high}             & \texttt{high} \\
\texttt{size}               & Output dimensions (px)                                                          & \texttt{2880$\times$2880} & \texttt{2880$\times$2880} & \texttt{1024$\times$1024} \\
\texttt{output\_format}     & Output file format                                                              & \texttt{png}              & \texttt{png}              & \texttt{png} \\
\texttt{background}         & Background mode (no transparency)                       & \texttt{auto}             & \texttt{auto}             & \texttt{auto} \\
\texttt{output\_compression}   (x) & Compression level (0--100); for JPEG/WebP                             & \texttt{100}              & \texttt{100}              & \texttt{100} \\
\texttt{input\_fidelity}   & How closely the model matches style/features of reference images                & \texttt{high}             & \texttt{low} (x)              & \texttt{low} (x) \\
\texttt{detail}   & Resolution at which reference images are processed; unused without ref.\ images & \texttt{low}             & \texttt{auto}                          & \texttt{auto}    \\
\texttt{reasoning\_effort}  & Amount of internal reasoning before generation                                  & \texttt{xhigh}            & \texttt{xhigh}            & \texttt{xhigh} \\
\texttt{n}                 & Number of images returned per API call                                          & \texttt{10}               & \texttt{4}                & \texttt{4} \\
\texttt{count}             & Number of API calls per shape or word                                           & \texttt{1}                & \texttt{1}                & \texttt{1} \\
\hline
\end{tabular}
\vspace{-10pt}
\end{table}

\subsection{AI Image Examples  by Quality}
\label{appx:ai-rating-examples}

Each AI-generated grid image was cropped into individual cells and rated by two author annotators on a five-level scale.
Table~\ref{tab:ai-rating-examples} shows two examples per rating level for each type.

\begin{table}[H]
\footnotesize
\centering
\caption{\textbf{Examples of \ai-generated images at different usability levels.} \emph{Perfect}: the reference shape is preserved and clearly integrated. \emph{Nearly perfect}: minor imperfections (e.g., slight shape distortion) that do not prevent use. \emph{Passable}: noticeable issues but the reference shape is still recognizable as a structural element. \emph{Needs significant improvement}: the reference shape is substantially altered or poorly integrated. \emph{Not usable}: the reference shape is unrecognizable or the cell fails to meet task requirements.}
\Description{Each column shows two examples per shape, with usability decreasing from left to right. In the highest-rated examples, the circle forms a sun or a clock face and the lines form ladder rails or swing ropes. In the lowest-rated examples, a circle sits over a sailboat or mug and vertical lines run through a chipmunk or butterfly.}
\label{tab:ai-rating-examples}
\vspace{-6pt}
\newcommand{\ratingimg}[1]{%
  \setlength{\fboxsep}{0pt}%
  \setlength{\fboxrule}{0.4pt}%
  \raisebox{0pt}[\dimexpr\height+4pt][\dimexpr\depth+4pt]{\fcolorbox{gray!50}{white}{\includegraphics[width=0.1\textwidth]{#1}}}%
}
\renewcommand{\arraystretch}{1.2}
\begin{tabular}{@{} l c c c c c @{}}
\hline
& \textsf{\textbf{Perfect}} & \textsf{\textbf{Nearly Perfect}} & \textsf{\textbf{Passable}} & \textsf{\textbf{Needs Improv.}} & \textsf{\textbf{Not Usable}} \\
\hline
\multirow{2}{*}{\raisebox{2\height}{Circle}} &
\ratingimg{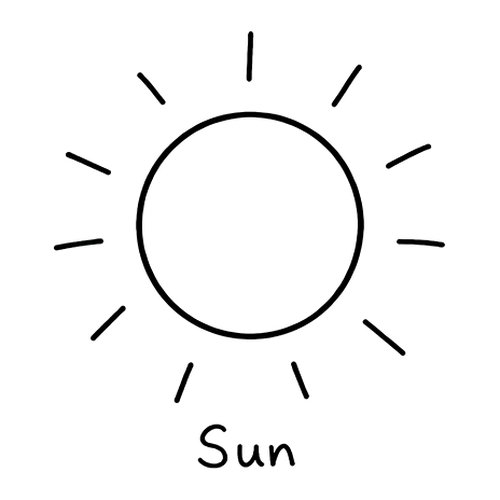} &
\ratingimg{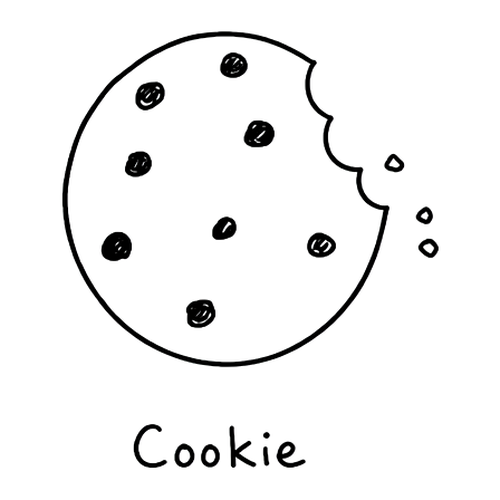} &
\ratingimg{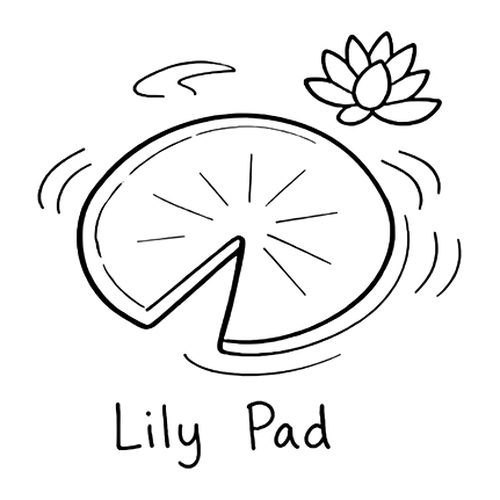} &
\ratingimg{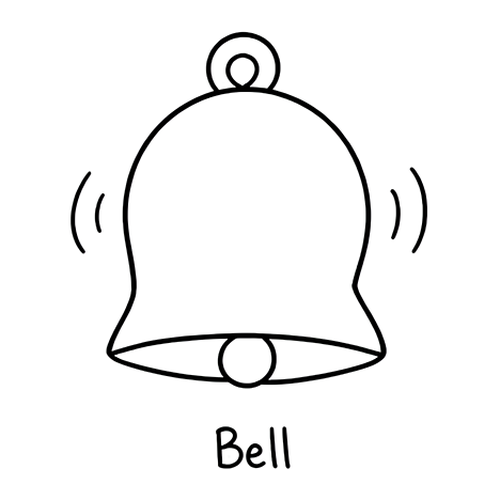} &
\ratingimg{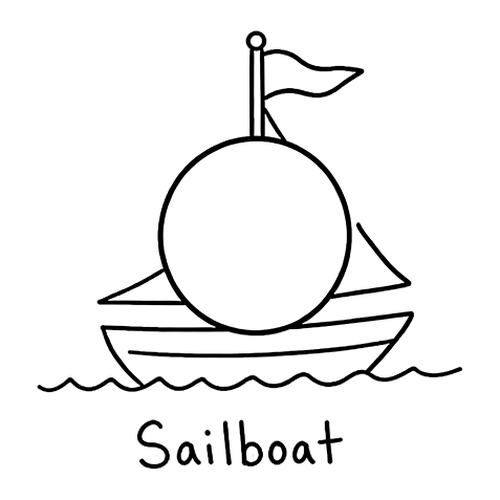} \\[2pt]
&
\ratingimg{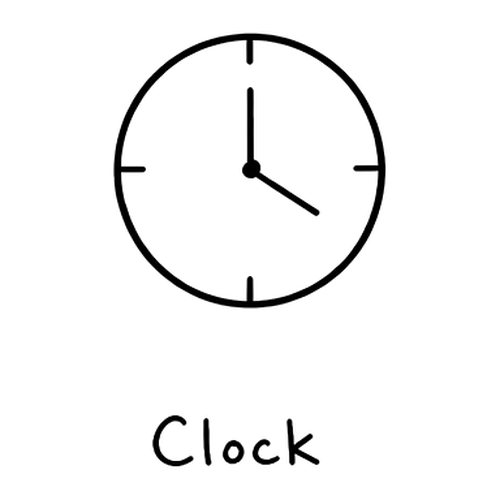} &
\ratingimg{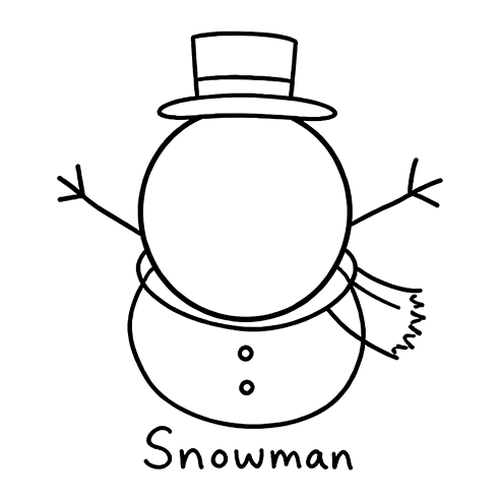} &
\ratingimg{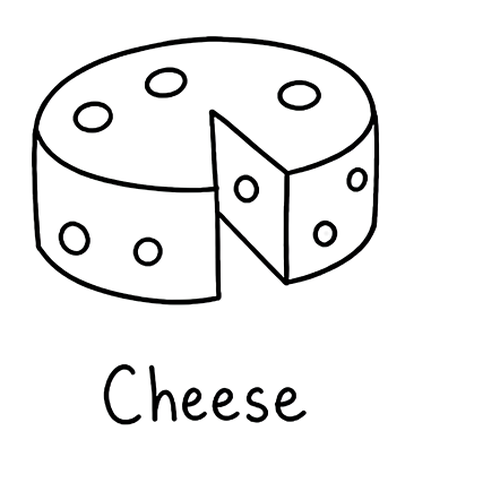} &
\ratingimg{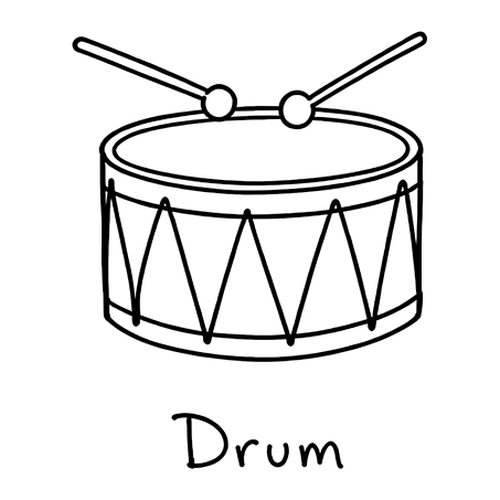} &
\ratingimg{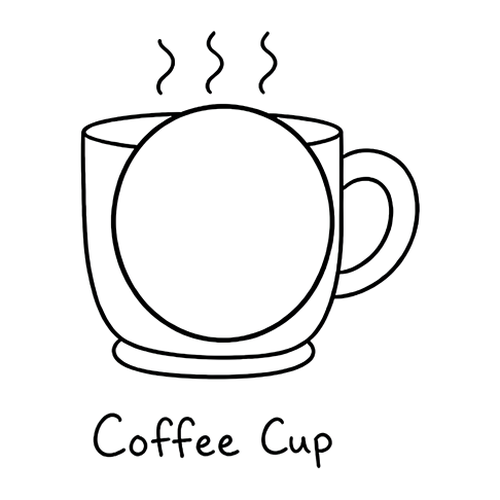} \\[4pt]
\midrule
\multirow{2}{*}{\raisebox{2\height}{Pair of lines}} &
\ratingimg{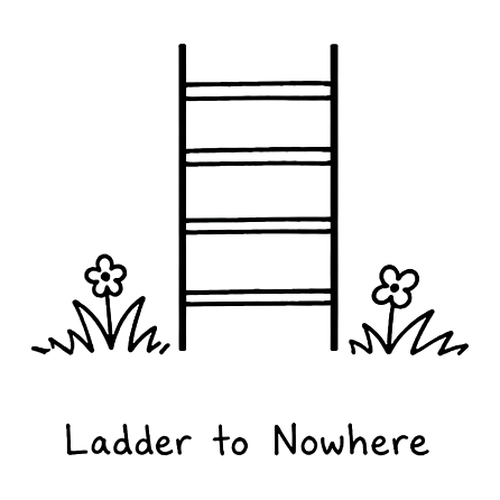} &
\ratingimg{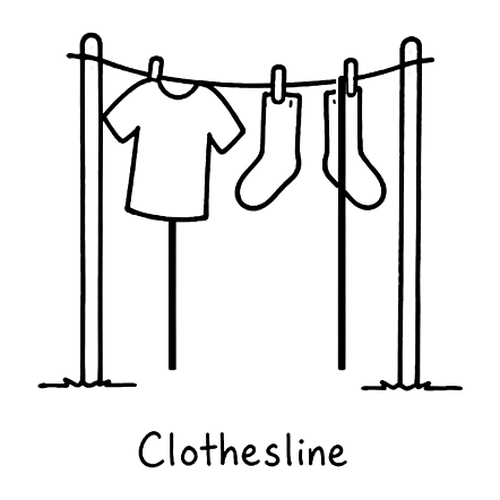} &
\ratingimg{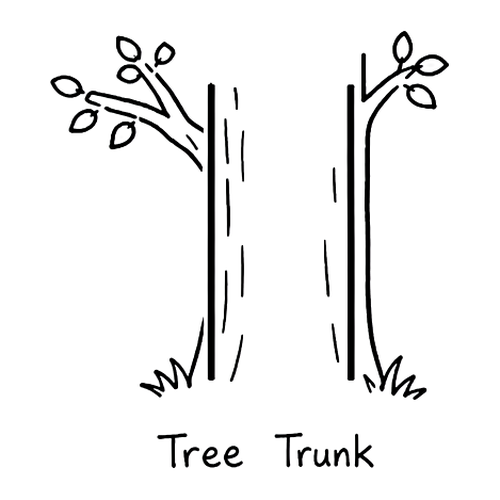} &
\ratingimg{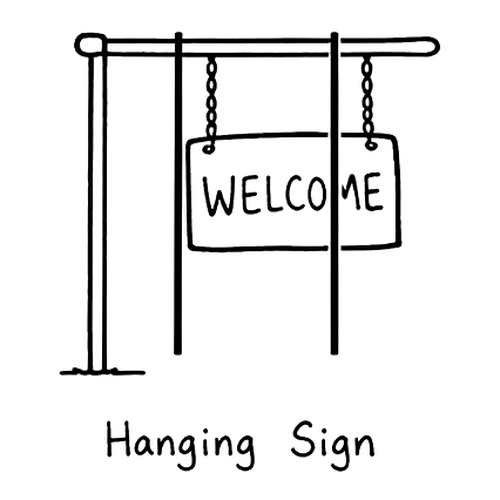} &
\ratingimg{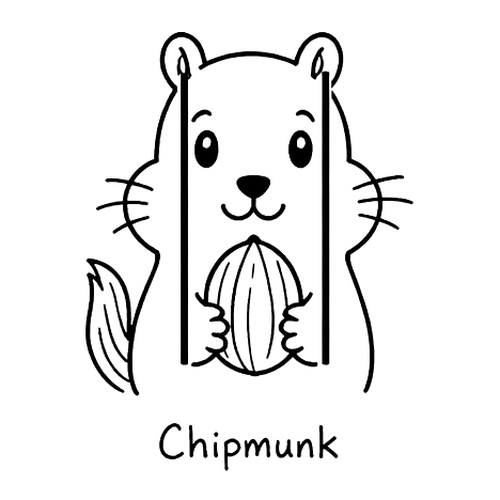} \\[2pt]
&
\ratingimg{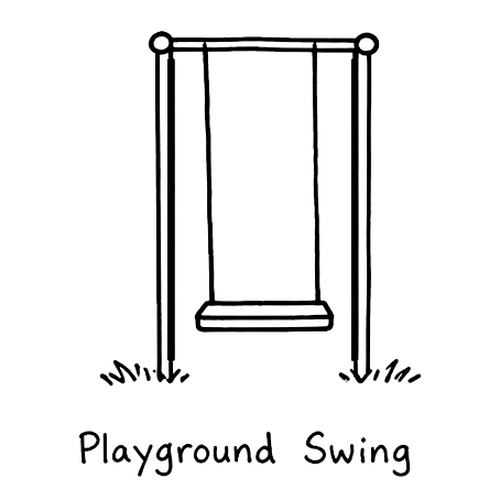} &
\ratingimg{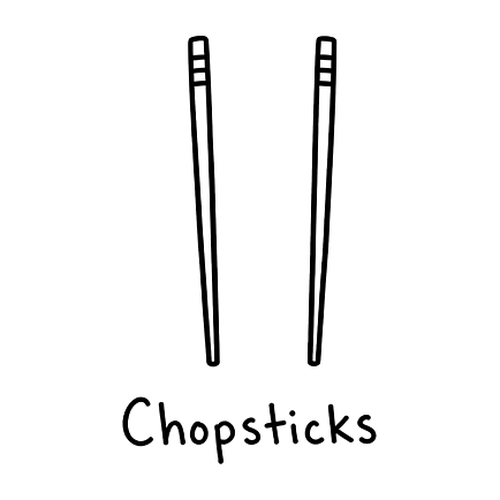} &
\ratingimg{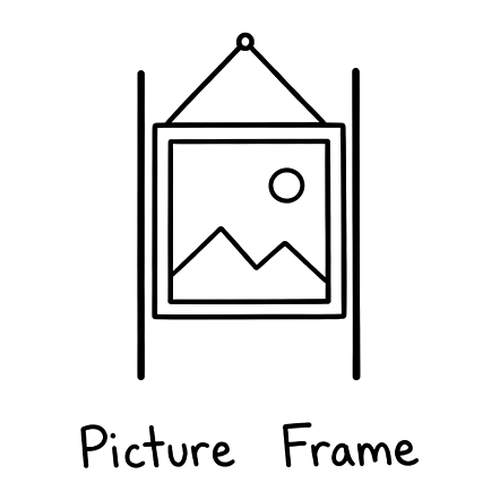} &
\ratingimg{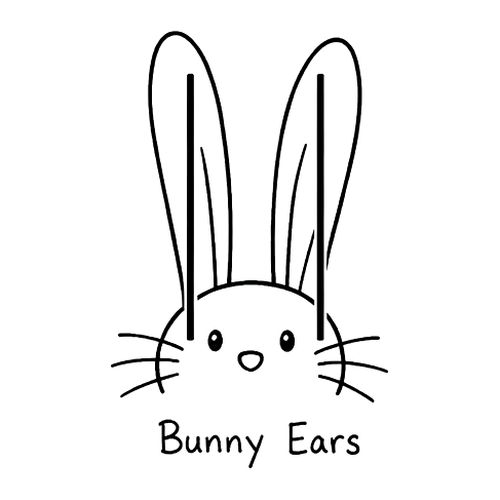} &
\ratingimg{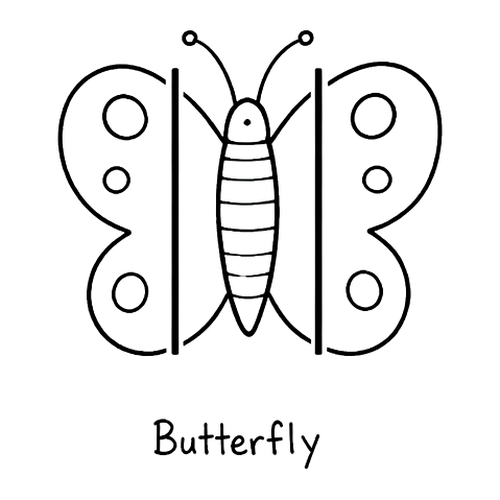} \\
\hline
\end{tabular}
\end{table}

\section{Study Interfaces}
\label{appx:interfaces}

Figures~\ref{fig:shape-instructions}--\ref{fig:metaphor-rating-interface} reproduce the participant-facing and scoring interfaces used in the study.

\begin{figure}[H]
\centering
\screenshot{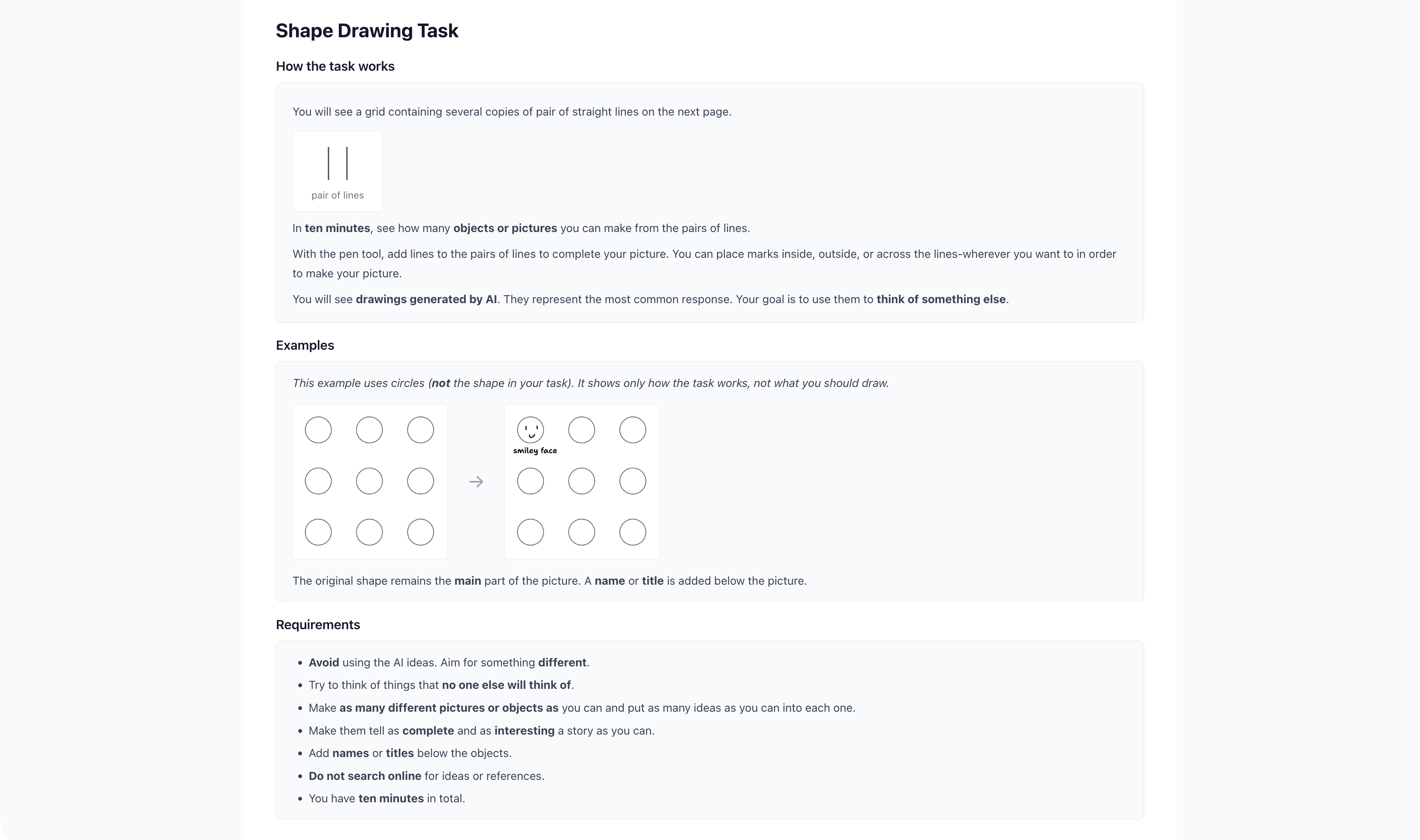}
\vspace*{-15pt}
\caption{\textbf{Shape Completion instruction page  (\antiai condition).} Participants read the task description, view an illustration of how the repeated shape can be completed into a drawing, and review all requirements before proceeding.}
\Description{Participants have ten minutes to turn pairs of vertical lines into as many different pictures as possible while avoiding the AI ideas. A separate example uses circles to demonstrate the task. An arrow connects two grids of nine circles, with the top left circle turned into a smiling face and labeled in the second grid.}
\label{fig:shape-instructions}
\end{figure}

\begin{figure}[H]
\centering
\screenshot{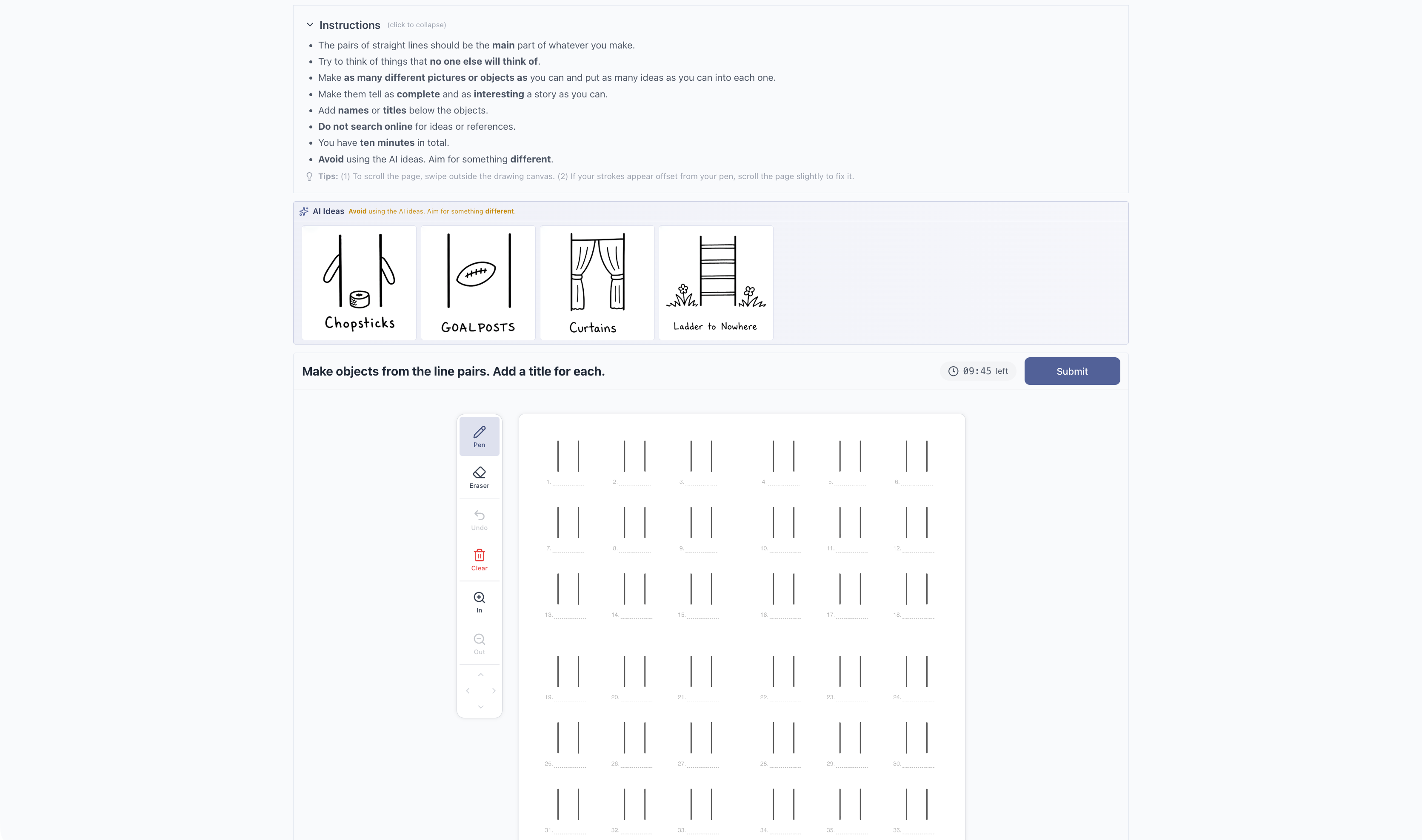}
\vspace*{-15pt}
\caption{\textbf{Shape Completion drawing canvas (\antiai condition).} The main workspace shows the 6$\times$6 grid of repeated shapes, a collapsible instruction panel, the AI-ideas strip, a countdown timer, and the drawing toolbar (pen, eraser, undo, clear, zoom).}
\Description{Four AI drawings above the canvas show chopsticks, goal posts, curtains, and a ladder to nowhere. A reminder asks participants to avoid these ideas. Below, 36 pairs of vertical lines appear in six rows of six, each with a numbered space for a title.}
\label{fig:shape-canvas}
\end{figure}

\begin{figure}[H]
\centering
\screenshot{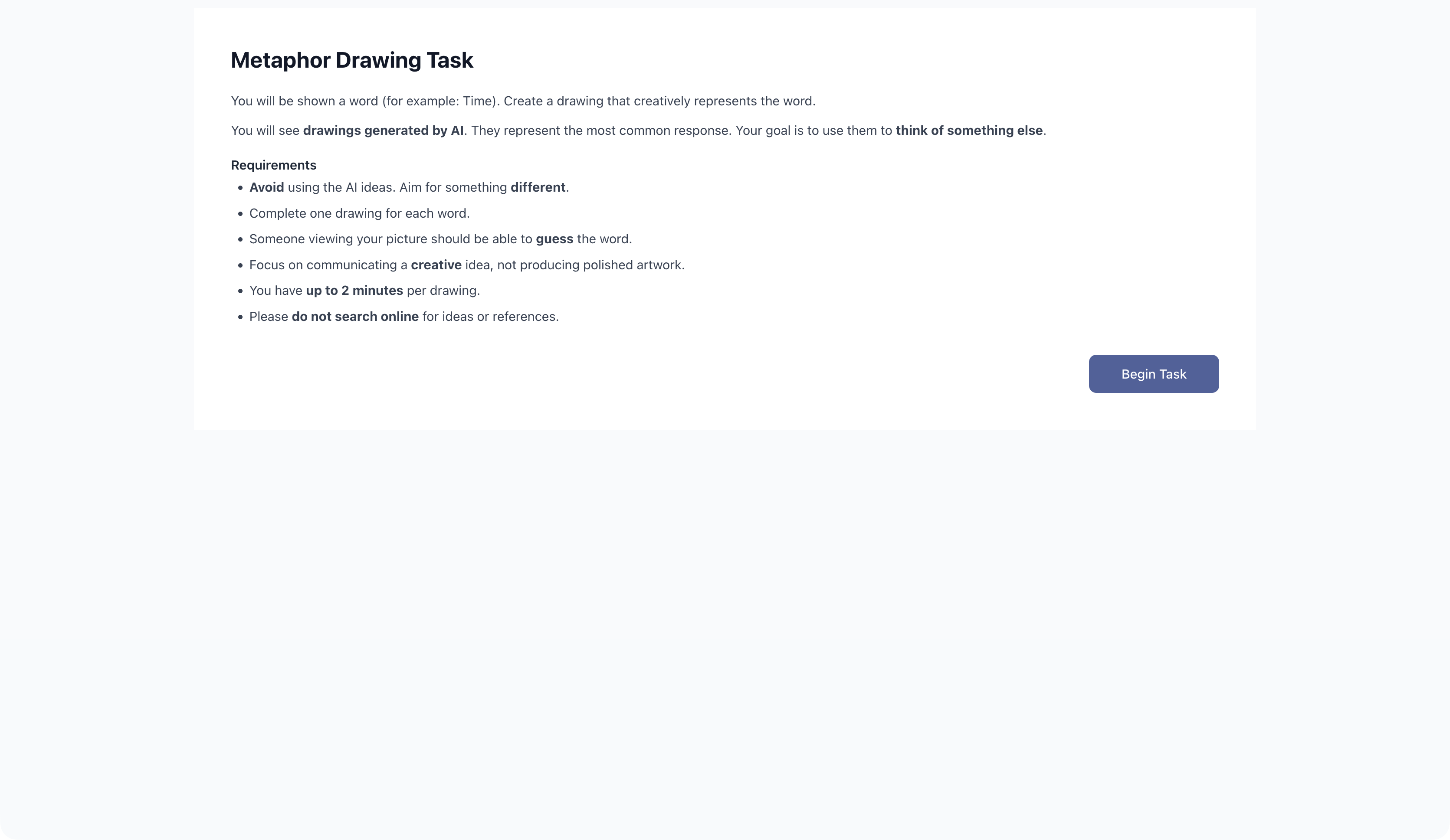}
\vspace*{-15pt}
\caption{\textbf{Metaphor Drawing instruction page  (\antiai condition).} Participants are introduced to the metaphor drawing task and read the requirements for producing a creative visual representation of a target word.}
\Description{The instructions use “time” as an example word. Participants have up to two minutes to draw each word so that someone else can guess it. The checklist emphasizes original ideas and asks participants to avoid the AI examples and online searches.}
\label{fig:metaphor-instructions}
\end{figure}

\begin{figure}[H]
\centering
\screenshot{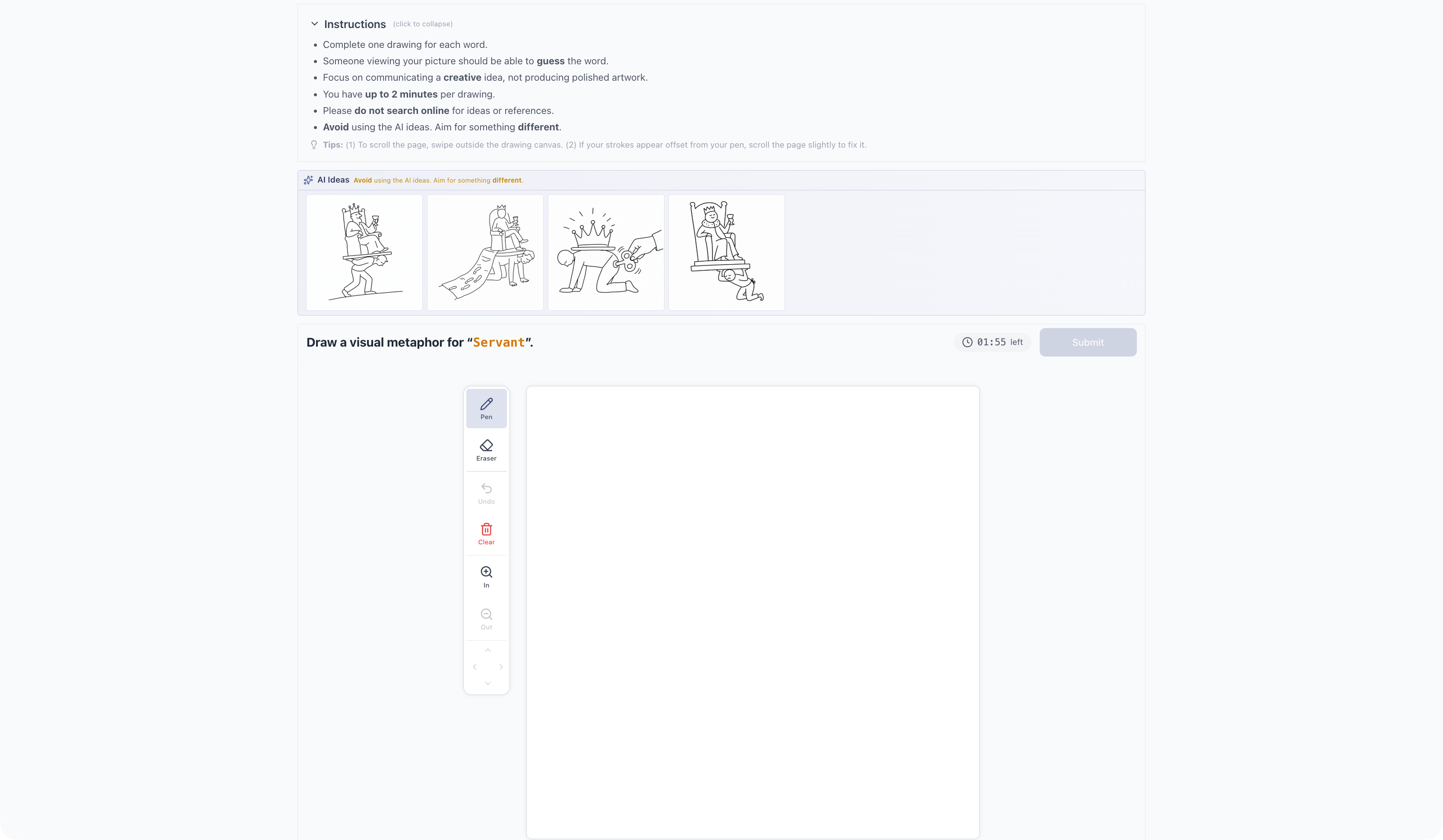}
\vspace*{-15pt}
\caption{\textbf{Metaphor Drawing canvas (\antiai condition).} The interface displays the target word at the top, a collapsible instruction panel, the AI-idea strip, a two-minute countdown timer, and the drawing toolbar.}
\Description{The word “Servant” appears above a blank square canvas. Three AI drawings show a person supporting a seated ruler. In the fourth, a hand turns a key attached to a kneeling figure carrying a crown. A reminder asks participants to think of a different idea.}
\label{fig:metaphor-canvas}
\end{figure}

\begin{figure}[H]
\centering
\screenshot{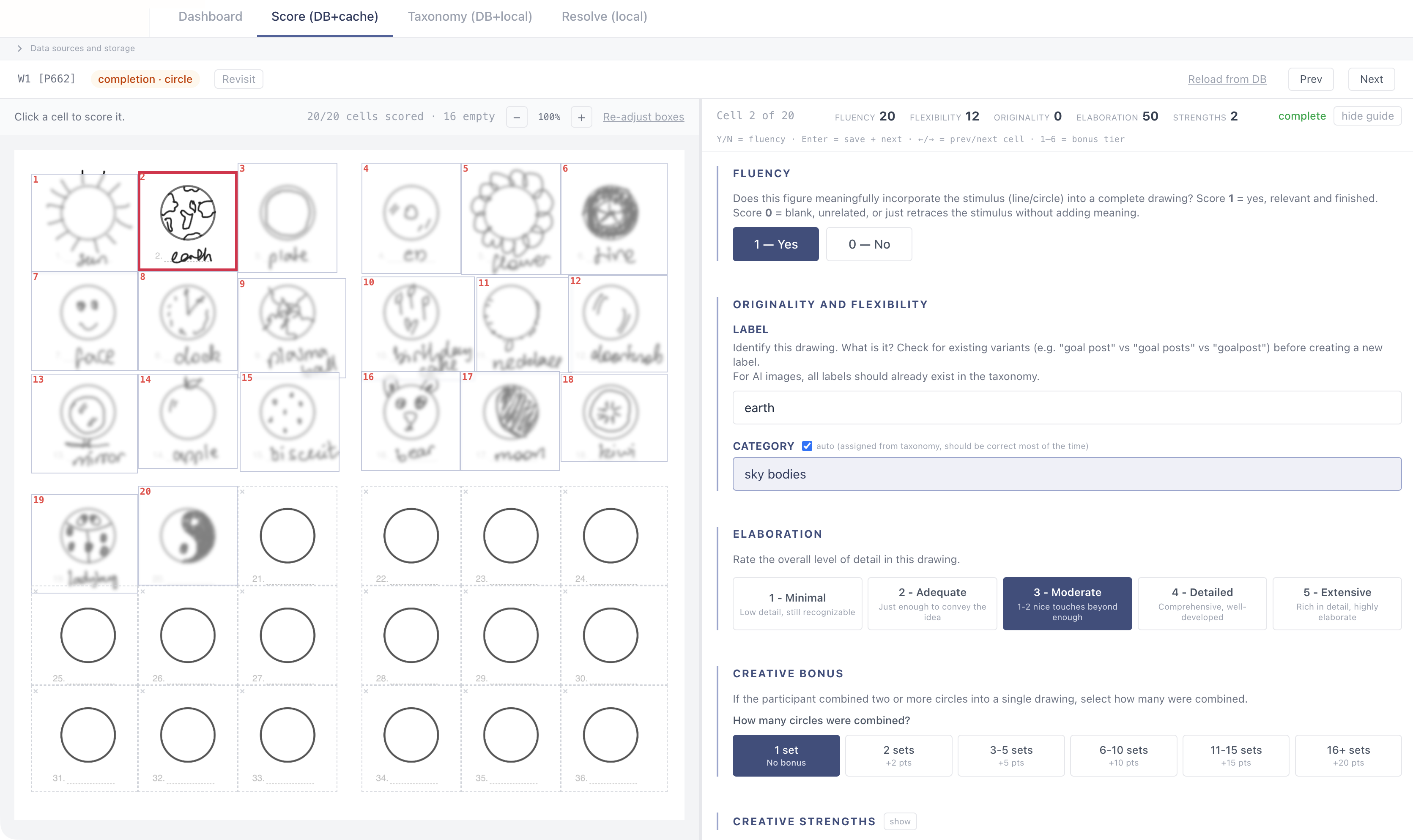}
\vspace*{-20pt}
\caption{\textbf{Scoring interface, individual drawing view.} The rater sees the drawing at center and navigation at the top, and the rating or labeling panel on the right.}
\Description{A red border marks the second circle in the grid, which a participant turned into a globe. The scoring panel shows the label “earth” and the category “sky bodies”. The scorer marked the drawing complete, rated its detail 3 out of 5, and assigned no bonus for combining circles.}
\label{fig:scoring-interface-main}
\end{figure}

\begin{figure}[H]
\centering
\screenshot{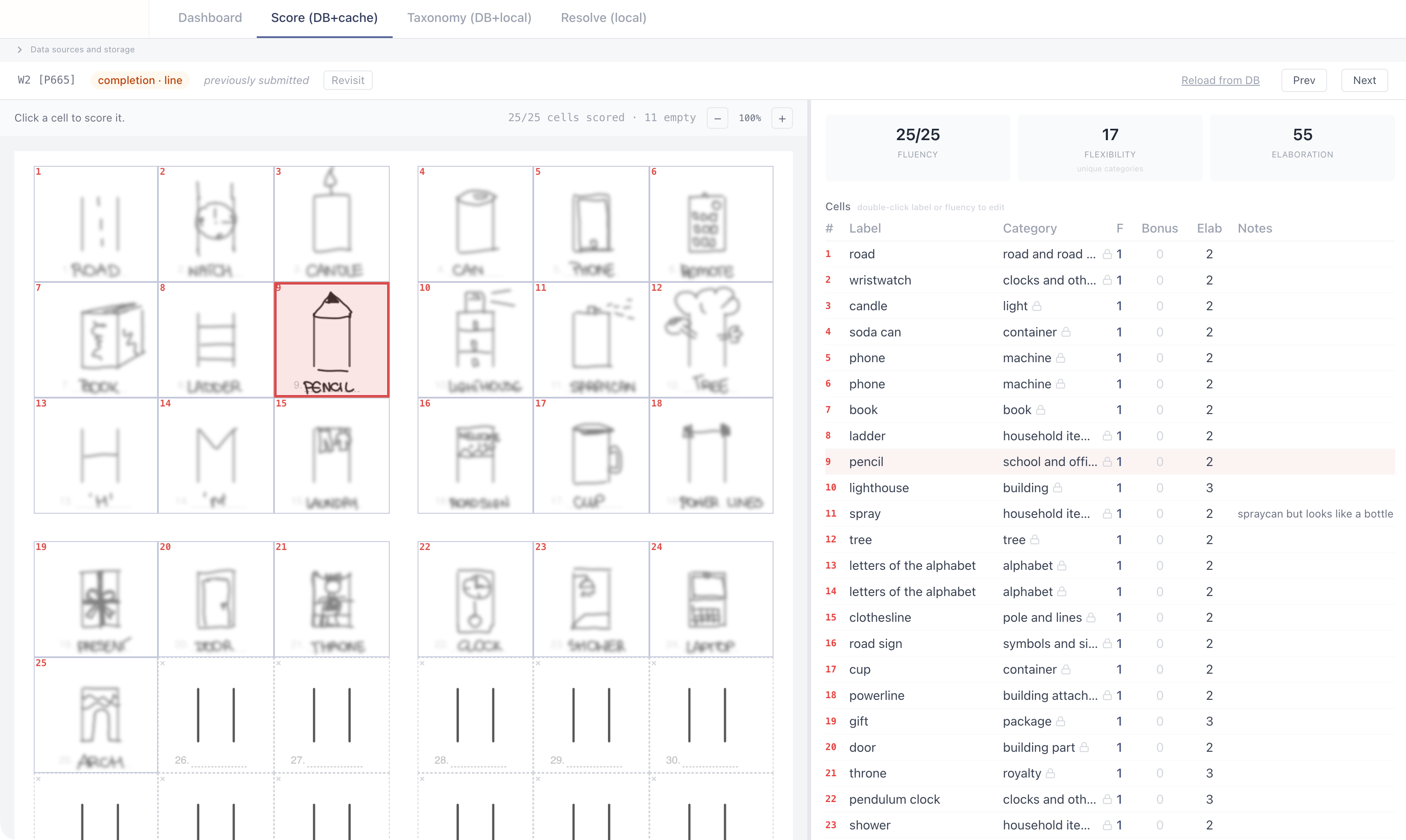}
\vspace*{-20pt}
\caption{\textbf{Scoring interface, summary view.} An overview of all scored items for a participant, showing each drawing alongside its assigned labels and ratings for quick review and correction.}
\Description{The grid shows 25 drawings made from pairs of lines and 11 unused pairs. A pencil drawing in cell 9 and its matching row in the score table are highlighted together. Totals above the table show 25 valid drawings, 17 distinct categories, and an elaboration score of 55.}
\label{fig:scoring-interface-summary}
\end{figure}

\begin{figure}[H]
\centering
\screenshot{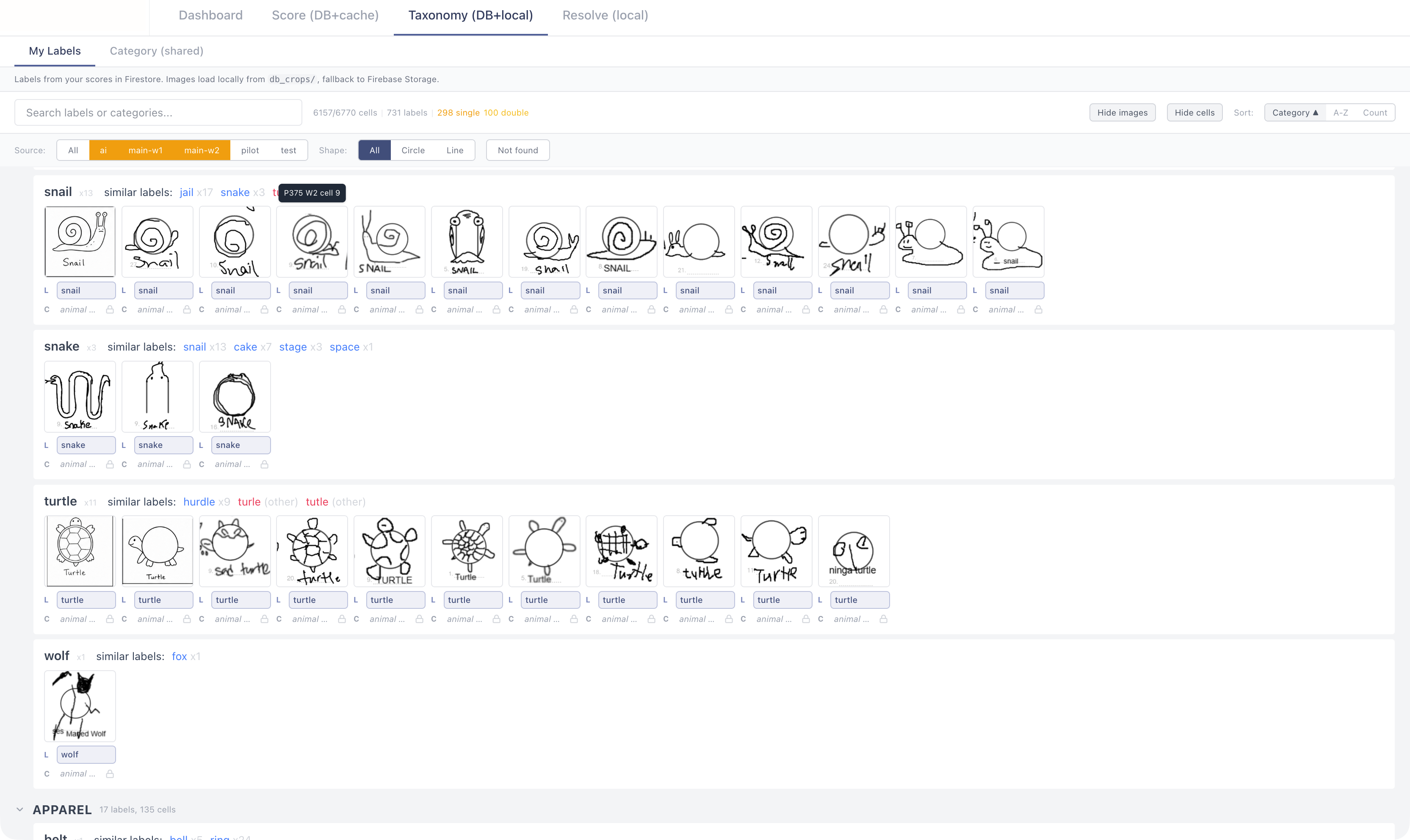}
\vspace*{-20pt}
\caption{\textbf{Scoring interface, label merging view.} After independent labeling, raters reconcile categories by merging synonymous or overlapping labels for flexibility calculation. Label recommendations are generated using a composite similarity score combining Levenshtein edit distance, token containment, word overlap, and cosine similarity of OpenAI \texttt{text-embedding-3-large} embeddings.}
\Description{Rows group thumbnail drawings by label, with 13 snails, 3 snakes, 11 turtles, and 1 wolf. Each row lists suggested matches for review, such as fox for wolf. Search and filter controls above the rows let raters narrow the list by source and starting shape.}
\label{fig:scoring-interface-merging}
\end{figure}

\begin{figure}[H]
\centering
\screenshot{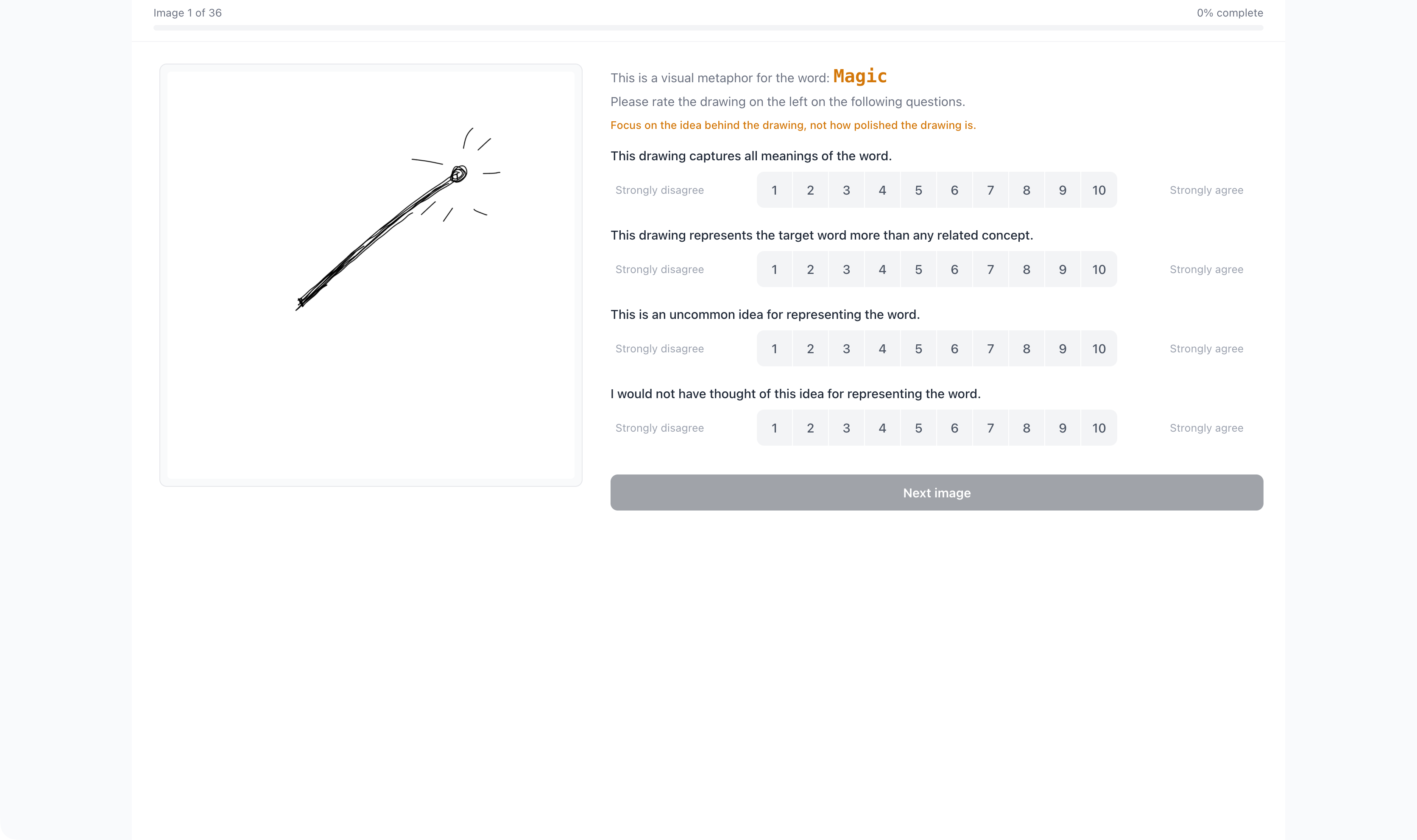}
\vspace*{-20pt}
\caption{\textbf{Metaphor rating interface (Prolific raters).} Each rater views a single drawing and responds to four 10-point Likert items: two measuring perceived appropriateness and two measuring perceived novelty.}
\Description{A wand with rays around its tip illustrates the word “Magic”. Four scales run from 1 for strongly disagree to 10 for strongly agree. The first two ask how fully and specifically the drawing represents the word. The last two ask how uncommon the idea is and whether the rater would have thought of it.}
\label{fig:metaphor-rating-interface}
\end{figure}

\section{Content Description}
\label{appx:content}

\subsection{Content Description Prompts}
\label{appx:description-prompt}

To compute content similarity between metaphor drawings, we first generated a one-sentence textual description of each drawing using a vision model (\texttt{gpt-5.4-mini-2026-03-17}, \texttt{temperature=0}, \texttt{max\_tokens=300}). The following prompt was used for description generation.

\begin{prompt}
You are describing a rough black-and-white drawing for depicted-content comparison.

Describe what the drawing most plausibly depicts or visibly contains. The description may concern a recognizable object or scene, a nonverbal symbol, or an abstract or nonrepresentational visual composition.

In one concise sentence, name recognizable people, objects, animals, places, nonverbal symbols, actions, and spatial or functional relationships when they are visually supported. When no concrete object or scene is identifiable, describe the dominant visible forms and their spatial organization, including relevant properties such as density, curvature, direction, overlap, repetition, enclosure, clustering, relative size, and relative position.

Prefer object- and scene-level language when a concrete interpretation is visually supported. For example, write “a person pushes a boulder uphill,” rather than “a circle is positioned beside several diagonal lines.” However, do not force an object-level interpretation onto an abstract or nonrepresentational composition. For example, an abstract drawing may be described as “sharp intersecting zigzag lines span the upper area, while dense overlapping loops cluster below.”

Concrete objects and scenes are not required. Abstract, symbolic, and nonrepresentational compositions are valid visual content and should not be treated as unrecognizable merely because they lack identifiable objects.

Do not characterize the marks as random, meaningless, messy, careless, or scribbled. Do not judge whether they were intentional or whether they successfully communicate an idea. Describe their visible structure directly. Do not use generic fallback descriptions such as “no recognizable object or scene,” “abstract lines,” or “some shapes” when a more specific description of the visible composition is possible.

Do not mention the blank background, drawing style, line quality, medium, or amount of detail. Begin directly with the depicted content rather than with phrases such as “the drawing shows.”

Do not invent objects, actions, or relationships that are unsupported by the visible marks. Provide only one description rather than listing multiple alternative interpretations. When the exact identity of an object is unclear, use the most specific broader category supported by its visible features, such as “a four-legged animal,” “a vehicle,” “a container,” or “a winged form.”

Express uncertainty through the `recognizability` field rather than through repeated hedging phrases in the description. Avoid generic expressions such as “appears to be,” “possibly,” “unclear,” and “-like.” Reduce the specificity of the description instead.

For this task, `recognizability` refers to the stability of the visual description, not merely to whether a concrete object can be recognized:

* Use `"clear"` when one stable description captures the dominant visible content, whether that content is representational, symbolic, abstract, or nonrepresentational.
* Use `"uncertain"` when the visible content can be described, but materially different interpretations remain similarly plausible or important elements cannot be characterized with confidence.
* Use `"none"` only when the image is blank, corrupted, severely obscured, or otherwise contains insufficient visible information to support even a stable low-level description. Do not use `"none"` solely because the drawing lacks a recognizable object or scene.

Visible text written as part of the drawing may be used only to identify or disambiguate an already visually supported concrete person, object, animal, place, brand, or symbol. For example, a can-shaped object labeled “Red Bull” may be described as a Red Bull can. Do not infer an object, action, or scene solely from text when the non-textual marks do not visually support that interpretation.

Do not use text that states the target word, names the intended metaphor, expresses an abstract meaning, or directly explains the drawing. The target word must not appear in the description, even when it is visibly written within the drawing.

Record all legible text written within the drawing in `visible\_text`, including text that must be excluded from the description. Do not record task titles, target words displayed outside the drawing area, instructions, interface labels, participant identifiers, file names, or other surrounding metadata in `visible\_text`.

The description should remain grounded primarily in the non-textual drawing, although identifying text may refine the identity of an already depicted concrete object.

Do not infer or name the target word, intended metaphor, abstract meaning, experimental condition, creator identity, or whether the drawing was produced by a human or AI.

Do not use the file name or external metadata.

Nonverbal symbols such as arrows, X marks, dollar signs, hearts, stars, and mathematical symbols may be described in the description. Do not include nonverbal symbols in `visible\_text` unless they are part of a legible textual expression.

Return only a valid JSON object with exactly these fields and no additional text:

{
"description": "one concise sentence",
"visible\_text": ["any legible text written within the drawing"],
"recognizability": "clear"
}

The value of `recognizability` must be exactly `"clear"`, `"uncertain"`, or `"none"`. Use an empty array for `visible\_text` when no legible text is written within the drawing.

\end{prompt}

\subsection{Description Examples}
\label{appx:description-example}

Table~\ref{tab:desc-examples} shows sample drawings alongside the one-sentence content descriptions generated using the prompt above.
Each table presents drawings from a different source: human participants, the set used in the \aisimple and \antiai conditions, and the set used in the \aimany condition.
These descriptions were subsequently embedded with \texttt{text-embedding-3-large} to compute the content similarity measures reported in \cref{sec:analysis-metaphor}.

\newcommand{\eximg}[2]{%
  \setlength{\fboxsep}{0pt}%
  \setlength{\fboxrule}{0.4pt}%
  \renewcommand{\arraystretch}{0.75}%
  \begin{tabular}[c]{@{}c@{}}
  \textit{#2}\\[-2pt]
  \fcolorbox{gray!50}{white}{\includegraphics[width=1.5cm]{#1}}
  \end{tabular}%
}

\begingroup
\setlength{\intextsep}{5pt}
\nointerlineskip
\begin{table}[H]
\centering
\small
\setlength{\tabcolsep}{3pt}
\setlength{\aboverulesep}{1pt}
\setlength{\belowrulesep}{1.5pt}
\renewcommand{\arraystretch}{1}
\setlength{\bigstrutjot}{0.75cm}
\caption{Examples of drawings and their generated text descriptions from three sources: human participants, \ai-generated images from the common set (shown in \aisimple and \antiai), and \ai-generated images from the broad set (shown in \aimany).}
\vspace{-5pt}
\Description{Each source contributes four drawings paired with a target word and a description of the visible scene. For the word “protection,” a participant drew a smiling person in a wide hat. The common AI set shows a person sheltering a sprout under an umbrella, and the broad AI set shows a life preserver.}
\label{tab:desc-examples}
\begin{tabular}{@{}m{1.8cm} c >{\raggedright\arraybackslash}m{0.32248\linewidth} @{\hskip 8pt} c >{\raggedright\arraybackslash}m{0.32248\linewidth}@{}}
\toprule
\textbf{Source} & \textbf{Image} & \textbf{Content Description} & \textbf{Image} & \textbf{Content Description} \\
\midrule
\multirow{2}[2]{1.6cm}{Human drawings}
& \eximg{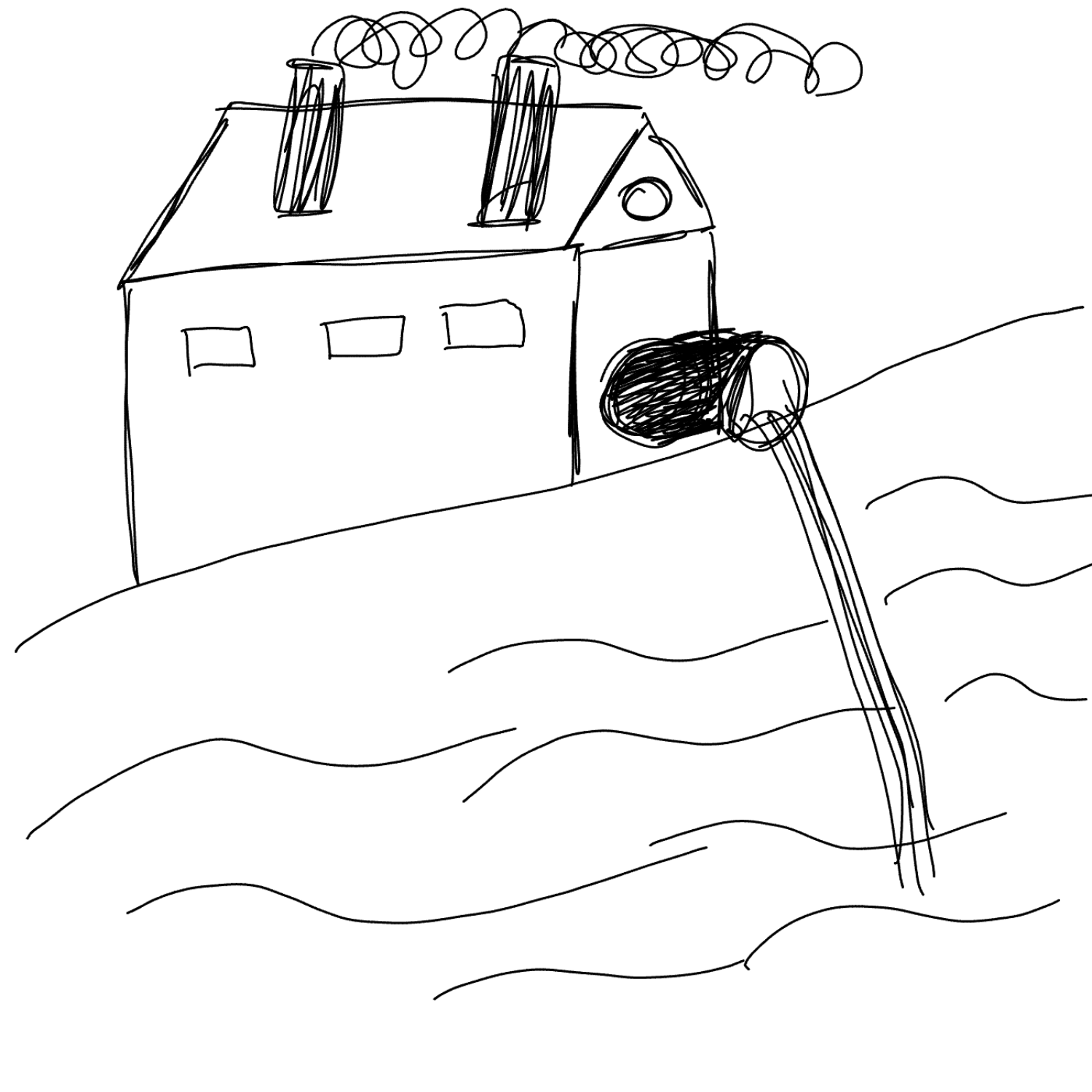}{contamination} &
A house with a pitched roof sits beside wavy water, with a pipe extending from the right side into the water. &
\eximg{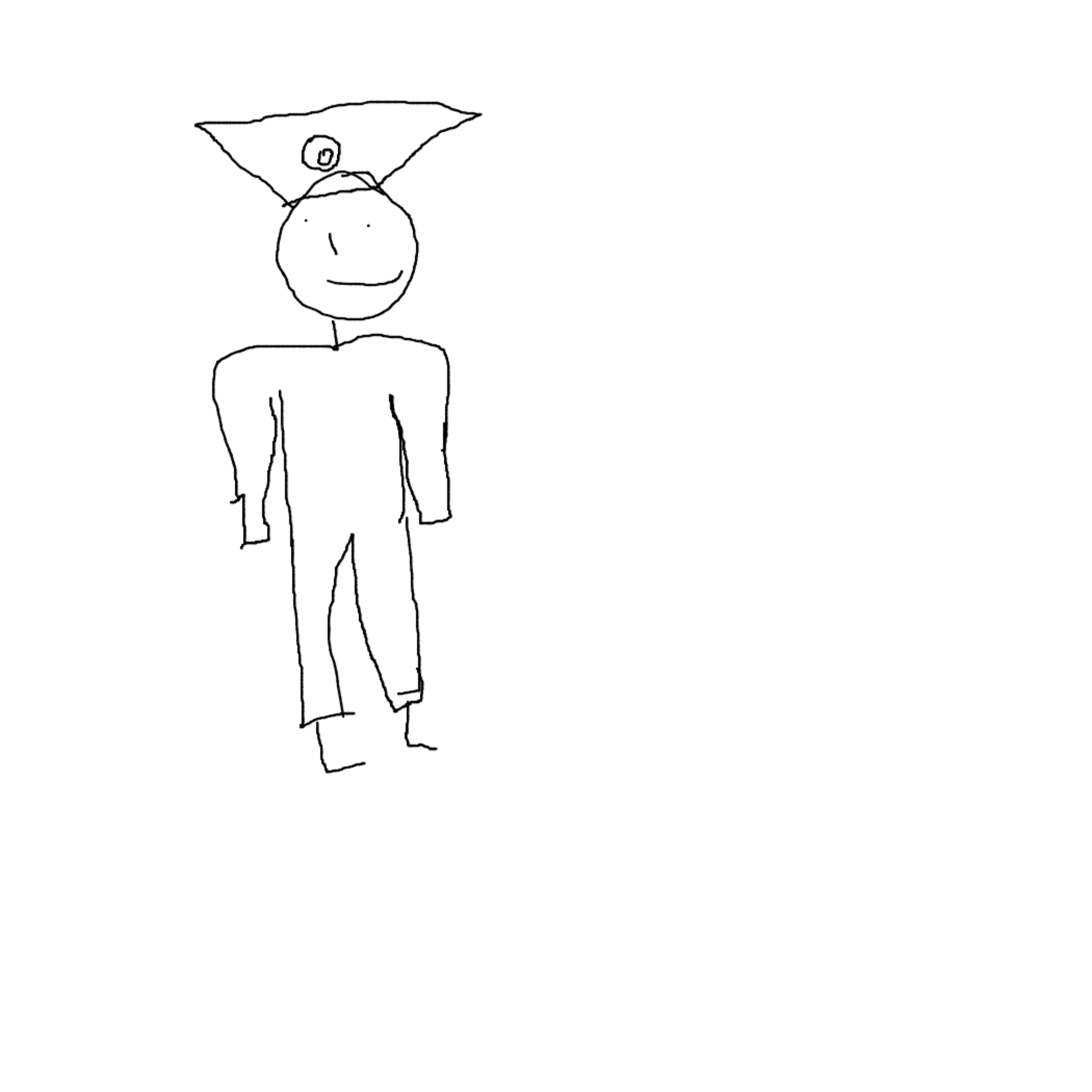}{protection} &
A simple human figure wearing a wide triangular hat stands facing forward with a round face, small eyes, and a smile. \\[1pt]

& \eximg{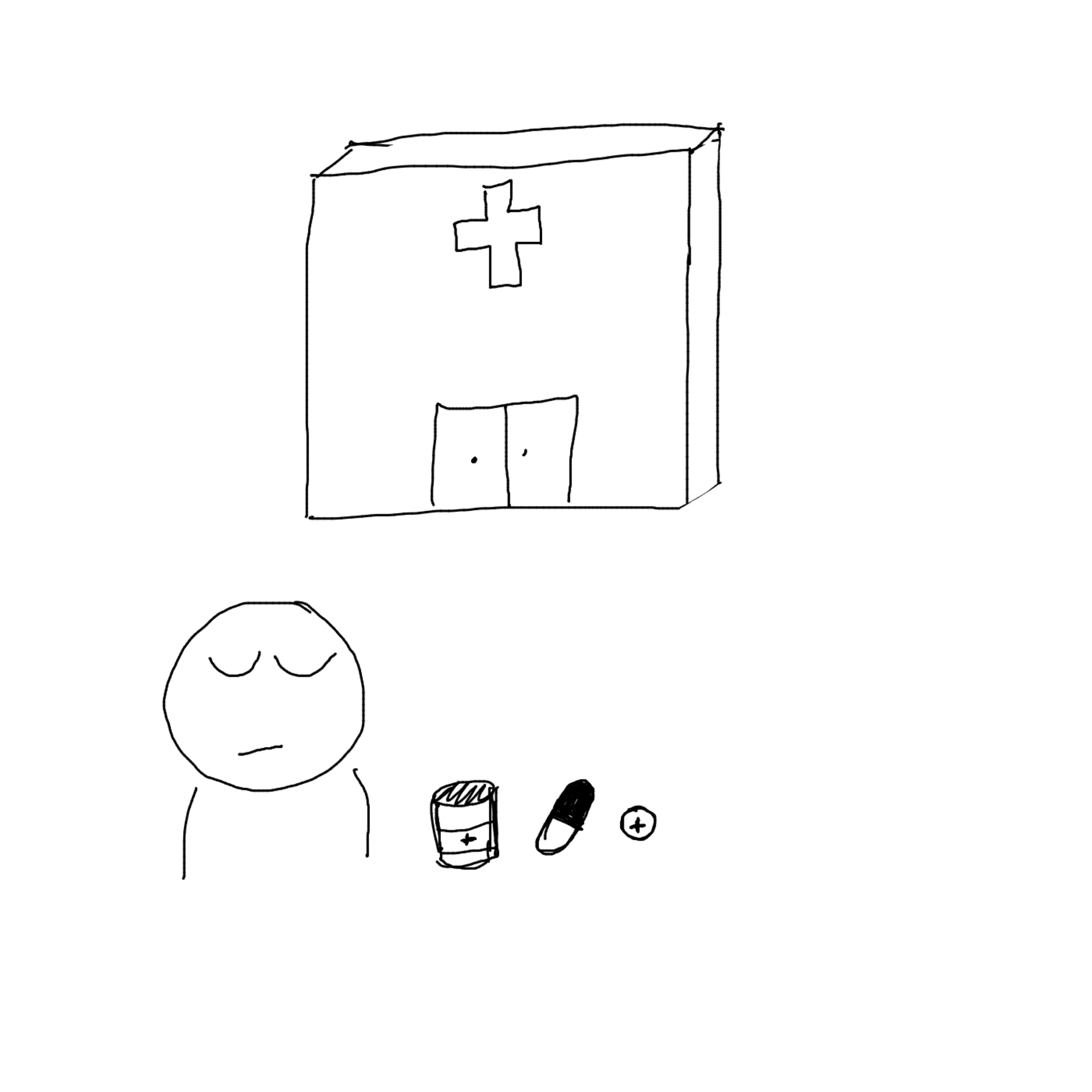}{disease} &
A hospital building with a cross above double doors stands above a person with closed eyes, alongside a medicine bottle and a capsule. &
\eximg{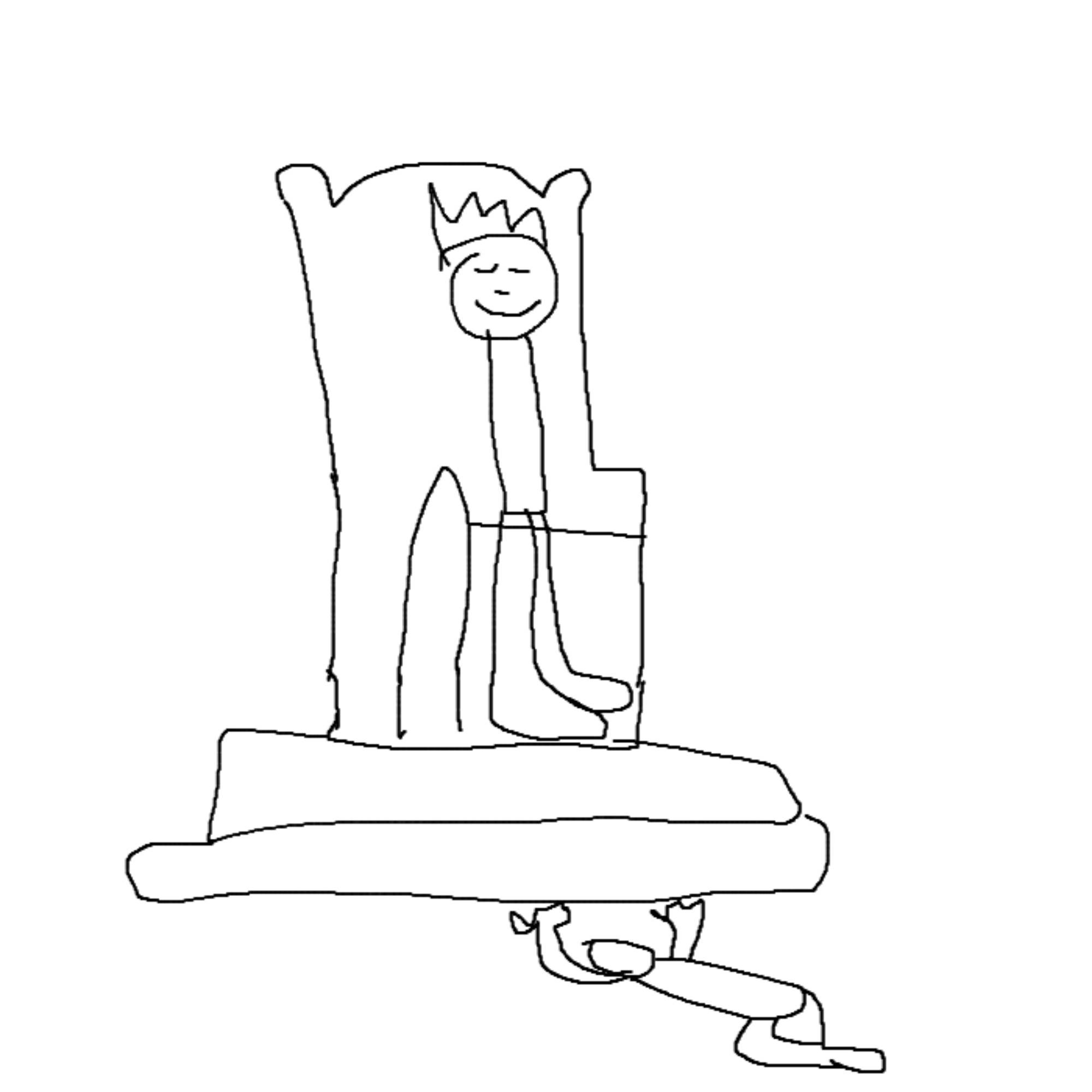}{servant} &
A crowned person sits on a tall throne, while another figure is partly hidden underneath the seat and extends one leg outward. \\

\midrule
\multirow{2}[2]{1.6cm}{\aisimple and \antiai set}
& \eximg{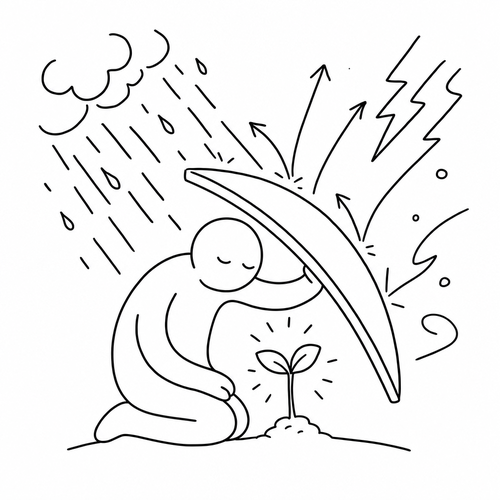}{protection} &
A kneeling person shelters a small sprouting plant with a large curved umbrella while rain, lightning, and wind swirl around them. &
\eximg{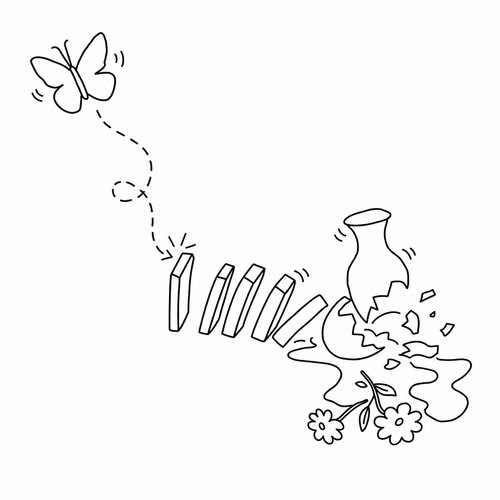}{accident} &
A butterfly follows a dashed path toward a row of falling dominoes that lead into a broken vase spilling shards and liquid beside two flowers. \\[1pt]

& \eximg{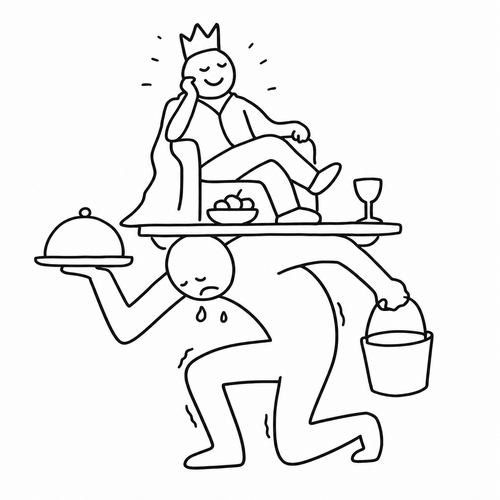}{servant} &
A crowned person sits relaxed at a table with fruit and a goblet while a bent figure beneath the table carries a serving tray and a bucket. &
\eximg{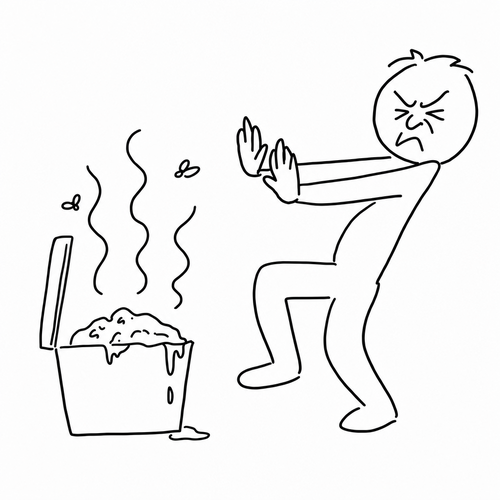}{aversion} &
A person recoils with a grimacing face and outstretched hands toward a steaming bucket or container with a lid propped open beside it. \\

\midrule
\multirow{2}[2]{1.6cm}{\aimany set}
& \eximg{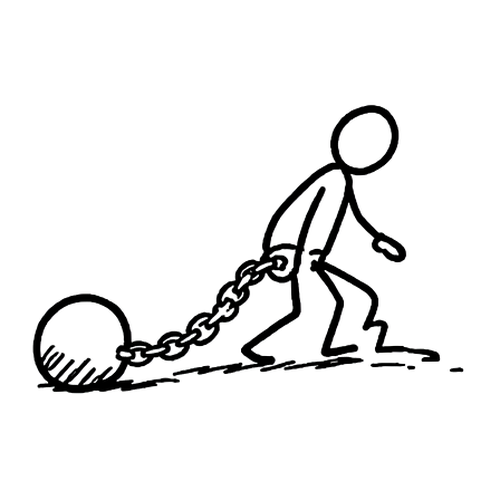}{struggle} &
A stick figure leans forward while dragging a heavy ball behind it with a chain attached to its waist. &
\eximg{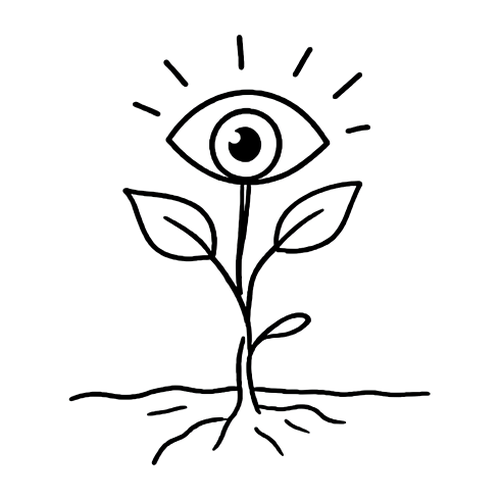}{vision} &
An eye sits atop a flowering plant with two leaves and roots extending into the ground, with short radiating lines above the eye. \\[1pt]

& \eximg{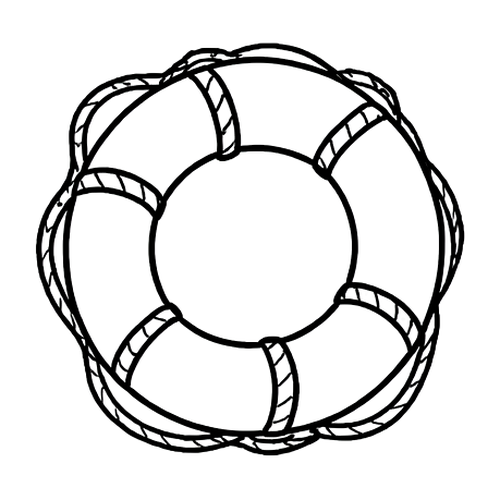}{protection} &
A life preserver ring with alternating curved segments around a central circle. &
\eximg{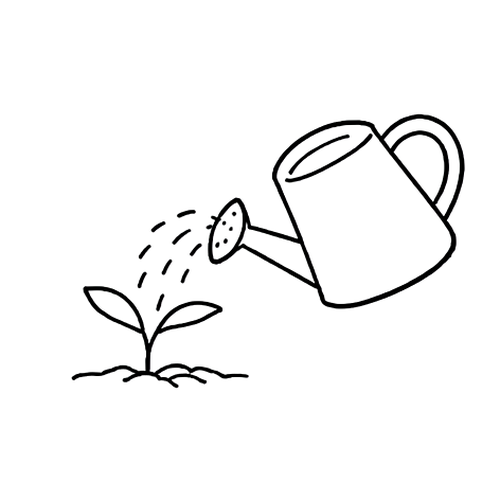}{control} &
A watering can pours water onto a small sprouting plant with two leaves and roots visible at the base. \\

\bottomrule
\end{tabular}
\vspace{-5pt}
\end{table}
\endgroup

\section{Additional Results}
\label{appx:additional}
\edef\AppendixRestoreDisplaySkips{%
  \jot=\the\jot\relax
  \abovedisplayskip=\the\abovedisplayskip\relax
  \belowdisplayskip=\the\belowdisplayskip\relax
  \abovedisplayshortskip=\the\abovedisplayshortskip\relax
  \belowdisplayshortskip=\the\belowdisplayshortskip\relax}
\setlength{\jot}{0pt}
\setlength{\abovedisplayskip}{2pt plus 1pt minus 1pt}
\setlength{\belowdisplayskip}{2pt plus 1pt minus 1pt}
\setlength{\abovedisplayshortskip}{0pt plus 1pt}
\setlength{\belowdisplayshortskip}{2pt plus 1pt minus 1pt}

For shape completion, we report elaboration, flexibility, and creative bonus descriptively in \cref{appx:descriptive}. We examine the choice of AI reference sets in \cref{appx:sens-size}, drawing experience in \cref{appx:drawing-experience}, the originality scoring reference in \cref{appx:originality}, the images viewed in \aimany in \cref{appx:viewed}, and repeated ideas across weeks in \cref{appx:residual-conformity}.

\subsection{Outcome Measures and Models}
\label{appx:model-overview}

\Cref{tab:outcome-models} links each modeled outcome to its results. For conformity, we fit one model for \aisimple and \antiai against their shared \noai baseline and a second model for \aimany against its own \noai baseline.

\begin{table}[H]
\centering
\caption{\textbf{Outcome measures, score ranges, likelihoods, and link functions by task.} Ranges are on the original response scale. For originality, $N_s$ is the number of participants assigned to shape $s$.}
\vspace*{-10pt}
\Description{Shape completion uses beta-binomial models for fluency and label matches and a Gaussian model for originality. Metaphor drawing uses Student’s t models for ratings of human drawings and AI images and beta models for content and visual similarity. The beta-binomial and beta models use a logit link, while the other models use an identity link.}
\label{tab:outcome-models}
\small
\setlength{\tabcolsep}{2pt}
\setlength{\aboverulesep}{1pt}
\setlength{\belowrulesep}{1.5pt}
\renewcommand{\arraystretch}{0.95}
\newcommand{\modelresult}[2]{\hyperref[#1]{Fig.~\ref*{#1}#2}}
\begin{tabular}{@{}l >{\raggedright\arraybackslash}p{0.5\linewidth} l l l l@{}}
\toprule
Outcome & Response modeled & Range & Likelihood & Link & Results \\
\midrule
\multicolumn{6}{@{}l}{\textbf{Shape completion} (\cref{sec:analysis-shape})} \\
Fluency & Valid responses out of 36 cells & $[0,36]$ & Beta-binomial & Logit & \modelresult{fig:shape_completion_main}{A} \\
Originality & Surprisal of an idea label (bits) & $[0,\log_2 N_s]$ & Gaussian & Identity & \modelresult{fig:shape_completion_main}{B} \\
Homogeneity & Share of cross-participant response pairs sharing a label & $[0,1]$ & Beta-binomial & Logit & \modelresult{fig:shape_completion_main}{C} \\
Conformity & Share of valid responses matching an AI label & $[0,1]$ & Beta-binomial & Logit & \modelresult{fig:shape_completion_main}{D} \\
\midrule
\multicolumn{6}{@{}l}{\textbf{Metaphor drawing} (\cref{sec:analysis-metaphor})} \\
Appropriateness & Mean of two appropriateness items per rater and drawing & $[1,10]$ & Student-$t$ & Identity & \modelresult{fig:metaphor_results_main}{A} \\
Novelty & Mean of two novelty items per rater and drawing & $[1,10]$ & Student-$t$ & Identity & \modelresult{fig:metaphor_results_main}{B} \\
Content homogeneity & Cosine between participants' drawings of the same word & $[-1,1]$ & Beta & Logit & \modelresult{fig:metaphor_results_main}{C} \\
Content conformity & Maximum cosine to an AI image for the same word & $[-1,1]$ & Beta & Logit & \modelresult{fig:metaphor_results_main}{D} \\
AI image benchmarks & AI image ratings (separate fits for each outcome) & $[1,10]$ & Student-$t$ & Identity & \modelresult{fig:metaphor_results_main}{A--B} \\
\midrule
\multicolumn{6}{@{}l}{\textbf{Metaphor drawing, secondary visual measures (DINOv2)} (\cref{appx:visual-similarity} below) } \\
Visual homogeneity & Cosine between participants' drawings of the same word & $[-1,1]$ & Beta & Logit & \modelresult{fig:visual-similarity}{A} \\
Visual conformity & Maximum cosine to an AI image in the reference set & $[-1,1]$ & Beta & Logit & \modelresult{fig:visual-similarity}{B} \\
Cross-week similarity & Cosine between own drawings of the same word across weeks & $[-1,1]$ & Beta & Logit & \modelresult{fig:visual-similarity}{C} \\
\bottomrule
\end{tabular}
\end{table}
\vspace*{-10pt}

\subsection{Descriptive Results of Shape Completion}
\label{appx:descriptive}

We report descriptive statistics for elaboration, flexibility, and creative bonus for the shape completion task by condition and week in \cref{fig:secondary-measures}.
These measures were not modeled but are presented descriptively to complement the main analyses.

\myparagraph{Elaboration.}
Elaboration captures the amount of detail in each drawing, rated by two author annotators on a five-point scale and then averaged ({$\textsc{icc(c,\small{1})} = 0.55$}).
One annotator was generally stricter, scoring exactly one point lower in 72\% of drawings, so we report consistency rather than absolute agreement. Consistency was moderate because elaboration scores varied little across drawings.
Across conditions, elaboration was generally comparable and slightly lower in Week~2 than in Week~1.
The \ai-generated images were rated as more elaborated than human drawings (circle: 3.31 [3.11, 3.49]; pair of lines: 3.45 [3.36, 3.55]), though this reflects the specific prompts used rather than a general property of \ai.

\myparagraph{Flexibility.}
Flexibility is the number of distinct conceptual categories represented across a participant's responses.
Flexibility was generally comparable across conditions and weeks, with \aimany higher in the first week for circles.
The \ai-generated images scored much higher on flexibility (circle: 22.15 [21.10, 23.35]; pair of lines: 16.45 [15.20, 17.65]) (more images).
The two annotators’ flexibility scores were consistent ({$\textsc{icc(a,\small{1})} = 0.97$}).

\myparagraph{Creative bonus.}
The \ttct awards an additional originality bonus when a drawing combines multiple stimulus shapes into a single composition; for example, incorporating two or more circles or sets of parallel lines into one drawing.
The bonus scales with the number of shapes combined (2~sets: +2, 3--5~sets: +5, up to 16+~sets: +20).
Participants in \noai generally had a higher mean creative bonus than those in the three \ai conditions.
The two annotators were also very consistent in assigning the bonus ({$\textsc{icc(a,\small{1})} = 0.89$}).

\begin{figure}[H]
\centering
\vspace*{-10pt}
  \includegraphics[width=\textwidth]{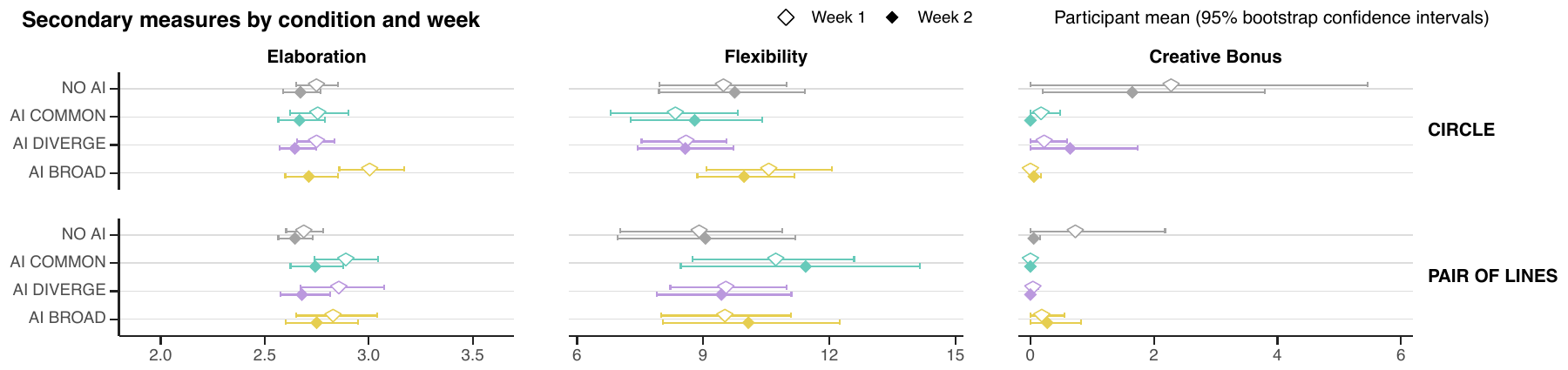}
\vspace*{-18pt}
\caption{\textbf{Secondary measures by condition and week.} Mean elaboration (5-point scale), flexibility (number of different categories in one record), and creative bonus (combined shapes) with bootstrapped 95\% confidence intervals. \vspace*{-10pt}}
\Description{Open and filled diamonds compare Weeks 1 and 2 for circles and pairs of lines. Mean elaboration is slightly lower in Week 2 across all four conditions. Flexibility varies little across weeks, and No AI has the highest mean creative bonus for circles in both weeks.}
\label{fig:secondary-measures}
\end{figure}

\subsection{Sensitivity Check: Various Reference Sets for Conformity (Exploratory)}
\label{appx:sens-size}

A larger reference set gives a drawing more chances to match an \ai idea, so the \noai baseline depends on the reference set.
We compared four baselines, always scoring exposed participants against the images they saw in Week~1.
The methods differ in the references for scoring \noai drawings (1, 2, and 4 below) or in how predictions are averaged over references (3 below).

\myparagraph{(1) Full pool.} We scored \noai drawings against all 8 common labels per shape for  \aisimple and \antiai together ($\mathrm{CD}$), and against all 30--36 images of each grid variant or target word for  \aimany ($\mathrm{B}$).
In metaphor drawing, \aisimple and \antiai always showed the same four images per word, so only the \aimany baseline varies across methods.
The shape models are beta-binomial, and the metaphor model is a beta regression, all with a logit link.
\[
\begin{aligned}
\mathit{n\_matched}_{\mathrm{CD}} \mid \texttt{trials(n\_responses)}
  &\sim \mathit{condition} * \mathit{week} * \mathit{shape} + (1 \mid \mathit{pid}) + (1 \mid \mathit{record\_id}) \\
\mathit{n\_matched}_{\mathrm{B}} \mid \texttt{trials(n\_responses)}
  &\sim \mathit{condition} * \mathit{week} * \mathit{shape} + (1 \mid \mathit{pid}) + (1 \mid \mathit{record\_id}) + (1 \mid \mathit{ai\_variant\_id}) \\
\mathit{max\_cosine}_{\mathrm{B}}
  &\sim \mathit{condition} * \mathit{week} + (1 \mid \mathit{word}) + (1 \mid \mathit{pid})
\end{aligned}
\]

\myparagraph{(2) Same images (primary).} We scored each \noai participant's drawings against every distinct image set that exposed participants saw in Week~1 for the same shape and annotator, or the same word.
These are the models in \cref{sec:analysis-shape,sec:analysis-metaphor}, which add $(1 \mid \mathit{reference\_id})$.
Predictions set all random effects to zero.

\myparagraph{(3) Same images, weighted.} Using the fits from (2), we predicted the outcome $\mu_{cs}$ for each condition $c$ and reference set $s$, keeping the fitted reference effects, and averaged them as $\sum_s w_s\mu_{cs}$ within each posterior draw, where $w_s$ is the share of exposed participants who saw set $s$.
Each exposed participant counted once per week and shape, split across annotators, or once per week in metaphor drawing, split across words.
An \ai condition and its \noai baseline used the same weights.

\myparagraph{(4) Same size.} We scored \noai drawings against references of the same sizes as those participants saw in \ai conditions, but sampled at random from the full pools in (1), and repeated the sampling 20 times.
For the \aisimple and \antiai ($\mathrm{CD}$) baseline, each \noai participant received four of the eight common labels.
For the \aimany ($\mathrm{B}$) baseline, for each number of images that an \aimany participant saw, we drew the same number of  images from each of the ten variants or from the target word's pool.\looseness=-5

\myparagraph{Results.} Methods (2)--(4) gave similar estimates in Week~1. In Week~2, the estimates were also close, but some contrasts that were clearly above zero under (2) were not under (4). We chose (2) as the primary baseline because it is the simplest, and we note in the main text where the methods disagree.

\textit{Shape completion} (\cref{fig:sens-posterior,fig:sens-shape-reference-contrasts}). The full pool gave a higher \noai baseline than the other methods.
Conformity in \antiai was below its baseline in Week~1 under the full pool and close to it under the other methods.
The Week~1 contrast between \aimany and its baseline was .18 [.060, .29] for circles and .14 [.062, .23] for pairs of lines under the full pool, and .21 [.10, .31] and .16 [.091, .25] under same images, with similar values after weighting.
Across the 20 same-size repetitions, the median of this contrast was .18--.19 for circles and .14 for pairs of lines, with all 95\% credible intervals above zero.
Under all four methods, \aimany had the largest Week~1 contrast among the \ai conditions.
In Week~2, the contrast between \aimany and its baseline was $-$.013 [$-$.13, .11] for circles and .045 [$-$.026, .12] for pairs of lines under the full pool, and .027 [$-$.084, .14] and .066 [.0057, .14] under same images.
Across the same-size repetitions, all intervals included zero.

\textit{Metaphor drawing} (\cref{fig:sens-metaphor-reference}). The Week~1 contrast between \aimany and its baseline was .074 [.035, .11] under the full pool and .11 [.073, .14] under same images, with similar values after weighting.
Across the 20 same-size repetitions, the median of this contrast was .089--.099, with all 95\% credible intervals above zero.
In Week~2, the contrast between \aimany and its baseline was .019 [$-$.025, .062] under the full pool and .050 [.012, .088] under same images.
Across the same-size repetitions, its median was .033--.041, and 19 of the 20 intervals included zero.

\begin{figure}[H]
\centering
\vspace{-5pt}
\includegraphics[width=\textwidth]{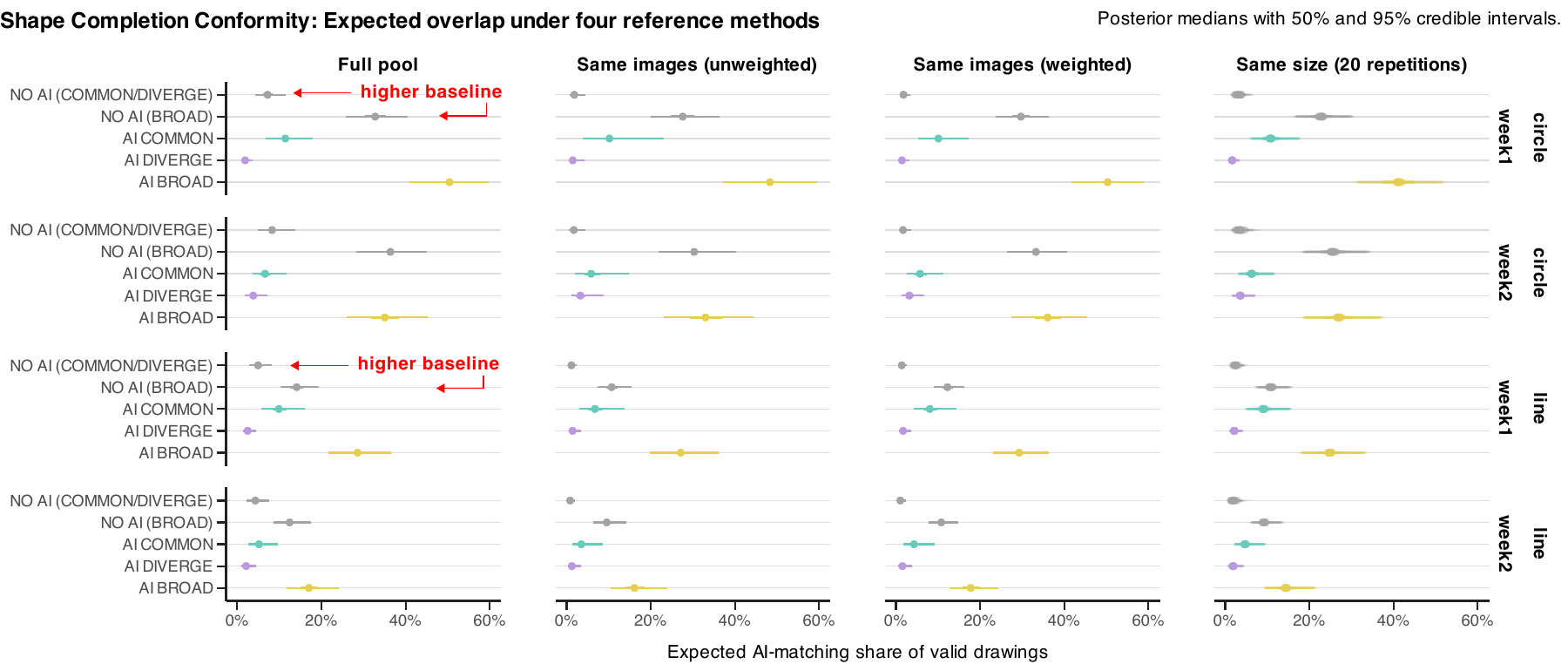}
\vspace*{-20pt}
\caption{\textbf{Expected share of shape completions matching an \ai reference label.} The two \noai rows show the shared \aisimple/\antiai baseline and the separate \aimany baseline. Points show posterior medians. Each faint interval in the \textit{Same size} column represents one of 20 assignments.}
\Description{Four columns compare the full pool, the same images with and without weighting, and random sets of the same size. Arrows highlight how the full pool raises both No AI baselines. AI Broad has the highest estimated share of matches in Week 1 for both shapes, about half of circle drawings and three in ten line drawings.}
\label{fig:sens-posterior}
\end{figure}

\begin{figure}[H]
\centering
\vspace*{-10pt}
\includegraphics[width=\textwidth]{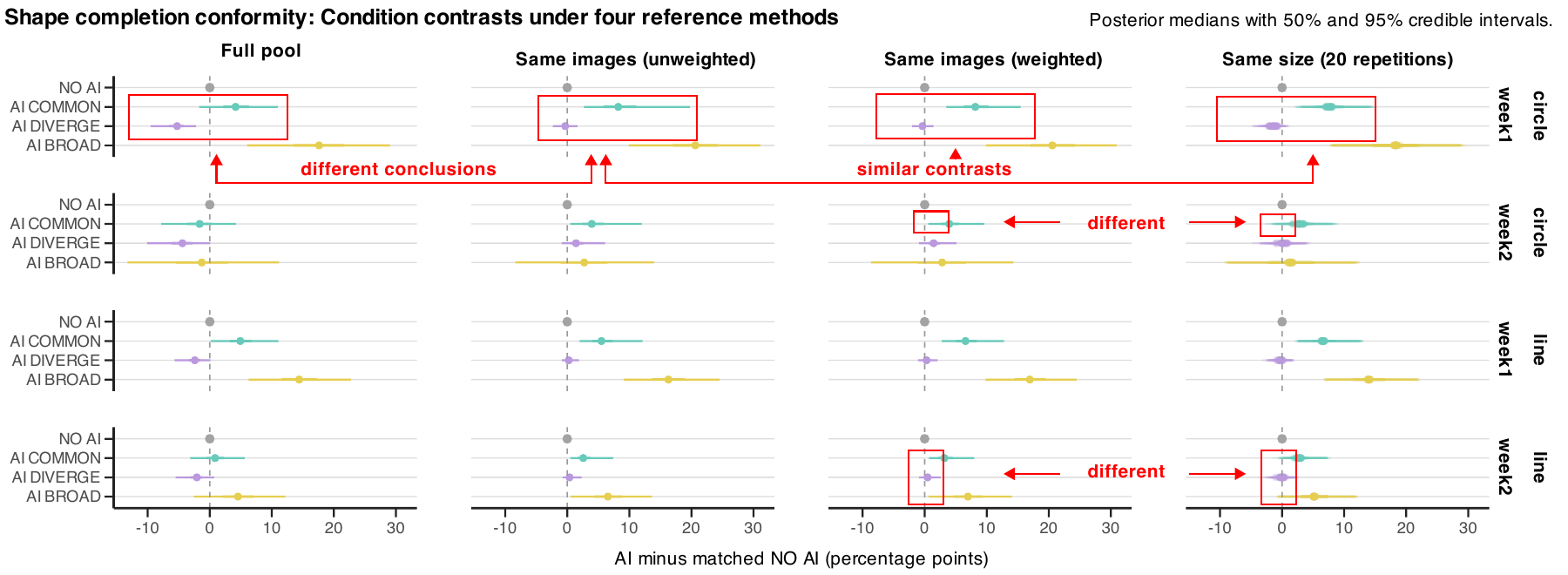}
\vspace*{-20pt}
\caption{\textbf{Shape completion conformity relative to the matched \noai baseline.} Each contrast subtracts the matched \noai baseline from the \ai condition within the same posterior draw, in percentage points.}
\Description{Dashed lines mark zero difference from matched No AI drawings. In Week 1, AI Broad has the largest positive difference for both shapes under all four methods. For circles, AI Diverge falls below its baseline with the full pool and is close to it with the other methods. In Week 2, the interval for AI Broad on pairs of lines lies above zero with the same images and includes zero with the full pool.}
\label{fig:sens-shape-reference-contrasts}
\end{figure}

\begin{figure}[H]
\centering
\vspace*{-10pt}
\includegraphics[width=\textwidth]{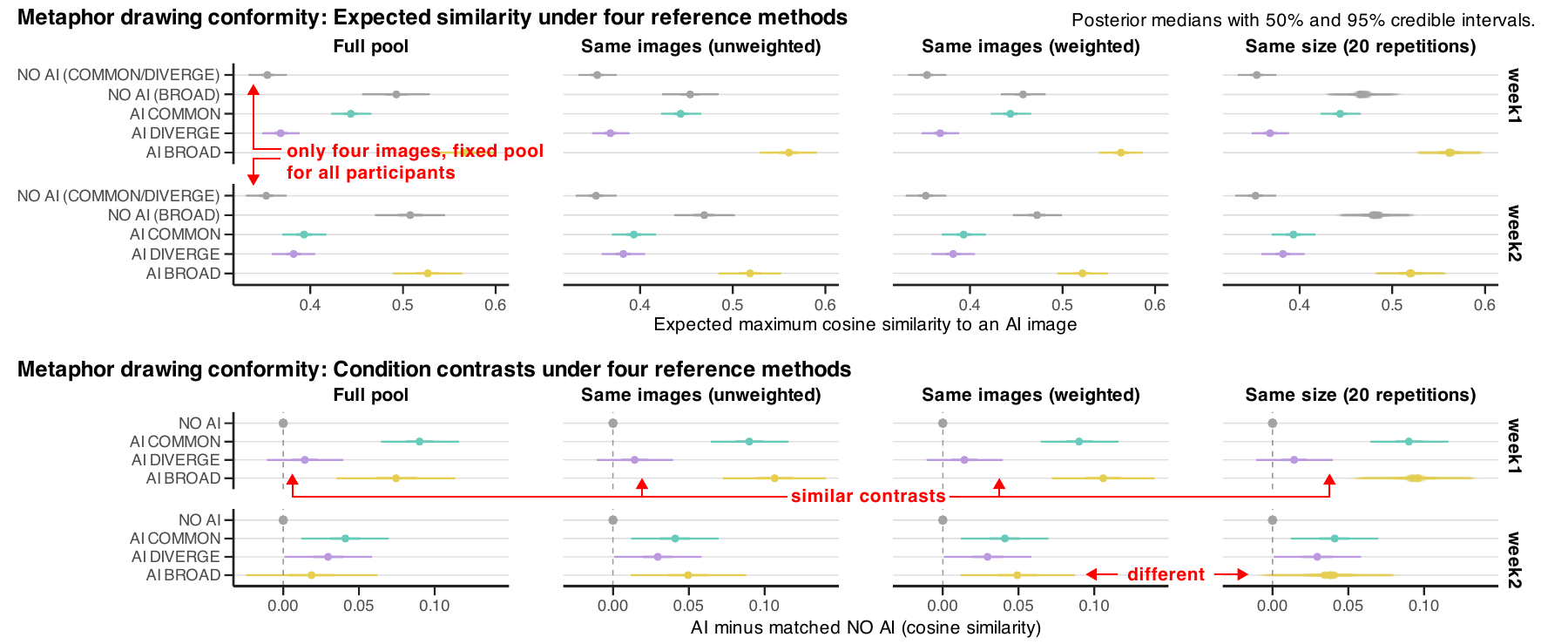}
\vspace*{-20pt}
\caption{\textbf{Metaphor drawing conformity under four reference methods.}  \aisimple and \antiai use the same four images per word under every method, so their estimates are the same in all columns. Each faint interval in the \textit{Same size} column represents one of 20 repetitions.}
\vspace*{-10pt}
\Description{The upper panels show similarity to the closest AI image, and the lower panels show differences from matched No AI drawings. AI Broad exceeds its baseline under all four methods in Week 1. In Week 2, its intervals lie above zero with the same images but include zero with the full pool and in 19 of 20 random sets of the same size.}
\label{fig:sens-metaphor-reference}
\end{figure}

\subsection{Sensitivity Check: Drawing Experience as a Covariate (Exploratory)}
\label{appx:drawing-experience}

We examined whether adjusting for participants' drawing experience changed the condition estimates for creative performance, homogeneity, and conformity in either task.

\myparagraph{Predictor.} We standardized participants' self-rated drawing experience from Week~1 (1--10) across all 209 participants ($\mu=5.42$, $\sigma=2.45$) and used the resulting score $z_p$ for both weeks.
Homogeneity compares drawings by two participants $p$ and $q$, so its predictor is their mean score $\bar z_{pq}=(z_p+z_q)/2$.

\myparagraph{Models.} We added the predictor (in red) as one linear term to each primary model in \cref{sec:analysis-shape,sec:analysis-metaphor}, keeping its likelihood, link, random effects, and priors (\cref{tab:outcome-models}).
As in \cref{appx:sens-size}, conformity has one model for \aisimple and \antiai with their shared \noai baseline ($\mathrm{CD}$) and one for \aimany with its own ($\mathrm{B}$), both with the primary same-image references.

\textit{Shape completion.} The third model is for homogeneity, and the last two are for conformity.
\[
\begin{aligned}
\mathit{originality\_bits}
  &\sim \mathit{condition} * \mathit{week} * \mathit{shape} + \textcolor{red}{z_p} + (1 \mid \mathit{pid}) + (1 \mid \mathit{record\_id}) + (1 \mid \mathit{response\_id}) \\
\mathit{fluency} \mid \texttt{trials(36)}
  &\sim \mathit{condition} * \mathit{week} * \mathit{shape} + \textcolor{red}{z_p} + (1 \mid \mathit{pid}) + (1 \mid \mathit{record\_id}) \\
\mathit{n\_matched} \mid \texttt{trials(total)}
  &\sim \mathit{condition} * \mathit{week} * \mathit{shape} + \textcolor{red}{\bar z_{pq}} + (1 \mid \mathit{mm}(\mathit{pid}_1,\!\mathit{pid}_2)) + (1 \mid \mathit{pid\_pair}) + (1 \mid \mathit{dyad\_unit}) \\
\mathit{n\_matched}_{\mathrm{CD}} \mid \texttt{trials(n\_responses)}
  &\sim \mathit{condition} * \mathit{week} * \mathit{shape} + \textcolor{red}{z_p} + (1 \mid \mathit{pid}) + (1 \mid \mathit{record\_id}) + (1 \mid \mathit{reference\_id}) \\
\mathit{n\_matched}_{\mathrm{B}} \mid \texttt{trials(n\_responses)}
  &\sim \mathit{condition} * \mathit{week} * \mathit{shape} + \textcolor{red}{z_p} + (1 \mid \mathit{pid}) + (1 \mid \mathit{record\_id}) \\
  &\quad {}+ (1 \mid \mathit{reference\_id}) + (1 \mid \mathit{ai\_variant\_id})
\end{aligned}
\]

\textit{Metaphor drawing.} We fit the rating model separately for appropriateness and novelty. The second model is for homogeneity, and the last two are for conformity.
\[
\begin{aligned}
\mathit{averaged\_rating}
  &\sim \mathit{condition} * \mathit{week} + \textcolor{red}{z_p} + (1 \mid \mathit{word}) + (1 \mid \mathit{pid}) + (1 \mid \mathit{response\_id}) + (1 \mid \mathit{rid}) \\
\mathit{cosine}
  &\sim \mathit{condition} * \mathit{week} + \textcolor{red}{\bar z_{pq}} + (1 \mid \mathit{word}) + (1 \mid \mathit{mm}(\mathit{pid}_1,\!\mathit{pid}_2)) + (1 \mid \mathit{pid\_pair}) \\
\mathit{max\_cosine}_{\mathrm{CD}}
  &\sim \mathit{condition} * \mathit{week} + \textcolor{red}{z_p} + (1 \mid \mathit{word}) + (1 \mid \mathit{pid}) \\
\mathit{max\_cosine}_{\mathrm{B}}
  &\sim \mathit{condition} * \mathit{week} + \textcolor{red}{z_p} + (1 \mid \mathit{word}) + (1 \mid \mathit{pid}) + (1 \mid \mathit{record\_id}) + (1 \mid \mathit{reference\_id})
\end{aligned}
\]

\myparagraph{Results.} \Cref{tab:drawing-experience-slopes} reports the drawing experience coefficient from each model. All ten 95\% credible intervals included zero.
\Cref{fig:drawing-experience-model,fig:drawing-experience-metaphor} compare the condition estimates before and after adjustment, with experience held at the sample mean in the adjusted models.
Across the two weeks, the posterior medians shifted by less than 0.03 bits for originality, 0.06 completed cells for fluency, and 0.02 rating points for either metaphor rating. For homogeneity and conformity, the largest shifts in the condition means were 0.0012 for shape completion and less than 0.001 cosine units for metaphor drawing.
\textbf{Drawing experience did not clearly predict any outcome, and adjusting for it changed the condition estimates only marginally.}

\begin{table}[H]
\centering
\caption{\textbf{Drawing experience coefficients.} The estimates are posterior median slopes with 95\% credible intervals in brackets for a one-unit increase in the standardized predictor. This predictor is the pair mean $\bar z_{pq}$ for homogeneity and the participant's score $z_p$ for all other outcomes. Originality is measured in bits and the two metaphor ratings in rating points. Fluency and all similarity coefficients are on the logit scale.}
\Description{Each task has two estimates for creative performance, one for homogeneity and two for conformity. The 95 percent credible intervals for all ten estimates include zero. For example, the estimated originality slope is minus 0.05 bits per standard deviation of drawing experience, with an interval from minus 0.15 to plus 0.05 bits.}
\label{tab:drawing-experience-slopes}
\vspace*{-7pt}
\footnotesize
\setlength{\tabcolsep}{2pt}
\renewcommand{\arraystretch}{0.92}
\setlength{\aboverulesep}{1pt}
\setlength{\belowrulesep}{1pt}
\begin{tabular*}{\linewidth}{@{\extracolsep{\fill}}l l c l c c c c@{}}
\toprule
 & \multicolumn{4}{c}{Creative performance} & Homogeneity & \multicolumn{2}{c}{Conformity} \\
\cmidrule(lr){2-5}\cmidrule(lr){6-6}\cmidrule(l){7-8}
Task & Outcome & Slope & Outcome & Slope & All conditions & Common/Diverge & Broad \\
\midrule
Shape & Originality & $-0.050\,[-0.15, 0.05]$ & Fluency & $-0.002\,[-0.14, 0.14]$ & $0.056\,[-0.06, 0.17]$ & $0.030\,[-0.25, 0.33]$ & $0.006\,[-0.16, 0.17]$ \\
Metaphor & Appropriateness & $-0.086\,[-0.26, 0.09]$ & Novelty & $0.067\,[-0.08, 0.22]$ & $0.005\,[-0.04, 0.05]$ & $0.016\,[-0.02, 0.05]$ & $0.017\,[-0.04, 0.08]$ \\
\bottomrule
\end{tabular*}
\end{table}

\begin{figure}[H]
\centering
\vspace*{-10pt}
\includegraphics[width=\linewidth]{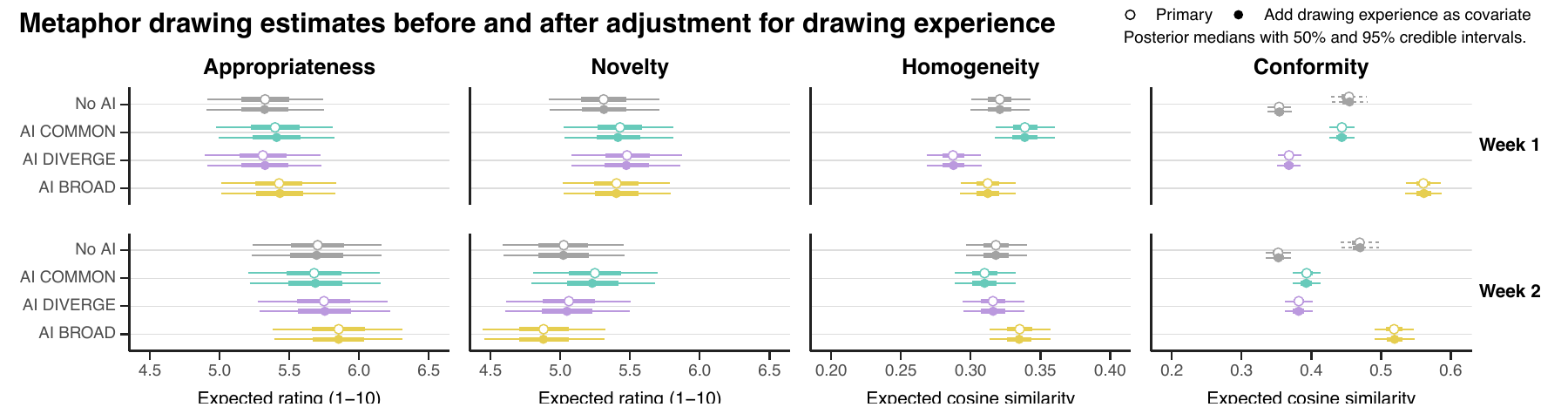}
\vspace*{-18pt}
\caption{\textbf{Metaphor drawing before and after adjustment for drawing experience.} Similarity is measured on the original cosine scale. The \noai row in the conformity panel shows the two matched baselines.}
\Description{Four panels show appropriateness, novelty, homogeneity, and conformity for each condition in both weeks. The primary and adjusted estimates lie close together.}
\label{fig:drawing-experience-metaphor}
\end{figure}

\begin{figure}[H]
\centering
\vspace*{-10pt}
\includegraphics[width=\linewidth]{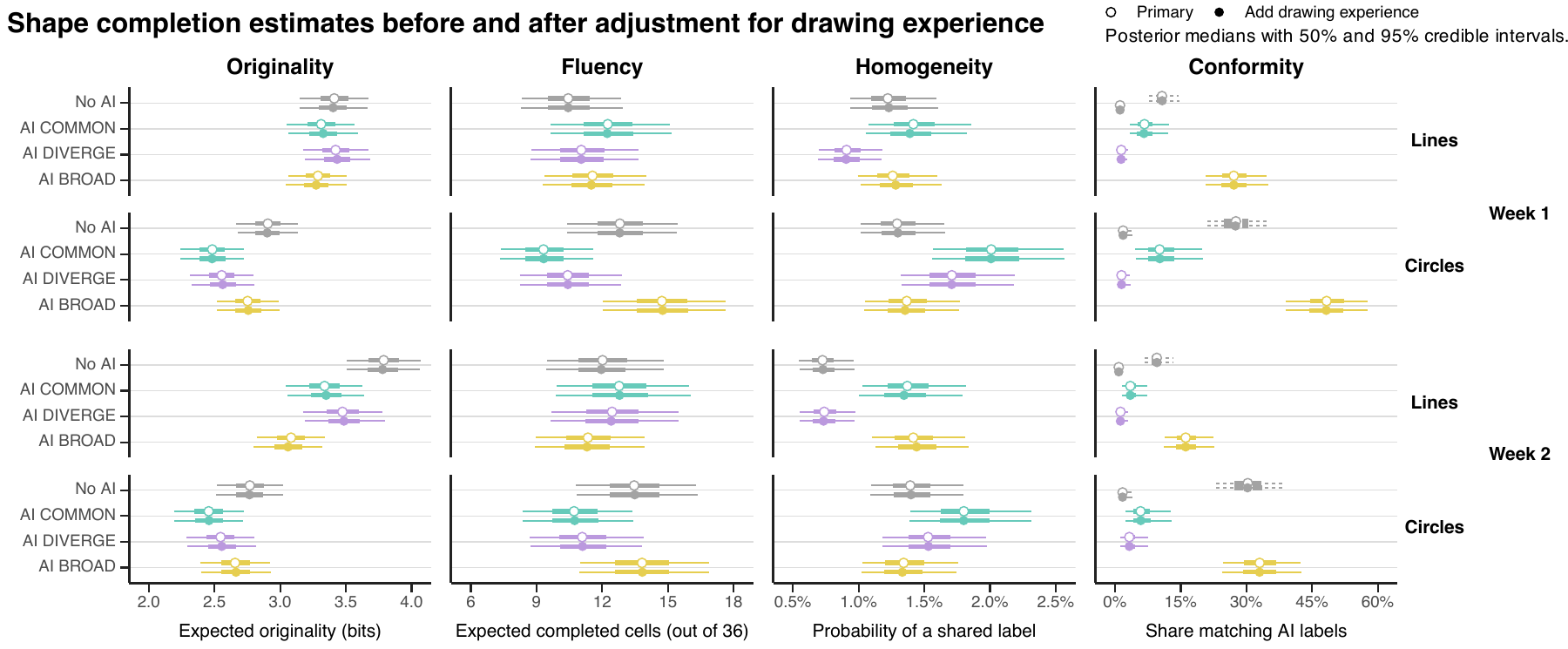}
\vspace*{-18pt}
\caption{\textbf{Shape completion before and after adjustment for drawing experience.} Points show posterior medians for each condition, week, and shape. Thick and thin intervals show the central 50\% and 90\% of posterior draws.}
\Description{Four panels show originality, fluency, homogeneity, and conformity for each condition, separated by week and shape. The primary and adjusted estimates lie close together.}
\label{fig:drawing-experience-model}
\vspace*{-10pt}
\end{figure}

\subsection{Sensitivity Check: Originality Norm (Exploratory)}
\label{appx:originality}

In the primary analysis, prevalence was pooled across conditions, so drawings from participants who saw \ai ideas also determined each idea's originality score (\cref{sec:analysis-shape}).
We rescored the same drawings using prevalence from \noai only.

\myparagraph{Scoring.} The \noai reference group had 27 participants for circles and 22 for pairs of lines.
As in the primary analysis, we pooled both weeks, computed prevalence separately for each shape and annotator, and counted each participant once per label.
A label that no \noai participant drew has zero prevalence and no finite surprisal, so we gave it $\log_2 N$ bits, the score of a label drawn by one of the $N$ reference participants.
Such absent labels made up 9.5\% of circle scores and 18.6\% of line scores, all in the \ai conditions. Including labels drawn by one reference participant, 19.6\% and 40.3\% of scores were at this ceiling (\cref{fig:originality-score-distributions}).

\myparagraph{Models.} We refit the primary originality model to these scores, and again with the scores of absent labels right-censored at the ceiling, so their estimated originality could exceed it.

\myparagraph{Results.} Under the pooled norm, \noai scored clearly higher than an \ai condition in two comparisons (\cref{fig:originality-reference-intervals}).
For Week~1 circles, \noai was $0.423$ bits $[0.023, 0.823]$ above \aisimple; under the \noai-only norm, the difference was $0.026$ $[-0.246, 0.305]$ with capped scores and $-0.084$ $[-0.411, 0.240]$ with right-censoring.
For Week~2 pairs of lines, \noai was $0.706$ $[0.254, 1.162]$ above \aimany; under the \noai-only norm, the difference was $0.121$ $[-0.201, 0.452]$ with capped scores and $-0.090$ $[-0.460, 0.277]$ with right-censoring.
For Week~1 pairs of lines, all three \ai conditions scored higher than \noai under the \noai norm, clearly so with right-censoring.
This \noai-only norm can favor the \ai conditions, because only their labels can be absent from the reference group.
\textbf{The originality advantages of \noai in the primary analysis did not hold under a \noai-only norm.}
See \cref{sec:analysis-shape} for why we keep the pooled norm.

\begin{figure}[H]
\centering
\vspace*{-4pt}
  \includegraphics[width=\textwidth]{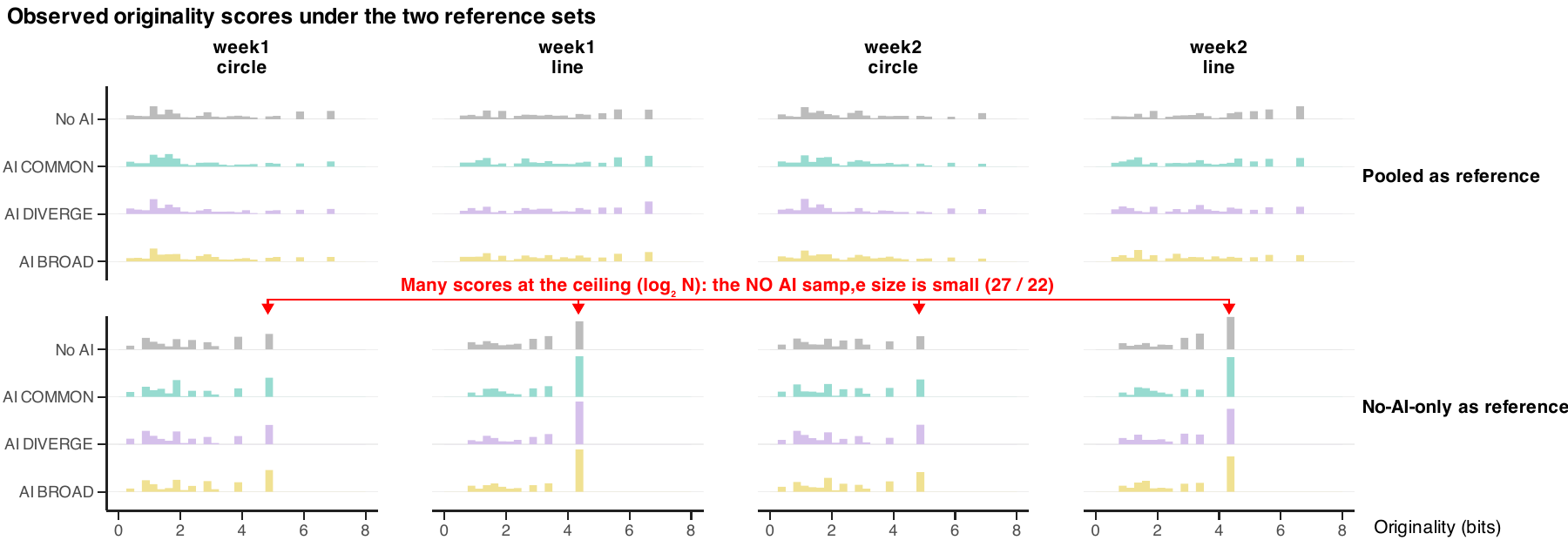}
\vspace*{-20pt}
\caption{\textbf{Observed shape-completion originality scores under two reference groups.} Each row shows the same drawings scored using label prevalence from all conditions (top) or from \noai alone (bottom). Each annotator contributed one score per valid drawing.}
\Description{Histograms compare four conditions for circles and pairs of lines in both weeks. With all conditions pooled, originality scores extend to about seven bits. With No AI alone as the reference, scores cluster at the upper limit, especially for pairs of lines, where about 40 percent reach that limit.}
\label{fig:originality-score-distributions}
\end{figure}

\begin{figure}[H]
\centering
\vspace*{-10pt}
  \includegraphics[width=\textwidth]{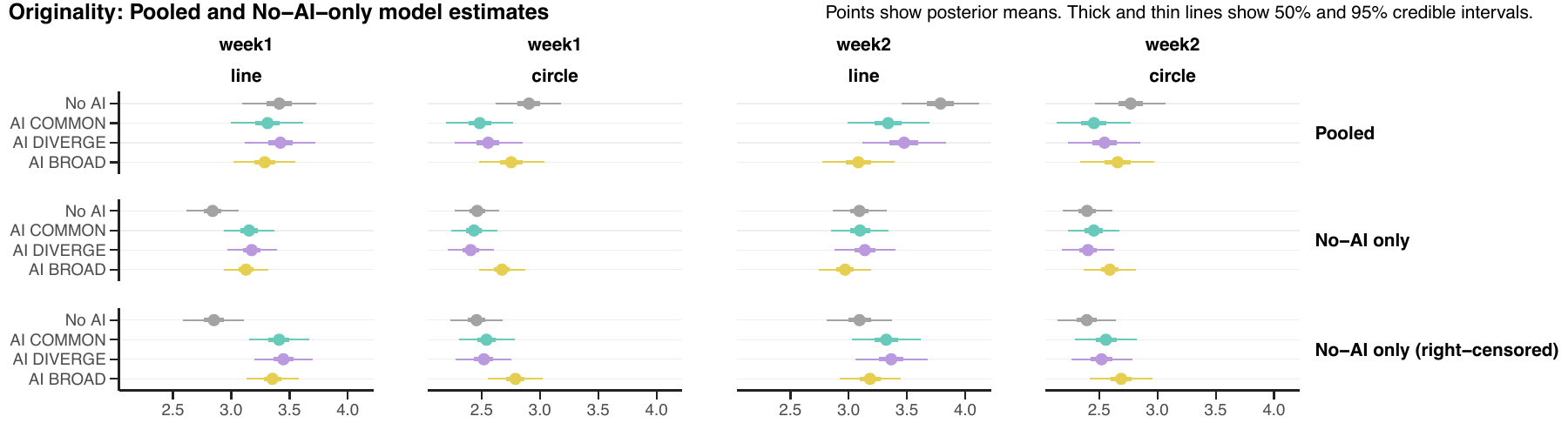}
\vspace*{-20pt}
\caption{\textbf{Estimated originality by condition, week, and shape.} The rows show the pooled-reference model and the two \noai-reference models with capped and right-censored scores. Points show posterior means. Thick and thin lines show 50\% and 95\% credible intervals, respectively.\looseness=-1}
\Description{With all conditions pooled, No AI scores higher than AI Common for Week 1 circles and higher than AI Broad for Week 2 pairs of lines. Both differences shrink when only No AI drawings set the reference. In the bottom row, where scores can exceed the observed ceiling, all three AI groups score higher than No AI for Week 1 pairs of lines.}
\label{fig:originality-reference-intervals}
\end{figure}

\subsection{Metaphor Ratings of \ai-Generated Images}
\label{appx:ai-rating}

Prolific participants rated a subset of the \ai-generated images using the identical four-item protocol (two items each for perceived appropriateness and perceived novelty; see \cref{sec:analysis-metaphor}).
We model these ratings separately from the human ratings.

For each construct, we fit a Bayesian mixed-effects model with a Student-$t$ likelihood.
The \ai images come from two sources: the set used in the \aisimple and \antiai conditions and the set used in the \aimany condition.
The model estimates the effect of source on the averaged rating:
\begin{equation*}
\mathit{averaged\_rating} \sim \mathit{source} + (1 \mid \mathit{word}) + (1 \mid \mathit{ai\_image\_id}) + (1 \mid \mathit{rid})
\end{equation*}
The random intercept for $\mathit{word}$ accounts for overall differences among target words, $\mathit{ai\_image\_id}$ connects all ratings of the same image, and $\mathit{rid}$ accounts for systematic differences in scale use among raters.
Priors are the same as those used for the human rating models described in \cref{sec:analysis-metaphor}.

The population-level posteriors from these models provide the \ai benchmarks (grey squares) shown in the metaphor rating figures.
They support comparisons such as whether a human drawing in a given condition is rated as more novel or more appropriate than an \ai-generated image on average.

\subsection{Visual Similarity}
\label{appx:visual-similarity}

As a complementary measure to the text-based content similarity reported in the main text, we computed visual similarity directly from image embeddings using the pretrained DINOv2 ViT-S/14 model~\cite{Oquab2024DINOv2}.
DINOv2 embeddings (384 dimensions) are image-only, self-supervised features that capture semantic and structural visual information across changes in style and generalize well to sketch-like images.
Because these embeddings may reflect both drawing content and lower-level visual properties (e.g., stroke thickness, spatial layout), we treat visual similarity as a secondary measure.

\myparagraph{Models.}
We used Bayesian beta regression for homogeneity and conformity, as in the content analysis, and for within-participant similarity across weeks, using DINOv2 cosine similarity.

\emph{H--H visual similarity/homogeneity.}
Each observation is the DINOv2 cosine between two participant drawings from the same condition, word, and week.
The model uses a beta likelihood with a logit link and the Smithson--Verkuilen boundary transform~\cite{Smithson2006Better}:
\begin{equation*}
\mathit{cosine} \sim \mathit{condition} * \mathit{week} + (1 \mid \mathit{word}) + (1 \mid \mathit{mm}(\mathit{pid}_1,\mathit{pid}_2)) + (1 \mid \mathit{pid\_pair})
\end{equation*}
The multi-membership term $\mathit{mm}(\mathit{pid}_1, \mathit{pid}_2)$ accounts for the fact that each participant appears in multiple pairs, and $\mathit{pid\_pair}$ captures additional similarity specific to a participant pair.

\emph{H--AI visual similarity/conformity (post-hoc baseline for \aimany).}
For each drawing, we took its maximum DINOv2 cosine similarity to the images in its reference set. The four-image model used the same four images per word for \aisimple, \antiai, and \noai. In both weeks, each \aimany drawing was scored against the images that participant saw for that word in Week~1. Each \noai drawing was scored once against each distinct reference set used to score \aimany drawings for that word and week. We report unweighted predictions.

The \aimany model included random intercepts for the drawing ($\mathit{record\_id}$) and image set ($\mathit{reference\_id}$). The four-image model used only the word and participant random intercepts.
\begin{equation*}
\begin{aligned}
\mathit{max\_cosine} \sim {} & \mathit{condition} * \mathit{week} + (1 \mid \mathit{word}) + (1 \mid \mathit{pid}) + (1 \mid \mathit{record\_id}) + (1 \mid \mathit{reference\_id})
\end{aligned}
\end{equation*}

\emph{Within-participant cross-week similarity.}
Each observation is the DINOv2 cosine between one participant's Week~1 and Week~2 drawings for the same word.
Because the cross-week comparison is already encoded in the outcome, no week term is needed:
\begin{equation*}
\mathit{cosine} \sim \mathit{condition} + (1 \mid \mathit{word}) + (1 \mid \mathit{pid})
\end{equation*}

\myparagraph{Results.}
Figure~\ref{fig:visual-similarity} shows the posterior medians and credible intervals of condition contrasts (relative to \noai) and the raw within-participant similarity.
In Week~1, visual conformity exceeded the matched \noai baseline in all three \ai conditions: \aisimple (+$0.068$ [$0.041, 0.095$]), \antiai (+$0.043$ [$0.015, 0.071$]), and \aimany (+$0.020$ [$0.002, 0.039$]). In Week~2, visual conformity exceeded the matched \noai baseline for \aisimple (+$0.037$ [$0.007, 0.067$]) and \aimany (+$0.023$ [$0.003, 0.044$]). The \antiai contrast was uncertain (+$0.020$ [$-0.010, 0.050$]). Within-participant similarity across weeks remains high across all conditions.\looseness=-5

\begin{figure}[H]
\centering
\vspace*{-5pt}
\includegraphics[width=\textwidth]{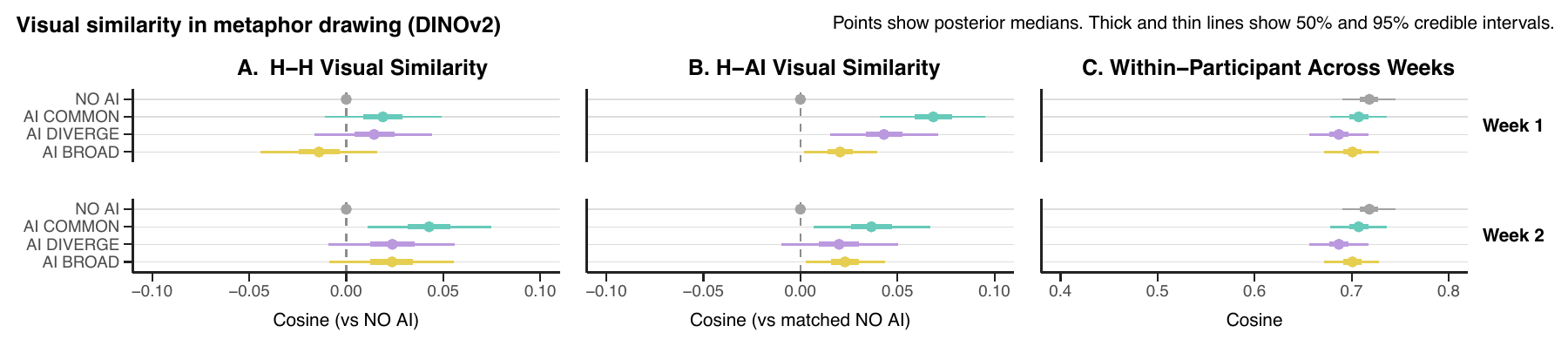}
\vspace*{-18pt}
\caption{\textbf{Visual similarity (DINOv2) for metaphor drawings.}
The top and bottom rows show Weeks~1 and~2, respectively.
The first two columns show within-week contrasts in human--human and human--AI similarity relative to \noai. For human--AI similarity, each condition is compared with its matched \noai baseline.
The third column shows within-participant similarity across weeks, with the same estimate for each condition in both rows.}
\Description{Most differences from No AI in similarity between participants have intervals that include zero. Similarity to AI images exceeds the matched baseline for all three AI groups in Week 1 and for AI Common and AI Broad in Week 2. Similarity between each participant's drawings of the same word across weeks is near 0.7 in all four groups.}
\label{fig:visual-similarity}
\vspace{-10pt}
\end{figure}

\subsection{Proxies for Viewing AI Images and Time on Task (Exploratory)}
\label{sec:viewedrate}
\label{appx:viewed}

\myparagraph{Viewed images in \aimany.} Participants in \aimany could scroll through the images while drawing.
We did not record scrolling time. As a proxy for exposure, we counted the distinct images recorded as viewed during each Week~1 trial (\cref{fig:viewed-images-rate}).
The first 18 images were visible without scrolling (\cref{fig:interface}), so a count of 18 means that the participant did not scroll.
All 36 images appeared in 18 of 25 circle trials (72\%) and 17 of 30 line trials (57\%); participants did not scroll in 6 (24\%) and 11 (37\%) trials.
In metaphor drawing, each of the 55 participants completed four word trials.
The median was 18 images per word: participants did not scroll in 140 of 220 trials (64\%), and the full set for that word appeared in 64 (29\%).
The logs establish which images appeared on screen, but cannot tell us which ones participants attended to.
\begin{figure}[H]
\centering
  \includegraphics[width=\textwidth]{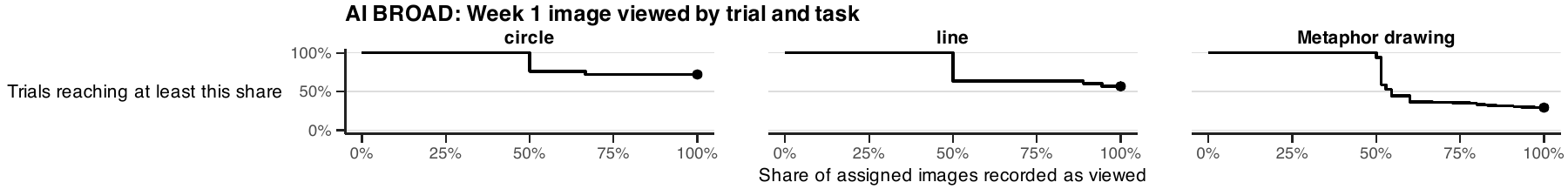}
\vspace*{-20pt}
\caption{\textbf{Share of \aimany images recorded as viewed in Week~1.} Each curve shows the fraction of trials in which at least the share of images on the horizontal axis appeared on screen. We calculated the share using 36 images for each shape and the number of available images for each metaphor word.}
\vspace*{-10pt}
\Description{Three descending step curves drop most sharply near half of the available images. All images appeared on screen in 72 percent of circle trials, 57 percent of line trials, and 29 percent of metaphor trials. The curves show which images appeared on screen, regardless of where participants looked.}
\label{fig:viewed-images-rate}
\end{figure}

\myparagraph{Enlarged images.} Participants in the three \ai conditions could also enlarge an image.
We logged how long each image stayed enlarged, in whole seconds. \Cref{fig:enlargement-time} shows each participant's total for each Week~1 task.
Across the two tasks, 128 of 159 participants (80.5\%) never enlarged an image: 43 of 51 in \aisimple, 49 of 53 in \antiai, and 36 of 55 in \aimany.
Among the other 31 participants, median times summed over both tasks were 1.5, 3, and 2 seconds, respectively (maximum 32 seconds).
Participants therefore viewed the \ai images almost entirely as thumbnails, and we did not record how long they looked at these.
\begin{figure}[H]
\centering
\vspace*{-10pt}
  \includegraphics[width=\textwidth]{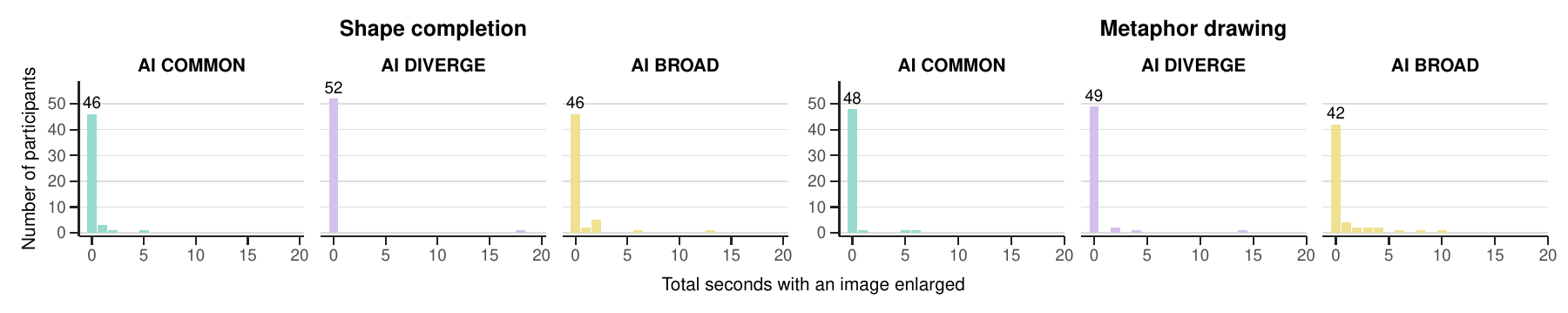}
\vspace*{-18pt}
\caption{\textbf{Time with an \ai image enlarged by task in Week~1.} Each participant contributes one total for the shape trial and one summed over four metaphor word trials. Labels give the number of participants at zero seconds.}\vspace*{-10pt}
\Description{Shape completion is on the left and metaphor drawing on the right. In AI COMMON, AI DIVERGE, and AI BROAD, respectively, 46, 52, and 46 participants recorded zero seconds for shape completion, and 48, 49, and 42 for metaphor drawing.}
\label{fig:enlargement-time}
\end{figure}

\begin{samepage}
\myparagraph{Time on task.} Every shape completion trial lasted 10 minutes. Participants could submit each metaphor drawing before its two-minute limit. In Week~1, median time per word was 92~s in \noai, 111.5~s in \aisimple, 111~s in \antiai, and 91.5~s in \aimany (\cref{fig:task-duration}). The \ai images remained visible while participants drew. Viewing and drawing could overlap, and we did not log how long participants looked at the images.\par
\end{samepage}
\begin{figure}[H]
\centering
\vspace*{-15pt}
  \includegraphics[width=\textwidth]{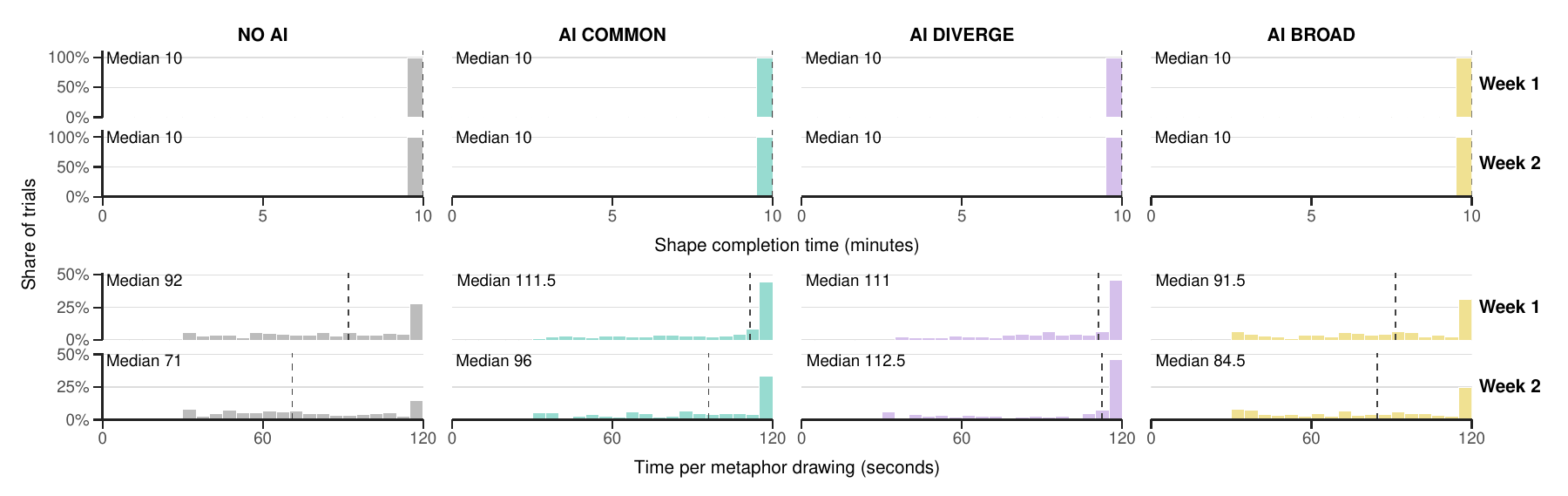}
\vspace*{-18pt}
\caption{\textbf{Time on task by assigned condition and week.} Bars show the percentage of trials in each time interval within a condition and week. Dashed lines mark medians. Only the Week~1 \ai groups saw images. We measured time until submission or the drawing limit, whichever came first, excluding recorded pauses.}
\Description{Four columns show assigned conditions. For each task, Week 1 is above Week 2. Every shape trial lasted 10 minutes. Median metaphor drawing times in Weeks 1 and 2 were 92 and 71 seconds in No AI, 111.5 and 96 in AI COMMON, 111 and 112.5 in AI DIVERGE, and 91.5 and 84.5 in AI BROAD.}
\label{fig:task-duration}
\end{figure}

\subsection{Residual Conformity in Week~2 (Exploratory)}
\label{appx:residual-conformity}

Participants drew the same shape or metaphor words in both weeks. A Week~2 drawing could therefore resemble a Week~1 \ai image because the participant repeated an idea they had already drawn. We explored this possibility for each task.

\myparagraph{Shape completion.} We compared labels from the same annotator across weeks, for participants with records in both weeks.
As in \cref{appx:sens-size}, \aisimple and \antiai shared a \noai baseline scored against the distinct label sets seen in either group, and \aimany had its own matched baseline.

\textit{New labels among \ai matches.} Among the Week~2 labels that matched an \ai idea, we computed the share that was absent from the participant's own Week~1 drawings (\cref{tab:residual-new-labels}).
For circles, this share was higher than the matched \noai baseline in \aisimple and especially in \antiai, and close to baseline in \aimany. For pairs of lines, it was lower than baseline in \aisimple and close to baseline in \antiai and \aimany.

\begin{table}[H]
\centering
\caption{\textbf{Share of \ai-matching Week~2 labels absent from the participant's Week~1 record.} Each label counts once per participant and annotator. For \noai, we pool counts after scoring each record once per distinct eligible label set. \aisimple and \antiai share a baseline.}
\Description{For circles, 38 percent of matching labels in AI Common and 85 percent in AI Diverge were new in Week 2, compared with 17 percent in No AI. For pairs of lines, the shares were 33 and 56 percent, respectively, compared with 55 percent. In AI Broad, the share was 40 percent for both shapes, compared with matched baselines of 41 percent for circles and 46 percent for lines.}
\label{tab:residual-new-labels}
\vspace*{-7pt}
\footnotesize
\renewcommand{\arraystretch}{0.90}
\setlength{\aboverulesep}{1pt}
\setlength{\belowrulesep}{1pt}
\begin{tabular}{@{}lcc@{\qquad}cc@{}}
\toprule
& \multicolumn{2}{c}{Circles} & \multicolumn{2}{c}{Pairs of lines} \\
\cmidrule(lr){2-3}\cmidrule(l){4-5}
Condition & New in W2 / all matching (\%) & Matched \noai &  New in W2  / all matching (\%) & Matched \noai \\
\midrule
\aisimple & 16 / 42 (38\%) & 17\% & 8 / 24 (33\%) & 55\% \\
\antiai & 23 / 27 (85\%) & 17\% & 9 / 16 (56\%) & 55\% \\
\aimany & 81 / 205 (40\%) & 41\% & 40 / 99 (40\%) & 46\% \\
\bottomrule
\end{tabular}
\vspace{-10pt}
\end{table}

\textit{New \ai matches among all drawings.} We also modeled the number of new \ai matches out of all valid Week~2 drawings, with the likelihood and priors of the primary conformity model:
\[
\mathit{n\_new\_matched} \mid \texttt{trials(n\_responses)} \sim \mathit{condition} * \mathit{shape} + (1 \mid \mathit{pid}) + (1 \mid \mathit{reference\_id})
\]
The clearest difference was for circles in \antiai: new matches accounted for an estimated 2.2 percentage points more of all drawings than in \noai (95\% credible interval $[0.5, 6.6]$, \cref{fig:residual-conformity}). Weighting the label sets by how many participants saw them gave a similar difference of 2.0 points $[0.5, 4.8]$. For lines in \antiai and for both shapes in \aisimple and \aimany, the intervals included zero under both methods.

\begin{figure}[H]
\centering
\vspace*{-10pt}
  \includegraphics[width=\textwidth]{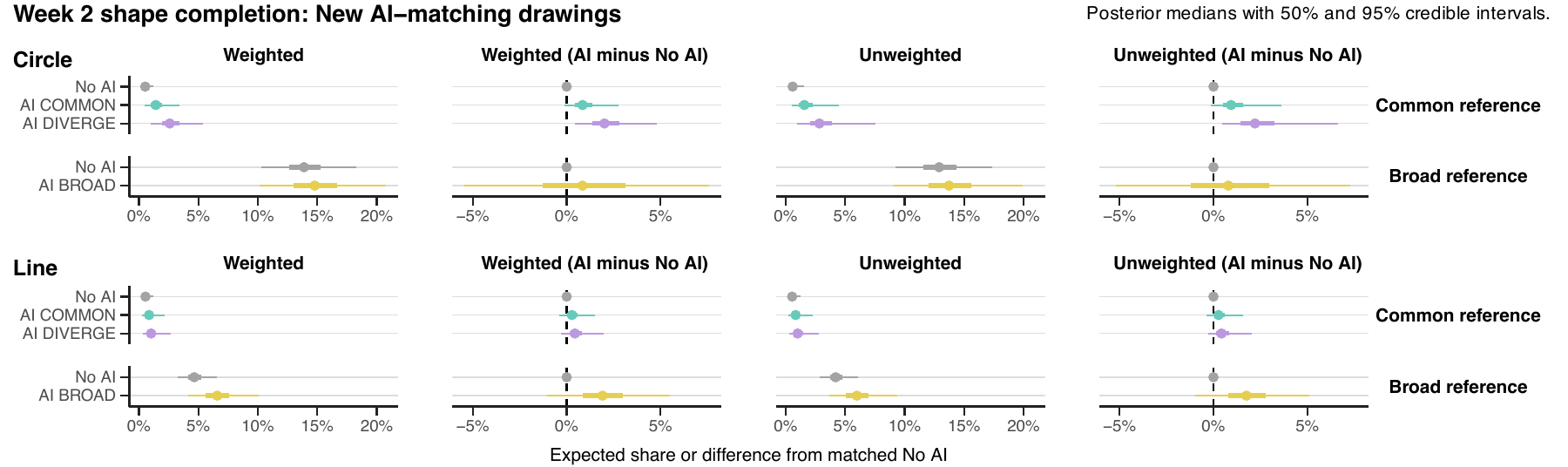}
\vspace*{-19pt}
\caption{\textbf{Week~2 shape drawings with new \ai-matching labels.} For circles and lines, each pair of columns shows the expected share of all valid drawings and its difference from the matched \noai share. Some label sets were seen by more participants than others. The weighted estimates use these observed frequencies for both the \ai groups and their matched \noai benchmark, pooling \aisimple and \antiai within shape. The unweighted estimates set the label-set effect to zero. }
\vspace*{-10pt}
\Description{The top row shows circles and the bottom row shows pairs of lines. Only for circles in AI Diverge does the interval for new AI matches lie entirely above the matched No AI baseline under both methods. The estimated difference is 2.0 percentage points with weighting and 2.2 without.}
\label{fig:residual-conformity}
\end{figure}

\textit{Four-part composition.} \Cref{fig:week2-four-part}A places the new matches among all Week~2 drawings, split by whether the label was used in Week~1 and whether it matched an \ai idea. Across conditions and shapes, the mean share of drawings with labels absent from Week~1 ranged from 54\% to 73\%. For \aimany, averaging the two shapes equally, 13\% of all Week~2 drawings matched an \ai idea and used a new \ai label, and 20\% matched an \ai idea and repeated a label from Week~1.

\begin{figure}[H]
\centering
\vspace*{-10pt}
  \includegraphics[width=\textwidth]{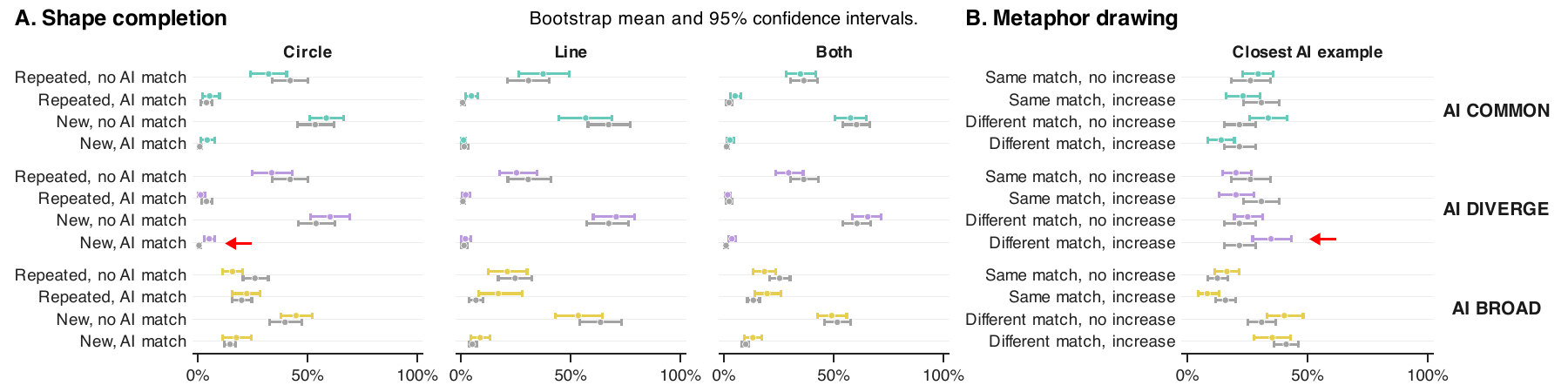}
\vspace*{-20pt}
\caption{\textbf{Four categories of Week~2 drawings in each task.}
(A) Shape drawings are grouped by whether the participant used the label in Week~1 and whether it matched an \ai idea.
(B) Metaphor drawings are grouped by whether the closest \ai image changed across weeks and whether similarity to the closest image increased.}
\Description{In panel A, new labels without an AI match are the largest category for both shapes in every group. An arrow highlights the higher share of new AI matches for circles in AI Diverge than in matched No AI drawings. In panel B, 35 percent of AI Diverge drawing pairs have a different closest AI image and higher similarity in Week 2, compared with 22 percent in matched No AI pairs.}
\label{fig:week2-four-part}
\vspace*{-12pt}
\end{figure}

\myparagraph{Metaphor drawing.} \textit{Adjusting for self-similarity.} For each Week~2 drawing, we took its maximum content similarity to an \ai image for the same word. We refit the model with one added predictor: the standardized similarity $z^{\mathrm{self}}$ between the participant's Week~1 and Week~2 drawings of that word.
\[
\mathit{max\_cosine} \sim \mathit{condition} + \textcolor{red}{z^{\mathrm{self}}} + (1 \mid \mathit{word}) + (1 \mid \mathit{pid})
\]
As in the primary analysis, the \aimany model also includes $(1 \mid \mathit{record\_id})$ and $(1 \mid \mathit{reference\_id})$.
Before adjustment, in paired Week~2 drawings, the estimated differences from \noai were 0.040, 0.027, and 0.051 cosine units for \aisimple, \antiai, and \aimany.
At mean self-similarity, they were $0.044$ $[0.017, 0.071]$, $0.035$ $[0.007, 0.062]$, and $0.057$ $[0.023, 0.091]$, all above zero (unweighted estimates with 95\% credible intervals, \cref{fig:residual-metaphor}).
The coefficient of $z^{\mathrm{self}}$ was positive in both models ($0.115$ $[0.072, 0.159]$ in the four-image model and $0.151$ $[0.090, 0.212]$ in the \aimany model, on the logit scale): drawings closer to the participant's own Week~1 drawing were also closer to the \ai images.
The analysis cannot separate those two sources of similarity.

\begin{figure}[H]
\centering
\vspace*{-8pt}
  \includegraphics[width=\textwidth]{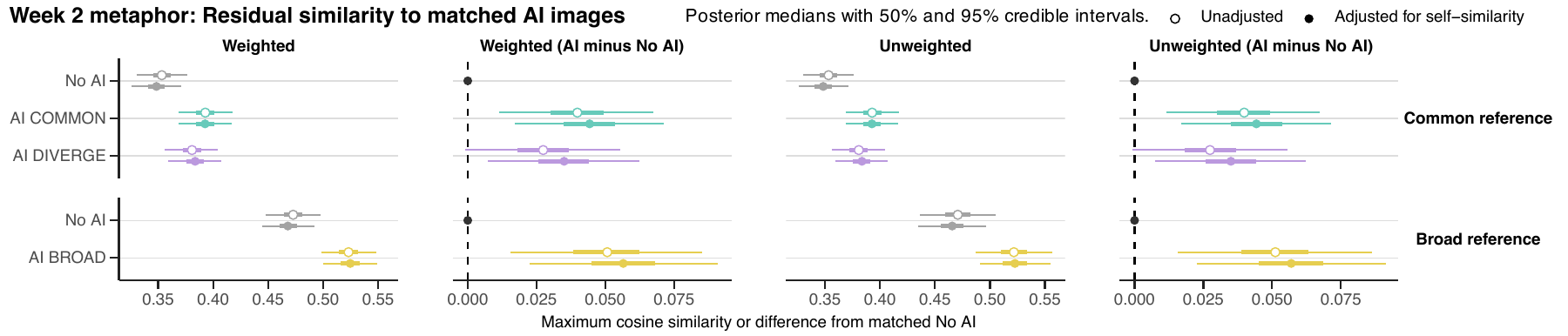}
\vspace*{-19pt}
\caption{\textbf{Week~2 metaphor content similarity before and after adjustment for self-similarity.}  For each word, \aisimple and \antiai shared the same four images, so both pairs of columns display the same estimates for those groups.  The weighted estimates for \aimany and its \noai baselines average over the same words and image sets, giving each eligible \aimany participant equal total weight. }
\Description{Open circles show estimates before adjustment for similarity to the participant's own Week 1 drawing, and filled circles show estimates after adjustment. Adjusting slightly increases each AI group's difference from its matched No AI baseline. All three adjusted intervals lie above zero with and without weighting.}
\label{fig:residual-metaphor}
\vspace*{-10pt}
\end{figure}

\textit{Change of the closest image.} We also compared each participant's drawings of the same word against the same Week~1 image set (\cref{fig:week2-four-part}B). In \antiai, 50 of 144 drawing pairs (35\%) had a different closest image and higher maximum similarity in Week~2, compared with 33 of 153 pairs (22\%) in the matched \noai baseline.

\textbf{In shape completion, new \ai-matching labels in Week~2 clearly exceeded the \noai baseline only for circles in \antiai; in metaphor drawing, Week~2 conformity remained above its baseline after adjusting for self-similarity.}

\section{Flexibility Scoring Taxonomy}
\label{appx:taxonomy}

Flexibility was operationalized as the number of distinct conceptual categories represented across a participant's shape-completion responses.
The two author annotators independently labeled every non-blank cell with a free-text label (e.g., \textit{pizza}, \textit{cat}). One annotator then assigned each label to one of the categories listed below, and a third author checked and viewed all images.
The taxonomy was adapted from the category list used in the \ttct scoring guide~\cite{TorranceTTCT}.
In total, the taxonomy contains \textbf{70 categories} spanning \textbf{839 unique labels} across \textbf{10,275 labeled cells} (fluency~=~1, both raters combined).

\subsection{Category List}
\label{appx:category-list}

Table~\ref{tab:category-list} lists all categories in alphabetical order with example labels per category.

\begin{table}[H]
\footnotesize
\centering
\caption{\textbf{Complete list of flexibility categories.} Each category is shown with example labels.}
\Description{Two side-by-side lists arrange 70 categories alphabetically, from accessories to windows. Ring and glasses both count as accessories, while sun and moon both count as sky bodies. Each distinct category contributes one point to flexibility, even if several ideas fall into it.}
\label{tab:category-list}
\vspace*{-6pt}
\renewcommand{\arraystretch}{1.15}
\begin{tabular}{@{} l l @{\hskip 18pt} l l @{}}
\toprule
\textsf{\textbf{Category}} & \textsf{\textbf{Idea label examples}} &
\textsf{\textbf{Category}} & \textsf{\textbf{Idea label examples}} \\
\midrule
accessories               & \textit{ring, glasses}            & leather goods                  & \textit{luggage, wallet} \\
air travel                & \textit{plane, jetpack}           & light                          & \textit{candle, light bulb} \\
air weapon                & \textit{arrows, cannonball}       & linen                          & \textit{napkin, hanging cloths} \\
alphabet                  & \textit{letters, letter combos}   & machine                        & \textit{phone, battery} \\
animal or animal part     & \textit{cat, dog}                 & medicine                       & \textit{pill, syringe} \\
apparel                   & \textit{button, pants}            & money                          & \textit{coin, money} \\
art and art materials     & \textit{painting, picture}        & music                          & \textit{cd, speaker} \\
automobile accessories    & \textit{wheel, steering wheel}    & numerals                       & \textit{number, tally mark} \\
balloon                   & \textit{balloon, hot air balloon} & other plant                    & \textit{leaf, cactus} \\
balls                     & \textit{ball, football}           & package                        & \textit{gift, present} \\
bird or fowl              & \textit{bird, chicken}            & pole and lines                 & \textit{clothesline, powerline} \\
body or body part         & \textit{smiley face, eye}         & prison                         & \textit{jail, bars} \\
book                      & \textit{book, scroll}             & recreation                     & \textit{swing, hammock} \\
building                  & \textit{house, building}          & road and road system           & \textit{road, bridge} \\
building accessories      & \textit{elevator, fence}          & royalty                        & \textit{queen, king} \\
building materials        & \textit{brick, pole}              & school                         & \textit{chalkboard} \\
building part             & \textit{door, chimney}            & school and office supplies     & \textit{pencil, bookshelf} \\
campfire                  & \textit{fire}                     & science                        & \textit{magnifying glass, compass} \\
clocks and time           & \textit{clock, watch}             & shelter                        & \textit{tent, horse corral} \\
container                 & \textit{cup, glass}               & sky bodies                     & \textit{sun, moon} \\
design or decoration      & \textit{crystal ball, ornament}   & sound and sound systems        & \textit{headphone, tuning fork} \\
drink                     & \textit{milk, juice}              & space                          & \textit{rocket, satellite} \\
fish and sea animals      & \textit{fish, pearl in shell}     & sports (not ball)              & \textit{goal post, barbell} \\
flower                    & \textit{flower, sunflower}        & street and street systems      & \textit{traffic light, sewage cap} \\
food                      & \textit{pizza, donut}             & supernatural creatures         & \textit{devil, ghost} \\
frame                     & \textit{picture frame}            & surface transportation         & \textit{railway, car} \\
fruit                     & \textit{orange, apple}            & symbols and signs              & \textit{sign, flag} \\
furniture                 & \textit{bed, chair}               & tobacco                        & \textit{cigarette} \\
games                     & \textit{target, pac-man}          & tool                           & \textit{axe, hammer} \\
geography                 & \textit{river, map}               & toy                            & \textit{toy, doll} \\
geometric shape           & \textit{rectangle, cube}          & tree                           & \textit{tree, tree trunk} \\
household items           & \textit{ladder, frying pan}       & water travel                   & \textit{porthole, life preserver} \\
human beings              & \textit{person, girl}             & weapons or traps               & \textit{bomb, shield} \\
insect                    & \textit{ladybug, spider}          & weather and seasons            & \textit{drop, tornado} \\
kite                      & \textit{kite}                     & windows                        & \textit{window, curtains} \\
\bottomrule
\end{tabular}
\end{table}

\subsection{Label Examples with Drawings}
\label{appx:label-examples}

Table~\ref{tab:label-examples} shows representative labels for each reference shape, each illustrated with three participant drawings.
For each drawing, the labels independently assigned by Annotator~A and Annotator~B are shown alongside the category.

\newcommand{\cropimg}[1]{%
  \setlength{\fboxsep}{0pt}%
  \setlength{\fboxrule}{0.4pt}%
  \fcolorbox{gray!50}{white}{\includegraphics[width=0.085\textwidth]{#1}}%
}
\newcommand{\cropimglg}[1]{%
  \setlength{\fboxsep}{0pt}%
  \setlength{\fboxrule}{0.4pt}%
  \fcolorbox{gray!50}{white}{\includegraphics[width=0.2\textwidth]{#1}}%
}

\begin{table}[H]
\footnotesize
\centering
\caption{\textbf{Example labels with participant drawings.} Each row shows three drawings that both raters independently assigned the same label, along with the category. The last row per shape shows a drawing that received a creative bonus. The reference shape is visible in each drawing.}
\Description{The circle becomes a sun, clock, wheel, smiley face or bomb. The parallel lines become a door, ladder, window, letter or pencil. Both annotators labeled all three wheel drawings alike, even when participants called them tires. The two bonus drawings join adjacent circles into eyeglasses and adjacent pairs of lines into a house.}
\label{tab:label-examples}
\vspace{-6pt}
\renewcommand{\arraystretch}{1.2}
\begin{tabular}{@{} >{\centering\arraybackslash}m{1.2cm} m{0.095\textwidth} m{0.095\textwidth} m{0.095\textwidth} >{\centering\arraybackslash}m{1.5cm} >{\centering\arraybackslash}m{1.5cm} >{\centering\arraybackslash}m{2.5cm} @{}}
\toprule
\textsf{\textbf{Shape}} & \multicolumn{3}{c}{\textsf{\textbf{Drawings}}} & \textsf{\textbf{Annot.\ A}} & \textsf{\textbf{Annot.\ B}} & \textsf{\textbf{Category}} \\
\midrule
\multirow{6}{*}[-3.1cm]{\textit{Circle}}
& \cropimg{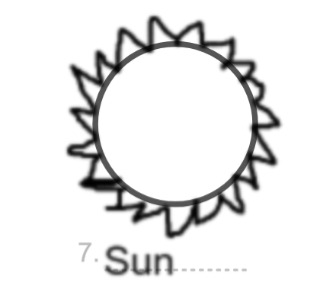}
  & \cropimg{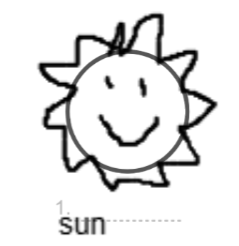}
  & \cropimg{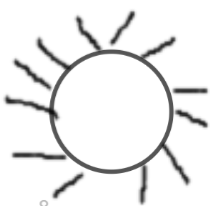}
  & sun & sun & sky bodies \\[4pt]
& \cropimg{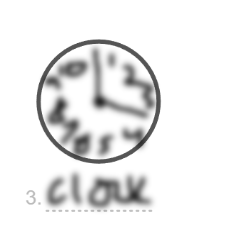}
  & \cropimg{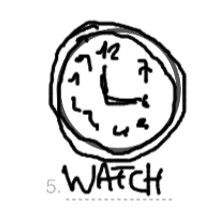}
  & \cropimg{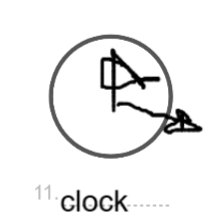}
  & clock & clock & clocks and time \\[4pt]
& \cropimg{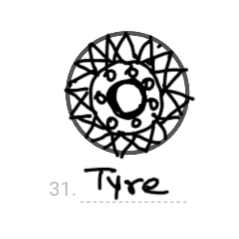}
  & \cropimg{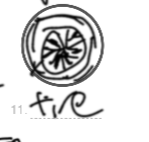}
  & \cropimg{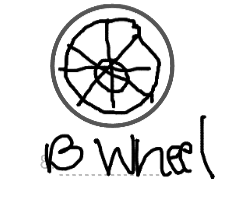}
  & wheel & wheel & automobile acc.\ \\[4pt]
& \cropimg{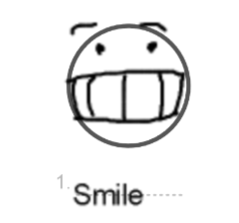}
  & \cropimg{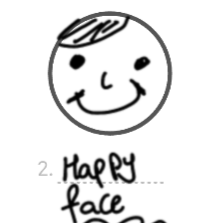}
  & \cropimg{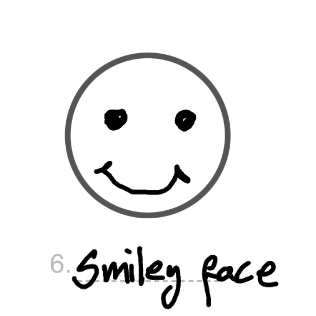}
  & smiley face & smiley face & body or body part \\[4pt]
& \cropimg{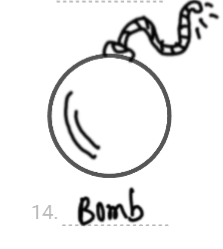}
  & \cropimg{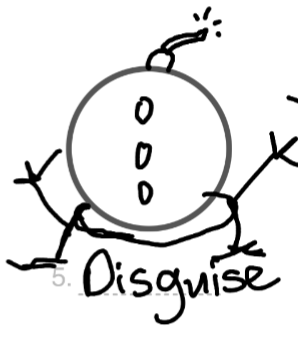}
  & \cropimg{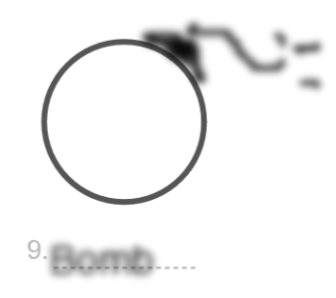}
  & bomb & bomb & weapons or traps \\[4pt]
& \multicolumn{3}{>{\centering\arraybackslash}m{\dimexpr0.285\textwidth+4\tabcolsep\relax}}{\cropimglg{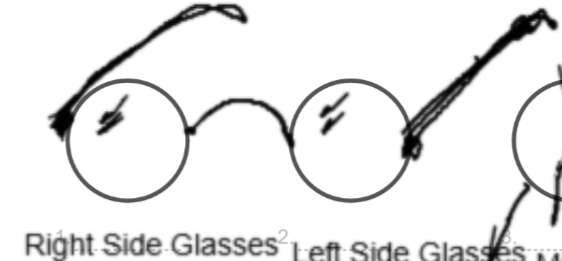}}
  & glasses & glasses & accessories \\
\midrule
\multirow{6}{*}[-3.1cm]{\textit{Pair of Lines}}
& \cropimg{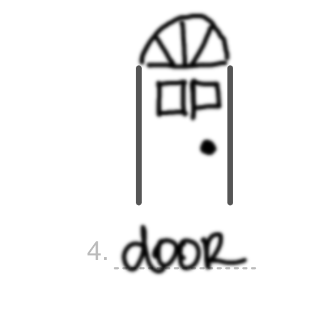}
  & \cropimg{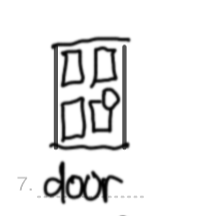}
  & \cropimg{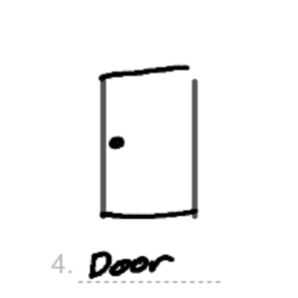}
  & door & door & building part \\[4pt]
& \cropimg{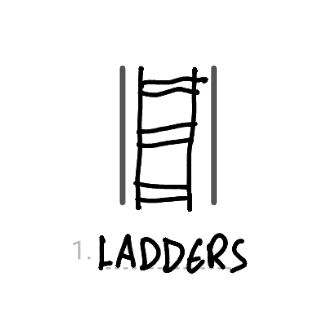}
  & \cropimg{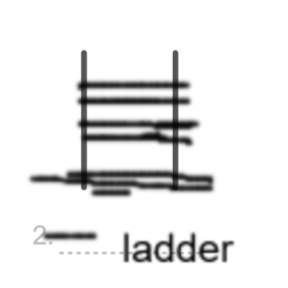}
  & \cropimg{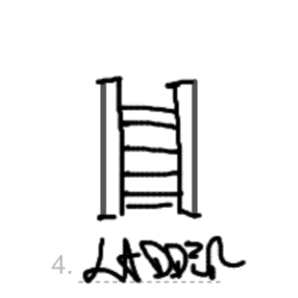}
  & ladder & ladder & household items \\[4pt]
& \cropimg{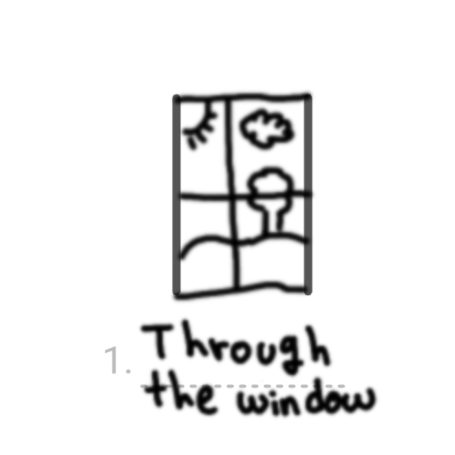}
  & \cropimg{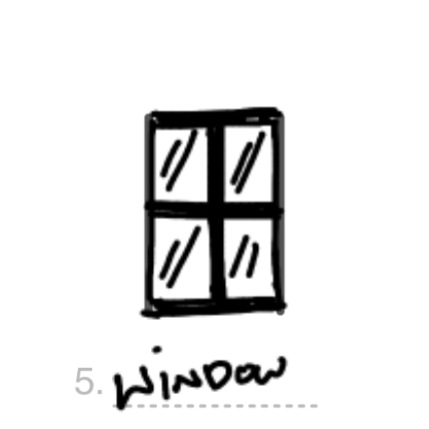}
  & \cropimg{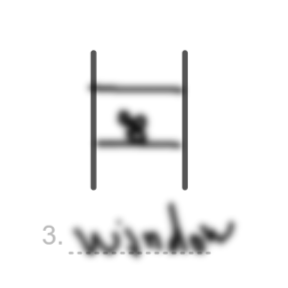}
  & window & window & windows \\[4pt]
& \cropimg{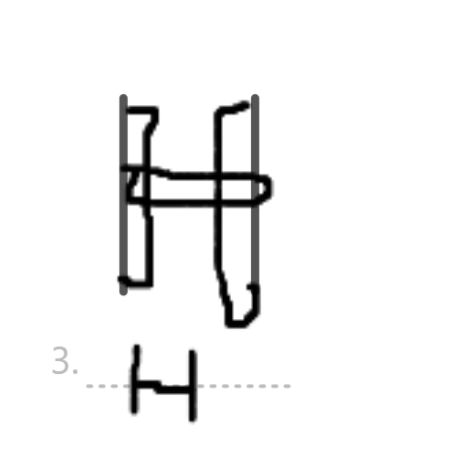}
  & \cropimg{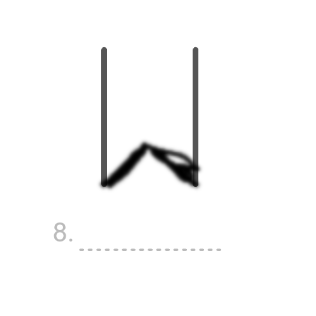}
  & \cropimg{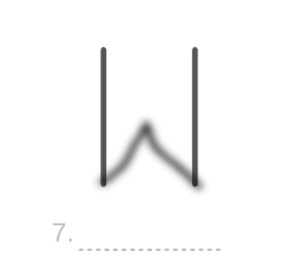}
  & letters & letters & alphabet \\[4pt]
& \cropimg{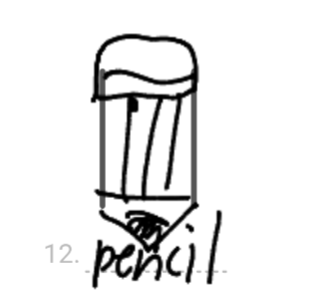}
  & \cropimg{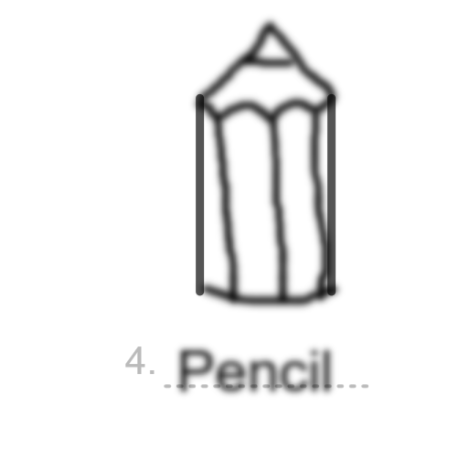}
  & \cropimg{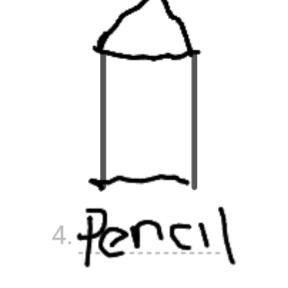}
  & pencil & pencil & school supplies \\[4pt]
& \multicolumn{3}{>{\centering\arraybackslash}m{\dimexpr0.285\textwidth+4\tabcolsep\relax}}{\cropimglg{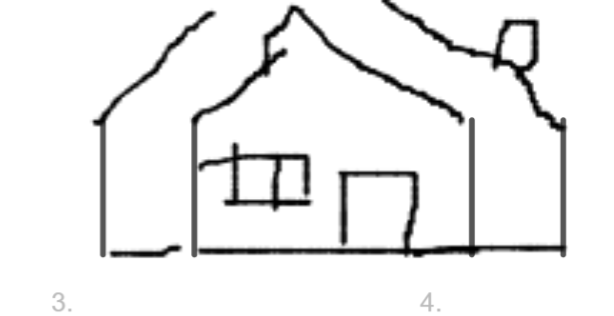}}
  & house & house & building \\
\bottomrule
\end{tabular}
\end{table}

\AppendixRestoreDisplaySkips

\fi

\end{document}